\documentclass[11pt]{article}
\usepackage[margin=1in]{geometry}
\usepackage{amsmath,amssymb,booktabs,microtype,graphicx,longtable}
\usepackage[colorlinks=true,urlcolor=blue,citecolor=blue,linkcolor=blue]{hyperref}
\newcommand{\dd}{\mathrm d}

\title{Learning to Sculpt with Programmable Nematic Membranes}
\author{Igor Halperin\thanks{Opinions expressed here are author's only, and not of his employer. All calculations, numerical analysis, and manuscript preparation were performed by GPT-6 Astra and Claude Opus 5.5 working as AI assistants under author's supervision. All remaining errors are my own. Python and C++ code for the simulations, figures and movies used in this paper is available at \url{https://github.com/ighalp/learning_to_sculpt_with_programmable_membranes}. The repository also contains machine-checked proofs of the mathematical details of Secs.~\ref{sec:model}, \ref{sec:designform} and Appendix~\ref{sec:unconstrained} using Lean~4 with the Mathlib and Physlib libraries.}\\\small\href{mailto:ighalp@gmail.com}{ighalp@gmail.com}}
\date{\today}
\usepackage{array}
\begin{document}
\maketitle
\begin{abstract}
Physical intelligence stores information and computes responses in the material of a body itself, rather than in algorithms running on computing hardware separate from the body. We study a form of it in which a closed elastic membrane stores a three-dimensional shape and recovers it from a sphere on cooling. The membrane is a closed shell of nematic elastomer plates enclosing a gas. Every triangular plate carries a programmed rest metric, and every pair of adjacent plates a rest angle, both computed from the target. In the simplest design each plate takes its own metric in the target and each pair the angle between its two plates there. This one-step, local imprint resembles Hebbian storage in a Hopfield network, in that local information about the target fixes a preferred relation of each pair of plates, and recall is the relaxation of the shell toward the stored shape. Our targets are two scanned human heads, a carved bust (head A) and a head with closed eyelids and lips (head B). We keep the programme within the limits of an available liquid crystal elastomer. Within these limits head A is a stable equilibrium and is recovered from its sphere by cooling, also from dented spheres, with fabrication errors and with faster cooling. The folded scan of head B cannot be stored, but a version with sealed eyelids and lips and rounded creases can, and it is recovered by cooling as well. The simulations use material parameters, wall dimensions and cooling conditions within the reach of available elastomers and fabrication methods.
\end{abstract}

{\setcounter{tocdepth}{1}\tableofcontents}

\section{Introduction}\label{sec:intro}
Artificial intelligence works naturally in the digital world, while human and biological intelligence operate in the physical world. To act there, artificial intelligence needs a body, with sensors to perceive, motors to move and arms to manipulate objects \cite{rus2015}. Physical intelligence, the ability of a material or a body to sense, adapt, remember and act through its own physical structure \cite{sitti,kaspar2021}, sits in a sense midway between artificial and biological intelligence. Like artificial intelligence, it can be designed and computed. Like biological intelligence, it is embodied, and its computation and its actions are carried out by physics itself.

Two of its basic components are \emph{learning} and \emph{memory}. Learning sets what a physical system should do, by adjusting parameters of the material such as the stiffness of its bonds or the shape it prefers \cite{stern2023}. The adjustment can be made before operation or, in autonomous learning materials, by the material itself during operation \cite{du2026,altman2024}. Memory lets the system keep this information in its own state or structure and recover it when needed, without consulting a stored record. Physical systems also show memory without learning, as sheared suspensions, jammed packings, glasses and crumpled sheets retain traces of the deformations they have undergone \cite{keim,mungan}. Soft robotic arms and grippers are one familiar application of physical intelligence \cite{rus2015,kotikian}, and prosthetic hands and legs are another \cite{gu2021}. Smart materials are a third. They change shape, stiffness or function in response to heat, light or fields, so that the behavior is written into the material rather than into a controller, as in mechanical metamaterials \cite{bertoldi,alu} and in four-dimensional printing, where an object takes a programmed shape after fabrication \cite{tibbits2014,gladman2016}.

In this paper we model a physical memory in a closed elastic membrane made of small plates. The memory is a programme written into the plates, so that a spherical membrane released from a hot oven forms a target three-dimensional shape as it cools to room temperature. We use scanned human heads as targets and call the task \textbf{learning to sculpt}.\footnote{The term is admittedly a misnomer. A more accurate name would be learning, for humans, how to teach a membrane to sculpt. It is not learning in the sense of machine learning.} The term is borrowed from multi-agent reinforcement learning, in which many agents, each with its own policy and a local view of the environment, accomplish a common task together. A policy is a rule that maps each state of the environment of an agent to an action. Here the agents are the plates, and their common task is to sculpt a head. Each plate responds only to its own temperature and to the forces of the plates joined to its edges, with no controller and no feedback from outside. A plate acts by stretching and bending, and because it shares its edges with its neighbors, its action changes their state. These local rules are not designed as algorithms but follow from the physical laws of the dynamics, under which the cooling membrane moves down the gradient of its elastic energy against a drag. What can be chosen is the preferred shape of each plate, its programmed stretches and spontaneous curvature, and this choice plays the role of the policy. We do not learn it by trial and reward but compute it before fabrication by inverse design from a single example of the target, and the membrane does not adapt during the retrieval.

The memory mechanism of the membrane is reminiscent of the associative memory of a Hopfield network, with some differences. We encode a single memory, the target shape, into the fabric of the membrane. In the Hopfield model, with $\xi_i^{(k)}=\pm1$ the state of unit $i$ in pattern $k$, the Hebbian rule \cite{hebb} stores the coupling $J_{ij}=N_{\rm u}^{-1}\sum_{k=1}^{N_{\rm p}}\xi_i^{(k)}\xi_j^{(k)}$ between every pair of $N_{\rm u}$ units for $N_{\rm p}$ patterns, and recall is the descent of the network energy from a cue within the basin of attraction of a pattern \cite{hopfield,ags}. Modern Hopfield networks extend this scheme \cite{krotovtutorial}, and so does generative diffusion, whose ideal denoiser approaches a modern Hopfield energy at low noise \cite{ambrogioni} and which drives the pixels of an image \cite{sohlnoneq,hoimage,songscore}, the points of a point cloud \cite{luohu} or the vertices of a mesh \cite{polydiff,shapefusion} from noise into an ordered image or shape. In all these models the memory is held in the couplings or weights of a network, with no physical mechanism by which it is stored and retrieved. In our membrane it is held in the rest metrics and rest angles of the plates, baked into the material during fabrication, and recall is the motion of the material from the sphere to the head.

The stored pattern is the target shape. Its units are the plates of the membrane, which, unlike the units of a Hopfield network, have a size and a shape and move in space during recall. In this they are closer to real neurons, which are extended cells that migrate through the developing brain \cite{marin}, in an environment that they remodel \cite{wakita2025}, while the cortex folds as a growing shell \cite{verner2017}. The target is encoded in two kinds of mechanical parameters. In the simplest design each plate takes as its rest metric its own metric in the target, which fixes its edge lengths. Each hinge takes as its rest angle the signed angle between its two plates in the target, fixed by their unit normals and the orientation of their shared edge. Together the two determine the target up to a rigid motion. The rest metric could be read as a local field acting on one unit and the rest angle as a coupling of two units. Both are fixed in one pass by local information about the target, as the Hebbian rule fixes a coupling by the product $\xi_i^{(k)}\xi_j^{(k)}$ of the states of its two units. Unlike that rule, the encoding involves no sum over patterns, and the strength of each term is set by the elastic stiffness, not by the rest data. Recall is the relaxation of the shell from the sphere, and the pattern is read from the positions of the plates.

The analogy has three limits. The couplings connect only adjacent plates, and distant parts of the shell interact only through the enclosed gas and through contact. A rest angle takes a single value, so the membrane stores one intended pattern without crosstalk, although other mechanically stable shapes exist (Sec.~\ref{sec:headB0}). Within the limits of a material the design becomes a nonconvex optimization over all plates at once (Sec.~\ref{sec:design}), closer to supervised training than to a local Hebbian rule. Our membrane also lacks the growth and active migration of neurons. Closed membranes carrying diffusing particles with Hebbian pairwise interactions were studied in Ref.~\cite{f2m}.

For the memory to hold, every force on the stored shape must vanish, including its tangential components. A fluid membrane carries no static in-plane shear stress \cite{deserno}. Its tension and curvature elasticity, and for a fluid nematic membrane the Frank elasticity of its director and the energies of its defects, leave little freedom to hold a shape as irregular as a face without support. An elastic sheet carries in-plane shear stress and can hold such a shape under its own forces.

\begin{figure}[htbp]\centering
\includegraphics[width=\linewidth]{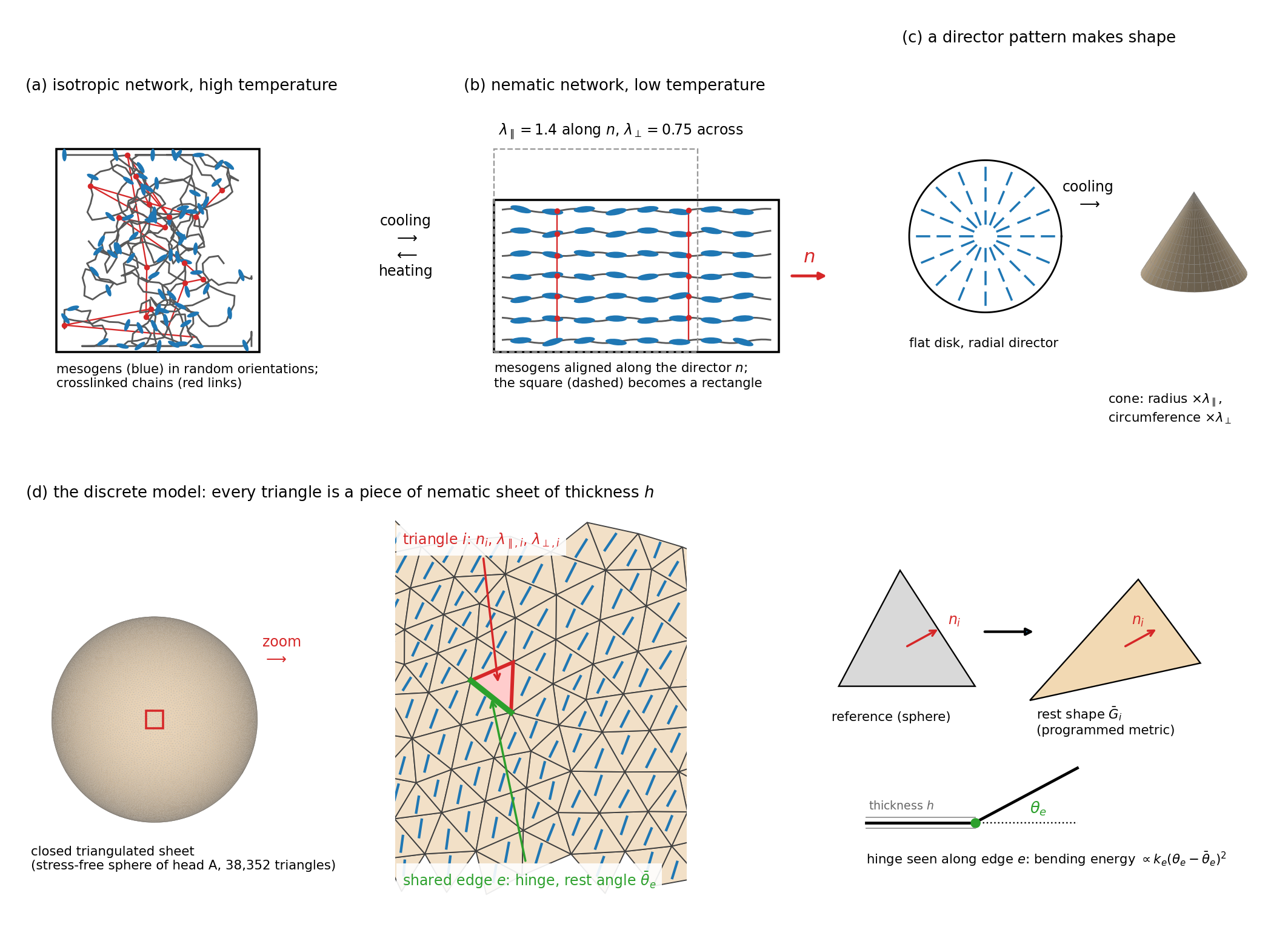}
\caption{Nematic elastomer sheets and their discrete model. (a) Above the nematic-isotropic transition the mesogens (blue) on the crosslinked chains (gray, crosslinks red) are randomly oriented. (b) Below it they align along the director $n$, and a square (dashed) becomes a rectangle with stretches $\lambda_\parallel=1.4$ along $n$ and $\lambda_\perp=0.75$ across (illustrative values). (c) A radial director turns a flat disk into a cone, since the radius grows by $\lambda_\parallel$ and the circumference by $\lambda_\perp<\lambda_\parallel$. (d) The stress-free sphere of head A with 38,352 triangles (left), and a zoom (middle) in which every triangle $i$ carries its director (blue) and two stretches, and every shared edge $e$ is a hinge with rest dihedral angle $\bar\theta_e$. Right, top: on cooling the triangle takes its rest shape $\bar G_i$. Right, bottom: a hinge of thickness $h$ resists changes of its dihedral angle $\theta_e$ away from $\bar\theta_e$.}\label{fig:nematic}
\end{figure}

We therefore place the shape information in the material of an elastic membrane, a nematic elastomer (Fig.~\ref{fig:nematic}). Its crosslinked polymer chains carry mesogens, stiff rod-like molecular groups a few nanometers long of the kind that form liquid crystals. Above the nematic-isotropic transition temperature the mesogens point in random directions and the network is isotropic (Fig.~\ref{fig:nematic}a). Below it they align along a common axis. The unit vector $n$ along this axis is the director, and $n$ and $-n$ describe the same state because the rods have no head or tail. The aligned mesogens stretch the chains along $n$, so the network elongates along $n$ and contracts across it (Fig.~\ref{fig:nematic}b). A director that varies across a sheet makes different parts change shape differently, and the sheet curves although no force bends it (Fig.~\ref{fig:nematic}c). In such a monodomain the two stretches are tied to each other. A polydomain elastomer, deformed in its soft state and fixed by a second crosslinking, can instead be programmed with two independent stretches within a range set by the material \cite{barnesbiggins}, and the principal axis of its programme is then an effective strain axis rather than the director of one domain. We discretize a closed sheet into triangles, each with its own programmed axis and stretches, and with a rest angle at every shared edge (Fig.~\ref{fig:nematic}d).

Our membrane is a closed shell of such an elastomer, divided into these plates, that encloses a gas or is vented to the room. Its wall consists of two bonded layers, each programmable plate by plate with any spontaneous stretching that the elastomer admits. The mean of the two layers of a plate sets its rest metric, and their difference sets its spontaneous curvature, from which the rest angles between adjacent plates follow (Sec.~\ref{sec:levels}). The programme makes the head a stable equilibrium, which the shell holds at room temperature under its own forces, with no field, scaffold or pressure difference. The layer stretches stay within the range of a polydomain liquid crystal elastomer, the wall is 1~mm thick, the plates keep their material volume, and the shell is prepared, sealed or vented, and cooled with ordinary laboratory equipment (Sec.~\ref{sec:fabrication}).

Aharoni et al.\ programmed a flat nematic sheet with a free edge to develop into a human face \cite{aharoni}, the closest precedent to our work. Our membrane differs from that sheet in three ways. It is closed and starts as a sphere, so it has no free edge. It encloses a medium that resists compression. Distant parts of its surface, such as an ear and the scalp or the two lips, nearly touch in the target.

We address two questions. The first is encoding: which programme makes the head a stable equilibrium, and which of these programmes a real material can carry. The second is access: whether the membrane, started from a sphere, reaches the head by cooling, and if not, what in the target or the material prevents it.

Sculpting has three stages. The first is computational. Giving every triangle and edge the metric and angle of the target makes the head an equilibrium with zero elastic energy. The design becomes nontrivial when the programme must lie within the range of a material, when distant parts of the surface come into contact, and when the head must be stable with a margin.

The second stage is fabrication. The programme is off in the hot sphere, which is stress-free, and fully on at room temperature, where the head is stable and free of stress, or carries a small locked-in stress for the designs within the material limits (Sec.~\ref{sec:design}). The shell is therefore cast as a sphere and programmed, in a polydomain elastomer by holding the sphere in a fixture of the target during a second crosslinking \cite{barnesbiggins,barnesverduzco}, in a monodomain elastomer by writing a director triangle by triangle \cite{ambulo,kotikian,ware,aharoni}. It is sealed hot, so that its air balances the atmosphere at the volume of the cooled head, or vented through a pinhole. The third stage is retrieval. The shell is heated until it is round and then cooled, every triangle acquires its programmed shape, and the membrane relaxes to the head, which it holds at room temperature and atmospheric pressure.

Our simulations cover two of three levels of description, and none has yet been tested in experiment. The first is an ideal effective shell whose triangles carry independent rest metrics and rest angles. The second is a candidate material, a layered polydomain nematic elastomer, which admits only certain rest metrics and curvatures (Sec.~\ref{sec:levels}). The main designs of both heads are constructed at this level (Sec.~\ref{sec:design}). The third is a physical prototype, with a measured response, assembly imperfections and environmental loads. The ingredients of the second level have been demonstrated separately but not in a closed shell the size of a head, and Sec.~\ref{sec:fabrication} describes a possible route and a sequence of experiments.

\begin{figure}[htbp]\centering
\includegraphics[width=\linewidth]{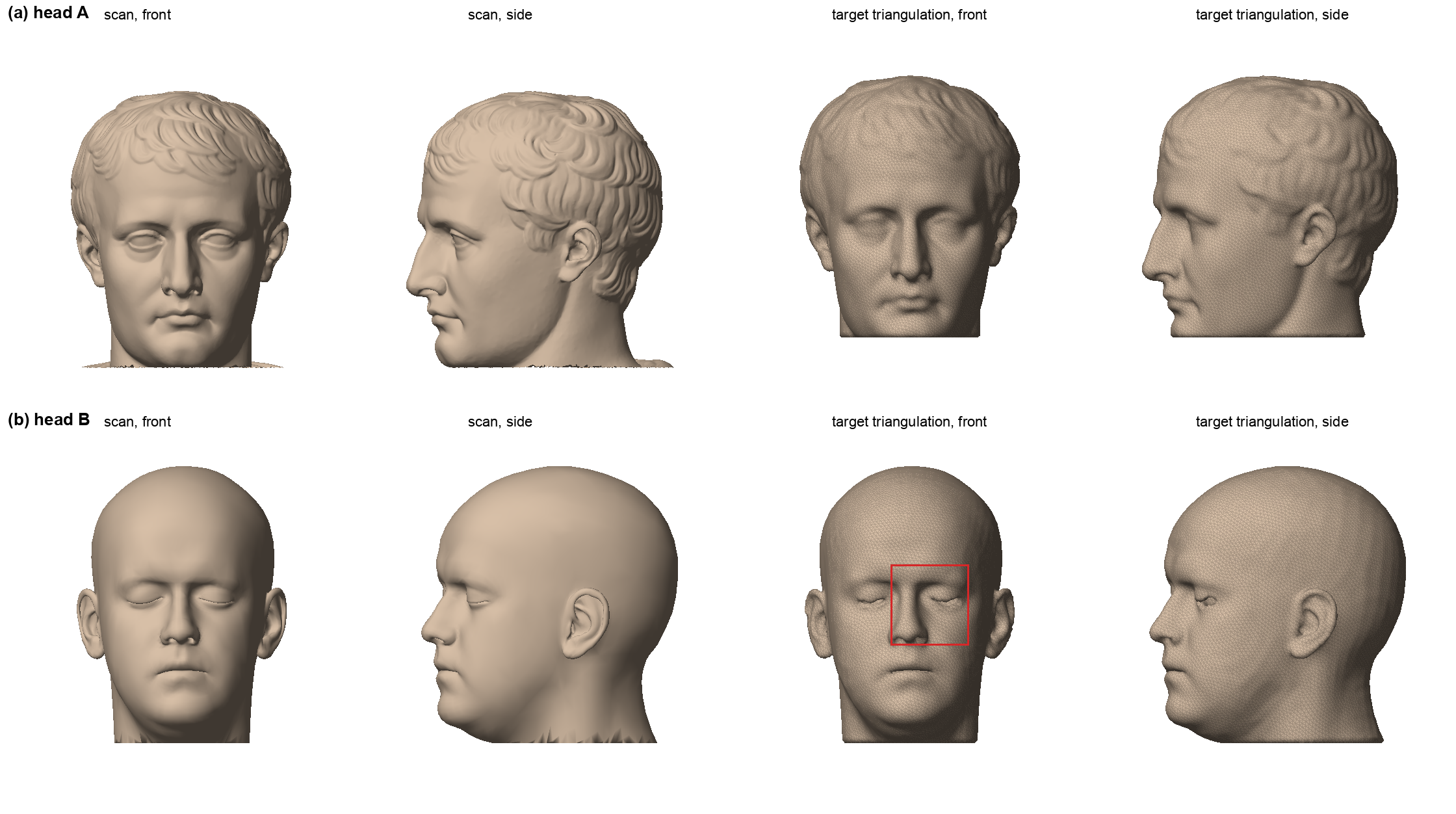}
\caption{The two targets. (a) Head A, a marble bust of Napol\'eon I by Fran\c{c}ois Joseph Bosio (before 1807, Nouveau Mus\'ee National de Monaco), scaled to the height of head B, and target A, a 38,352-face triangulation of a closed reconstruction of the bust cut through the neck below the jaw. (b) Head B, the Lee Perry-Smith / Infinite-Realities head scan closed at the neck, and target B, its 38,332-face triangulation with visible edges drawn. The red window marks the region of Fig.~\ref{fig:scheme}a. Scan A from the free archive threedscans.com, initiated by Oliver Laric. Scan B by Lee Perry-Smith / Infinite-Realities, CC BY 3.0.}\label{fig:target}
\end{figure}

We present two targets of increasing complexity (Fig.~\ref{fig:target}). Head A is a bust whose eyes and lips are carved into the stone. Its relief is rich, but its surface nowhere folds back on itself and no two distant parts of it touch. Designed within the bounds of the candidate material, the shell forms it from the sphere by cooling. Head B, a scan, requires local folds of the membrane at its closed eyelids, closed lips, ears and nostrils.

Cooling does not reach the scan of head B. Each closed eyelid or lip is a thin sheet folded back against another, and to form it the shell must fold a patch inward, against the outward curvature of the starting sphere. A buckling patch of a curved shell can go either way, as the dimple of a ping-pong ball can be pressed in or popped out, and in our runs the pockets behind the eyelids and the cavity behind the lips turn inside out and bulge from the face. The shell comes to rest in this wrong shape, which is a stable equilibrium (Sec.~\ref{sec:headB0}). The scan also lies beyond the bounds of the material, since its lips are closer together than the wall is thick. With the eyelids and lips sealed and the creases rounded on the millimeter scale, a design within the bounds forms the rounded head B by cooling (Sec.~\ref{sec:roundedcool}).

\textbf{Our contribution.} Assigning the rest data of a known target to every face and hinge is elementary, and we do not claim that inverse design or geometric imprinting is new. Our contribution is access, the retrieval of the target from a sphere by a thermally driven release, studied together with the material, contact and stability constraints under which the target remains a stable equilibrium without a sustaining field or pressure difference. A target that is a stable minimum of the final potential, even its global minimum, is not reached unless a stable branch of minima of the cooling potential connects it to the hot sphere and the lagging shell stays in its basin. The results are the following.
\begin{itemize}
\item We separate encoding from retrieval. Within the material limits we pose the design of both heads as one constrained optimization over the layer programmes of all plates, regularized by the least locked-in stress and not convex, and we show that the uniqueness relevant to retrieval is that of the stored shape rather than of the programme.
\item We assess physical realizability with a facewise material-demand diagnostic based on relaxed polydomain programming \cite{barnesbiggins}, a two-layer test of the bend programme, the weight of the shell and the sealing of the enclosed air. A bounded programme of the smoothed folded head stores no stable head. A rounded version, whose surface lies on average 0.14~mm from the scan (3.5~mm in the symmetric rms distance, since the slits are removed), with a sphere map that leaves every face room for its bend programme, is stable for an ideal polydomain model with an assumed $\lambda_{\rm s}=3$ and a wall of 1~mm (Sec.~\ref{sec:headBmat}). It removes the narrow eye and mouth slits and thin ear rims of the scan, and 16\% of the scan area lies more than 1~mm from it. Head A is designed within the same bounds, with every rest angle provided by two admissible layers, although six hinges at its ears are curved more sharply than a 1~mm wall allows (Sec.~\ref{sec:headA}).
\item Both heads designed within these bounds are recovered from their spheres by cooling (Sec.~\ref{sec:headA}). Under room conditions the recovery survives dents of the start, fabrication errors of about 2\% in the stretches of every face, with director errors of several degrees, and three times faster cooling (Sec.~\ref{sec:robust}). Uniaxial nematic programmes of head A, with or without fixed material volume, are recovered in the same way (Sec.~\ref{sec:headAnematic}). If the wall follows its programme without lag and the cooling constant $t_c$ is 3 minutes, as in still air, a head forms in about 8 minutes. The mechanical time scale is not calibrated.
\item For the scan of head B we follow the minima of the cooling potential by continuation in the activation. The minima that carry the shell lead to wrong states, while the branch of the head is stable only from near the sphere on and is never occupied, so slower cooling cannot bring the shell to the head (Sec.~\ref{sec:dynamics}).
\end{itemize}

Section~\ref{sec:related} below places the work in the literature. Section~\ref{sec:model} presents the theory: the target and its reference sphere, the elastic energy and the material limits, the gas and contact interactions, the cooling protocol, and the dynamics of the shell in the changing landscape. Section~\ref{sec:design} poses the inverse design under the material limits, shows that the scan of head B cannot be stored within them, and rounds it until it can. Section~\ref{sec:release} retrieves the heads by cooling, tests the retrieval against perturbations of the start, the programme and the cooling, and estimates its physical time. Section~\ref{sec:discussion} discusses physical feasibility and extensions by magnetized plates and active control. Appendices~\ref{sec:notation}, \ref{sec:unconstrained} and \ref{sec:ledger} give the notation, the inverse design without material constraints, and the parameters of the model.

\subsection{Related work}\label{sec:related}
Three streams of work bear directly on ours. The first is shape programming by a prescribed metric. A gel sheet that swells by different amounts at different points has no stress-free embedding and buckles into a surface close to its prescribed metric \cite{klein}, a non-Euclidean plate whose energy measures stretching and bending from a reference metric and a reference curvature \cite{efrati}. In nematic elastomers the director writes the reference metric. Director fields written into flat sheets generate Gaussian curvature \cite{modes}, the metric of a general director field and its inverse were derived for surfaces of revolution \cite{aharoni2014}, Aharoni et al.\ solved the inverse problem for arbitrary surfaces \cite{aharoni}, and digitally written alignment has since formed faces with high fidelity \cite{zhai2022}. For growing bilayers, van Rees et al.\ gave growth metrics that turn any reference surface into any target \cite{vanrees}. Polydomain elastomers programmed by a second crosslinking \cite{barnesbiggins,barnesverduzco} are the material model of our designs. These works start from an open sheet. Ours starts from a closed sphere, and its reference curvature is written by two layers.

The second stream is the design of closed shells. Sharma et al.\ actuated hollow nematic elastomer shells whose deformation is set by the defects of their director field \cite{sharma2021}. In computational design, Ly et al.\ computed the rest shape that makes a target shell a stable equilibrium under gravity and frictional contact \cite{ly2018}, Skouras et al.\ designed balloons and inflatables whose inflated shape matches a target \cite{skouras2012,skouras2014}, and Guseinov et al.\ programmed self-actuated shells to follow prescribed paths without self-collision \cite{guseinov2020}. These shapes are held by a pressure difference or reached along a prescribed actuation path. In the work of Guseinov et al.\ the temporal sequence of actuation is itself a design variable. In ours a single uniform temperature drives every plate, and the order in which the features form follows from the material through the evolving energy landscape. Ours is stored at pressure balance with no sustaining field, is prepared as a hot sphere, and must reach a target with near self-contacts by cooling.

The third stream is memory and learning in matter. Disordered and driven matter retains memories of its preparation \cite{keim,mungan}, and mechanical metamaterials store shapes in multistable unit cells, such as pre-buckled beams, bistable shells and origami vertices, that hold one bit each \cite{bertoldi,alu}. In our shell multistability appears only collectively. A dent that can sit inward or outward, or lips that can close or turn out, act as bistable elements made of many triangles, and the release from the sphere must set each in the right state (Sec.~\ref{sec:headB0}). Self-assembling mixtures with designed specific interactions store several structures, each retrieved by nucleation, as an associative memory \cite{murugan}. In physical learning the parameters of a material are adjusted by local rules, as in the coupled learning of elastic networks \cite{stern2021,altman2024} and in metamaterials that learn target shape changes \cite{du2026}. Ours are computed before fabrication by a global design.

The retrieval itself is the motion of a dissipative system in a slowly changing landscape of minima, a setting with a long history. The response of a stable minimum to a change of a control parameter is the nonaffine response of amorphous solids under quasistatic shear, interrupted by plastic events where a soft mode loses stability \cite{maloney2006}. In slowly driven noisy systems, a stable state is tracked with a lag, a bifurcation is delayed by finite driving and advanced by noise \cite{berglundgentz}, and the classification of tipping into bifurcation-, noise- and rate-induced types \cite{ashwin2012} distinguishes the ways a system can leave its state. Following a metastable state under annealing shows that cooling need not reach the ground state \cite{krzakala2010}. These works analyze landscapes that are given. We design the material so that the landscape it produces under cooling carries a sphere to a chosen target.

\section{Theory of a programmable nematic membrane}\label{sec:model}
\begin{figure}[htbp]\centering
\includegraphics[width=\linewidth]{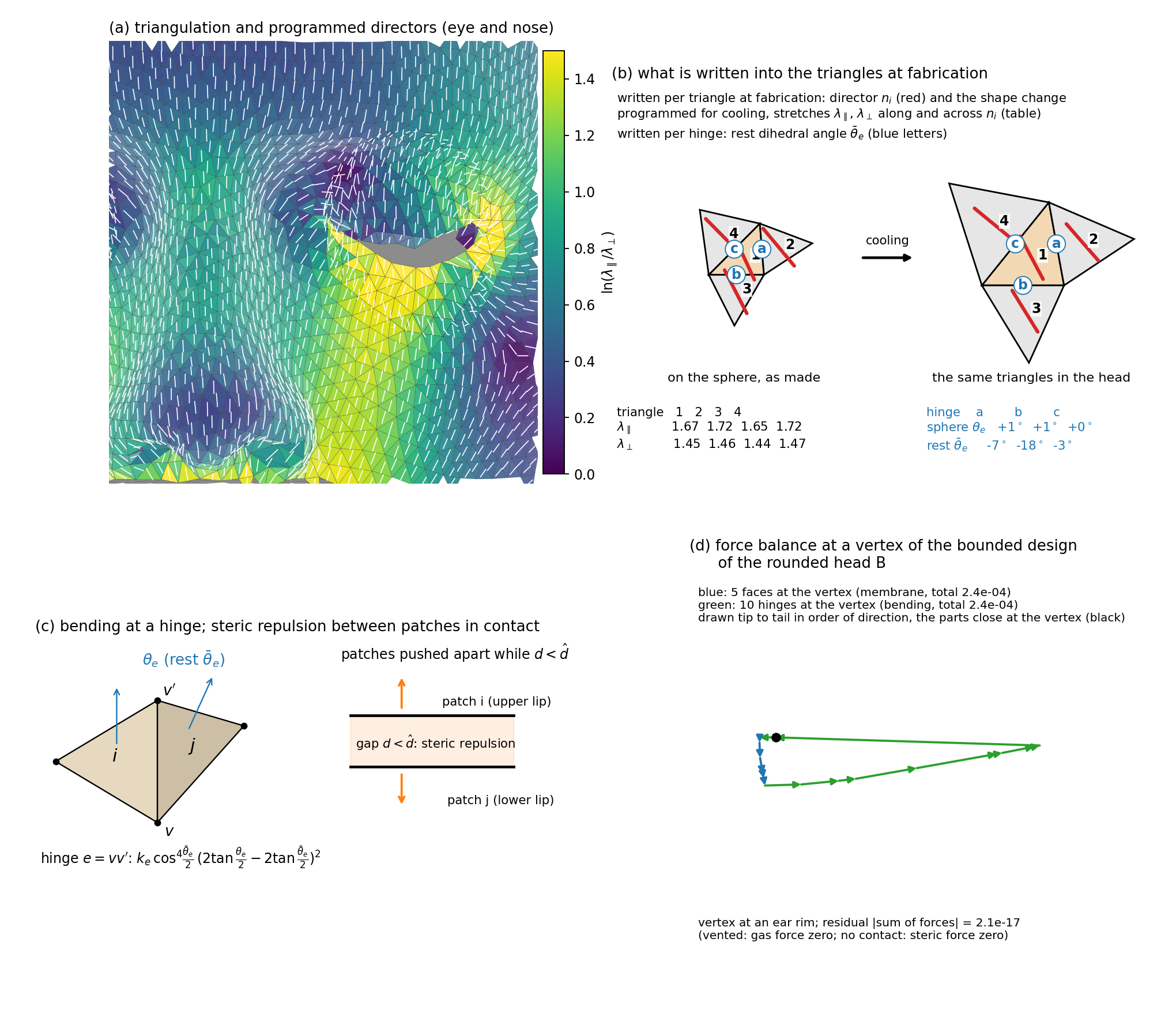}
\caption{The programmed shell, shown on head B. (a) Target triangulation around the eye and nose (window in Fig.~\ref{fig:target}b), with the director of each face (white), colored by $\ln(\lambda_\parallel/\lambda_\perp)$, for the baseline design of Appendix~\ref{sec:unconstrained}. The gray faces are the pocket behind the open slit of the eye, seen through the slit, and a few faces under the nose at the bottom edge that face away from the viewer. (b) Programme of four neighboring triangles on the sphere (left) and in the head (right): director $n$ (red), stretches $\lambda_\parallel$, $\lambda_\perp$ (left table), and rest angle $\bar\theta_e$ of each shared edge a to c beside its angle on the sphere (right table). (c) Left: a hinge $e=vv'$ of faces $i$ and $j$, with dihedral angle $\theta_e$ and rest value $\bar\theta_e$. Right: two distant patches touching in the head repel sterically below the range $\hat d$ of Eq.~\eqref{eq:steric}. (d) Forces at a vertex on the rim of an ear of the rounded head B, for its bounded design (Sec.~\ref{sec:boundedB}), at the vertex with the largest membrane force. The membrane force is split into the parts of the five faces at the vertex (blue), and the bending force into those of the ten hinges whose bending energy depends on it (green). Drawn tip to tail in order of direction, in the plane of their two largest directions, the parts close at the vertex. The membrane and bending forces, $2.4\times10^{-4}$ each, are equal and opposite and cancel to $2\times10^{-17}$. The gas and steric forces vanish at the head, since the shell is vented and no patches touch, so these two forces alone balance and lie on one line.}\label{fig:scheme}
\end{figure}

Figure~\ref{fig:scheme} shows the model on head B. The shell is a triangulated closed surface. Each triangle carries a programmed nematic director and two spontaneous stretches (Fig.~\ref{fig:scheme}a,b), and each interior edge a rest dihedral angle (Fig.~\ref{fig:scheme}c). Distant patches that touch in the head repel sterically. The programme is designed so that all forces on every vertex of the head cancel (Fig.~\ref{fig:scheme}d). Appendix~\ref{sec:notation} lists all symbols with the place where each is defined.

The theory serves two questions, which we keep apart throughout. The first is encoding: which programme makes the target a stable equilibrium of the shell. It uses the energies of this section and the inverse design of Sec.~\ref{sec:design}. The second is access: whether the shell reaches the target from the sphere by cooling. It uses the dynamics, the cooling protocol and the stability analysis at the end of this section, and the retrieval experiments of Sec.~\ref{sec:release}. The model is first stated at the ideal level of Sec.~\ref{sec:intro}. Section~\ref{sec:levels} restricts it to what a candidate material provides, a layered wall whose two layers on every face carry admissible stretches, and Sec.~\ref{sec:design} poses the inverse design under these restrictions and applies it to both heads.

\subsection{Target surface, triangulation and reference sphere}
We use two targets (Fig.~\ref{fig:target}). Target A is built from a scanned marble bust of Napol\'eon I, scaled to the height of the head of target B and closed by screened Poisson reconstruction \cite{kazhdan2013}, which keeps the larger curls of the hair and smooths the finer ones. It is cut through the neck below the jaw, closed by a flat cap and remeshed isotropically. Its triangulation has 19,178 vertices and 38,352 faces, area $14.92$, volume $4.48$ and area-equivalent radius $R=1.090$. Its carved relief (hair, jaw line, eyelids) covers the whole surface. Target B is built from the Lee Perry-Smith / Infinite-Realities head scan, truncated at the neck and closed by a cap. Its triangulation has 19,168 vertices and 38,332 faces and keeps the ears, the closed eyelids and the closed lips of the scan. Its area is $A_\star=16.98$, its enclosed volume $V_\star=3.95$ and its area-equivalent radius $R=1.162$. The scan is distributed under \href{https://creativecommons.org/licenses/by/3.0/}{CC BY 3.0}.

The key difference between the targets is folding. In the marble the lips meet along a groove and the eyelids are smooth bulges without a gap behind them, so the reconstructed surface never folds back on itself and no two distant parts of target A come closer than 0.05. The scan of a living head records each eyelid and lip as a thin sheet meeting its partner along a slit, and the ears as thin flaps close to the scalp. In target B these become nearly touching sheets, 1,202 pairs of faces, on 247 faces, that are closer than 0.05 in the head but more than 0.3 apart on the sphere. They must fold inward when the shell forms the head from a sphere, as must the nostrils, resolved as deep cavities. We compare the hinge curvature, the dihedral angle divided by a third of the summed heights of the two faces over the shared edge. A curvature above $20/R$ occurs at 7.4\% of the hinges of head A and 3.8\% of head B. The 99th percentile is $42/R$ for head A and $48/R$ for head B, and the maximum $105/R$ and $223/R$, the latter at the corner of the mouth. Head A thus has at least as much bending relief as head B, but no folds.

The folds also show on the reference sphere. The low-distortion map of Sec.~\ref{sec:model} enlarges the small triangles at the corners of the mouth of target B up to 6.9 times in area, so a few large facets make its sphere locally polyhedral, with hinges folded by up to $82^\circ$, whereas no hinge of the sphere of target A is folded by more than $2.5^\circ$. The rms logarithmic stretch of the registration is 0.14 for target A and 0.47 for target B. The softest mode of the designed head (Sec.~\ref{sec:design}) relaxes at the lowest rate $\rho_{\min}$ of the eigenproblem of Sec.~\ref{sec:dynamics}, which weights each vertex by its drag and so removes most of the dependence on mesh size. The rate is 0.059 for head A, sealed, and $3.2\times10^{-4}$ for head B, vented. Head A is thus the simpler case, with rich relief but no folds, close to its sphere and with a stiff stable state. Head B is the harder one, with thin, nearly touching features and a soft stable state.

The reference state is a sphere of the same area, onto which every vertex of the head is mapped with fixed connectivity. A map inherited from mesh construction is unusable, since 1\% of its triangles would stretch more than 160-fold to reach the head. The shape of a face is described by its edge Gram matrix. For face $i$ with vertices $v_0,v_1,v_2$, taken in a fixed order, at positions $X$,
\begin{equation}
 G_i(X)=\mathsf E_i^{\mathsf T}\mathsf E_i,\qquad \mathsf E_i=\big(X_{v_1}-X_{v_0},\;X_{v_2}-X_{v_0}\big),
 \label{eq:gram}
\end{equation}
where the $3\times2$ matrix $\mathsf E_i$ has the two edge vectors of the face as its columns. The $2\times2$ matrix $G_i$ holds their squared lengths on its diagonal and their scalar product off it, so it fixes the shape of the face up to a rigid motion, and $\det G_i=4A_i^2$, with $A_i$ the area of the face. Between two states $X$ and $X'$ the eigenvalues of $G_i(X)^{-1}G_i(X')$ are the squares of the principal stretches of the face. We minimize the symmetric Dirichlet energy $\sum_i A_i^\star[\operatorname{tr}(G_i^{\star-1}S_i)+\operatorname{tr}(S_i^{-1}G^\star_i)]/2$ over the sphere positions, where $G^\star_i=G_i(X^\star)$ and $A^\star_i$ are the Gram matrix and area of face $i$ on the head, $X^\star$ the vertex positions of the head, and $S_i$ the Gram matrix of the face on the sphere. With $s_1,s_2$ the singular values of the map of a face, each term equals $A^\star_i(s_1^2+s_2^2+s_1^{-2}+s_2^{-2})/2$. This energy was introduced for bijective mesh parameterization by Smith and Schaefer \cite{smith} and is widely used for locally injective maps \cite{slim}. It diverges when a sphere triangle collapses, but on a sphere a triangle can turn over through a thin sliver on a great circle without collapsing. We therefore add an orientation barrier, $A^\star_i(|q_i|/q_i\cdot\hat z_i-1)$, where $q_i$ is the cross product of the two edge vectors of the sphere triangle and $\hat z_i$ the unit direction of its centroid. The barrier vanishes for small tangent triangles and diverges before a triangle turns over.

For target B the minimization reaches an rms logarithmic stretch of 0.47, with a 99th-percentile stretch of 3.4 and a largest of 18. For target A no usable sphere map exists to start from. We remove the star of the top vertex, embed the remaining disk in the plane by Tutte's barycentric map, which is injective for a convex boundary \cite{tutte}, and lift it to the sphere by inverse stereographic projection. From this start, with 1\% of the triangles stretched more than 890-fold, the minimization reaches a largest stretch of 1.7 and an rms logarithmic stretch of 0.14. Since the registration is a numerical optimization, we check its outcome directly. On every sphere map used in this paper all faces are positively oriented and their signed solid angles sum to $4\pi$, so the map has degree one and covers the sphere exactly once. The orientation test is well defined because every face is small: on the maps of the final designs its edges subtend at most $3.3^\circ$ at the center ($14^\circ$ on the map of target B), so no face passes near the origin or joins antipodal points. Positive orientation does not bound distortion, so we also record the quality $4\sqrt3A_i/\sum l^2$ of the sphere triangles, with $l$ their edge lengths, which is 1 for an equilateral triangle. The smallest face of the sphere has a solid angle of 0.35 times the mean for target A, 0.085 for target B, and 0.012 for the map of the smoothed target registered for $\lambda_{\rm s}=3$ (Sec.~\ref{sec:whynot}), which trades regularity for admissibility. The smallest quality is 0.58 for target A and 0.071 for target B, with 1\% of the faces of target B below 0.26. The map of the rounded head B of Sec.~\ref{sec:rounded} is as regular as that of target A, with a smallest quality of 0.51 and 99\% of its faces above 0.82.

\subsection{Elastic energy of the nematic membrane}\label{sec:energy}
Let $G_i=G_i(X)$ be the Gram matrix of Eq.~\eqref{eq:gram} of face $i$ in the current state and $\bar G_i$ its programmed rest value, the Gram matrix of the stress-free shape of the face once the programme is fully on. The sheet is an incompressible neo-Hookean elastomer of shear modulus $\mu$ and thickness $h$, with energy
\begin{equation}
 H_{\rm m}=\sum_i\frac{\mu h\bar A_i}{2}\left[\operatorname{tr}(\bar G_i^{-1}G_i)+\frac{\det\bar G_i}{\det G_i}-3\right],
 \label{eq:membrane}
\end{equation}
where $\bar A_i$ is the rest area. With principal stretches $\lambda_1,\lambda_2$ of the face relative to its rest shape, the bracket equals $\lambda_1^2+\lambda_2^2+\lambda_1^{-2}\lambda_2^{-2}-3$, the strain energy of an incompressible neo-Hookean membrane with thickness stretch $(\lambda_1\lambda_2)^{-1}$ \cite{ogden}. Writing it relative to a programmed metric $\bar G_i$ follows the neoclassical theory of nematic elastomers \cite{warner}. The energy vanishes only for $G_i=\bar G_i$ and diverges as a face loses its area, so no numerical area floor is needed. We use $\mu h=1$ and $h=0.02$, so $h/R=0.017$. Since $h$ is the same in every state, the rest volume $h\bar A_i$ of a face changes with its rest area, a property of the ideal model rather than of a real material. Most designs keep face areas within a factor of two of the sphere, and we retain constant thickness as the ideal baseline. Section~\ref{sec:levels} gives the law of fixed material volume, used by the design of Sec.~\ref{sec:headBmat}.

A neo-Hookean solid, the simplest model of rubber elasticity, is a network of Gaussian chains with free energy per unit volume $(\mu/2)(\operatorname{tr}\mathsf F^{\mathsf T}\mathsf F-3)$ under a deformation gradient $\mathsf F$, where $\mu=n_{\rm s}k_{\rm B}T$ is set by the number density $n_{\rm s}$ of network strands \cite{treloar}. Near incompressibility, $\det\mathsf F=1$, gives the membrane form above. In a nematic elastomer the strands carry orientationally ordered mesogens and are elongated or flattened along the director $n$. The neoclassical theory replaces $\operatorname{tr}\mathsf F^{\mathsf T}\mathsf F$ by $\operatorname{tr}(\ell_0\mathsf F^{\mathsf T}\ell^{-1}\mathsf F)$, where $\ell$ is the step-length tensor of the strands, uniaxial about the director, and $\ell_0$ its value at crosslinking. If the director stays fixed in the material, this is a neo-Hookean energy measured from the spontaneous deformation $(\ell\ell_0^{-1})^{1/2}$. The programmed metric $\bar G_i$ is this spontaneous deformation, and it grows with the nematic order parameter as the material is cooled from the isotropic phase. Equation~\eqref{eq:membrane} therefore omits soft elasticity, by which a director free to rotate relative to the network accommodates some deformations at very low stress, and the Frank elasticity of director gradients, which is small for thin sheets. A fixed director describes densely crosslinked liquid crystal polymer networks \cite{modes} and the programmed sheets of Refs.~\cite{aharoni2014,aharoni}.

Our shell also differs from other membranes with nematic order. In a fluid membrane, such as a bilayer of tilted lipids, the director field lives on a surface without shear modulus. Such a membrane has bending (curvature) elasticity, Frank elasticity of the director and the energies of topological defects of total charge $+2$ on a closed surface of spherical topology, through which director and shape are coupled, but no in-plane shear elasticity \cite{mackintosh}. Nematic liquid crystal shells are fluid as well, and their structure is set by the defects of the director field \cite{lopezleon}. In a nematic elastomer the order is written into a solid network and acts through the in-plane metric, which allows the shell to carry static in-plane shear stresses.

Bending acts at each interior edge $e$ through the signed dihedral angle $\theta_e$ and its rest value $\bar\theta_e$,
\begin{equation}
 H_{\rm b}=\sum_e k_e\cos^4\!\tfrac{\bar\theta_e}{2}\left(2\tan\tfrac{\theta_e}{2}-2\tan\tfrac{\bar\theta_e}{2}\right)^2,\qquad
 k_e=c_b\kappa_{\rm b}\frac{\bar l_e^2}{\bar A_a+\bar A_b},\qquad \kappa_{\rm b}=\frac{\mu h^3}{3}.
 \label{eq:bending}
\end{equation}
Each shared edge defines a discrete bending element, conventionally called a hinge. In a continuous wall its rest angle represents the spontaneous curvature of the adjacent material, not an independent mechanical joint. Here $\bar l_e$ is the rest edge length and $\bar A_a,\bar A_b$ are the rest areas of the two faces at the edge. When the rest metrics of the two faces give the shared edge different lengths, $\bar l_e$ is their mean weighted by the rest areas of the faces. With this weight the hinge energy is the discrete shell energy of Grinspun et al.~\cite{grinspun}, and the angle measure $2\tan(\theta_e/2)$ follows the hinge model of Garg et al.~\cite{garg}. Our prefactor $\cos^4(\bar\theta_e/2)$ makes the energy $k_e(\theta_e-\bar\theta_e)^2$ for small deviations at any rest angle, and it diverges as $|\theta_e|\to\pi$, when adjacent faces would fold into each other. The bending modulus $\kappa_{\rm b}=\mu h^3/3$ is that of an incompressible plate, with Young's modulus $3\mu$ and Poisson ratio $1/2$ \cite{landau}. The constant $c_b$ makes the bending energy of a sphere equal to $(\kappa_{\rm b}/2)\int|b|^2\,\dd A$ with $b$ the second fundamental form. Calibrated on the fabricated spheres of our designs, $c_b=0.71$ to 0.72. This calibration fixes the scale of the hinge energy on a sphere only. On patches of the same meshes bent into cylinders and saddles, the calibrated hinge energy exceeds $(\kappa_{\rm b}/2)\int|b|^2\,\dd A$ by factors of 1.39 and 1.93, nearly independent of the radius of curvature between 2.5 and 50~mm, and by 2.2 for the saddle at $15^\circ$ per hinge. This reference is not the isotropic plate energy. For a change of curvature $\Delta\mathsf b$ the plate energy per area is $\tfrac12D_{\rm P}[(1-\nu_{\rm P})\|\Delta\mathsf b\|^2+\nu_{\rm P}(\operatorname{tr}\Delta\mathsf b)^2]$ with $D_{\rm P}=E_{\rm Y}h^3/[12(1-\nu_{\rm P}^2)]$, which equals $\kappa_{\rm b}$ for $\nu_{\rm P}=1/2$, and it is 1.5, 1 and 0.5 times the reference for spherical, cylindrical and saddle bending \cite{landau}. Relative to the plate energy, the calibrated hinge energy is thus 0.67 on spheres, 1.39 on cylinders and 3.9 on saddles. The hinge model approximates a different, effective curvature law that is stiffer against bending that is not spherical, a property of this discrete form on irregular triangles rather than of the resolution, and no single calibration matches all three modes. Halving all hinge stiffnesses unbalances the stored heads of Sec.~\ref{sec:headBmat}, whose membrane and bending forces balance each other, so we relax each to the nearest equilibrium of the modified energy. The layer design of head A moves by $D=3\times10^{-5}$, at most 0.4~mm at the ears, and the bounded design of the rounded head B by $D=1\times10^{-5}$, at most 0.04~mm. Both relaxed heads are stable, with lowest relaxation rates of 0.025 and 0.037 against 0.045 and 0.069 with the calibrated stiffnesses. At large hinge angles on coarse faces the hinge energy is an effective model rather than a controlled thin-shell expansion. All weights are computed from the programmed rest geometry.

\subsection{Levels of description and attainable programmes}\label{sec:levels}
The energies above define the ideal level of description of Sec.~\ref{sec:intro}, with an independent rest metric $\bar G_i$ on every face and rest angle $\bar\theta_e$ on every hinge. A candidate material, the second level, restricts both. We take the wall to be a laminate of two bonded layers of equal thickness and stiffness, each programmable face by face with any spontaneous deformation in the range of the elastomer. A programme then encodes any stretching of a face within the limits of Eq.~\eqref{eq:admissible} below, and a curvature set by the difference of the two layers. The principal axis of $\bar G_i$, which we call the director, is the axis of the spontaneous deformation of the face. In a monodomain elastomer it is the director of the mesogens, and in a polydomain elastomer an effective strain axis.

For a monodomain nematic elastomer with the director in the plane of the sheet, incompressibility gives $\lambda_\perp=\lambda_\parallel^{-1/2}$, with $\lambda_\parallel$ set by the local order \cite{warner}. Barnes and Biggins showed that an isotropic-genesis polydomain elastomer, deformed in its soft state and fixed by a second crosslinking, can be programmed with any spontaneous deformation of unit determinant whose principal stretches lie between $\lambda_{\rm s}^{-1/2}$ and $\lambda_{\rm s}$, where $\lambda_{\rm s}$ is the elongation of its monodomain on cooling \cite{barnesbiggins}. For a face with in-plane stretches $\lambda_\parallel\ge\lambda_\perp$ relative to the sphere and thickness stretch $(\lambda_\parallel\lambda_\perp)^{-1}$, the three bounds become
\begin{equation}
 \lambda_{\rm s}^{-1/2}\le\lambda_\perp\le\lambda_\parallel\le\lambda_{\rm s},\qquad \lambda_{\rm s}^{-1}\le\lambda_\parallel\lambda_\perp\le\lambda_{\rm s}^{1/2}.
 \label{eq:admissible}
\end{equation}
The smallest intrinsic elongation that admits face $i$ is
\begin{equation}
 \lambda_{{\rm s},i}^{\rm req}=\max_{\alpha}\max\big(\lambda_{\alpha,i},\lambda_{\alpha,i}^{-2}\big),
 \label{eq:sreq}
\end{equation}
with $\alpha$ running over the two in-plane stretches and the thickness stretch, and the area fraction of faces with $\lambda_{{\rm s},i}^{\rm req}\le\lambda_{\rm s}$ measures how much of a design a material of elongation $\lambda_{\rm s}$ can carry. The uniaxial relation of a monodomain is a one-parameter subset of Eq.~\eqref{eq:admissible}. Equation~\eqref{eq:admissible} describes an ideal relaxed microstructure. Residual soft modes, finite domains and embedded particles can narrow the range, so we treat $\lambda_{\rm s}$ as an assumed parameter. Two-stage programming has been demonstrated on open sheets \cite{barnesbiggins,barnesverduzco}, not on a closed spherical precursor. A programmed polydomain also keeps semisoft responses \cite{barnesbiggins}, so the single-well law of Eq.~\eqref{eq:membrane}, and the stability and kinetics computed with it, are an effective description.

The constant thickness of Eq.~\eqref{eq:membrane} lets the rest volume of a face change with its rest area. In a material of fixed volume every face keeps its volume on the fabricated sphere, where its area is $A_i^{\rm s}$, and its rest thickness is
\begin{equation}
 h_i=\frac{hA_i^{\rm s}}{\bar A_i}
 \label{eq:hfix}
\end{equation}
at every activation. The prefactor of Eq.~\eqref{eq:membrane} becomes $\mu/2$ times the material volume $hA_i^{\rm s}$, and the stiffness of a hinge scales with the cube of the mean rest thickness of its faces, so a uniform fourfold increase of all rest areas leaves the membrane weights unchanged and divides the hinge stiffnesses by 64. The actual thickness during a deformation, $hA_i^{\rm s}/A_i$, differs from the rest thickness away from the rest shape, and using the rest thickness in the hinge stiffness is a material-reference approximation.

The bend programme is restricted in the same way. A wall of two equal layers whose spontaneous logarithmic strains perpendicular to a hinge are $\bar\epsilon\pm\zeta$ has, at small strain, the natural curvature $3\zeta/h_i$ in that direction, and both layers must be admissible. For a face with programmed logarithmic strain tensor $\mathsf L_i$, written in an orthonormal frame of its sphere face, and a hinge with in-plane normal $\hat p_e$, let $\zeta_e$ be the largest $\zeta$ for which both $\mathsf L_i\pm\zeta\hat p_e\hat p_e^{\mathsf T}$ are admissible, taken as the smaller of the values of the two faces. The hinge can then be bent by
\begin{equation}
 |\Delta b_e|\le\frac{3\zeta_e}{h_e},
 \label{eq:bendcap}
\end{equation}
with $h_e$ the mean thickness of its faces from Eq.~\eqref{eq:hfix}, and the curvature is converted to a hinge angle through the distance between the face centroids. Equation~\eqref{eq:bendcap} is a conservative rank-one test of each hinge alone, not the set of curvatures that two layers can provide. One pair of layers must bend the three hinges of a face at once, and hinges that pass one by one can fail together. For $\mathsf L_i=0$ and $\lambda_{\rm s}=3$, three hinges with in-plane normals $120^\circ$ apart that each need $\zeta=0.4$ pass Eq.~\eqref{eq:bendcap}, but together they need a layer difference $0.4\,I$, whose trace exceeds $\tfrac12\ln3$.

We therefore take the layers of each face as the variables of the bend programme. Face $i$ carries one symmetric half-difference $\mathsf Z_i$, its two layers are $\mathsf L_i\pm\mathsf Z_i$, and its preferred change of curvature is $\Delta\bar{\mathsf b}_i=3\mathsf Z_i/h_i$. The rest angle of the hinge between faces $i$ and $j$ is modeled as
\begin{equation}
 \bar\theta_e-\theta_e^{\rm s}=d_{ie}\,\hat p_{ie}^{\mathsf T}\Delta\bar{\mathsf b}_i\,\hat p_{ie}+d_{je}\,\hat p_{je}^{\mathsf T}\Delta\bar{\mathsf b}_j\,\hat p_{je},
 \label{eq:layerangle}
\end{equation}
with $\theta_e^{\rm s}$ the hinge angle on the fabricated sphere, $\hat p_{ie}$ the in-plane normal of the edge in the frame of face $i$ and $d_{ie}$ the distance from the centroid of face $i$ to the edge in the target. For rank-one half-differences along $\hat p_e$, with equal distances and thicknesses on the two faces, Eq.~\eqref{eq:layerangle} reduces to Eq.~\eqref{eq:bendcap}. In general it provides more, since it uses every component of $\mathsf Z_i$ and the two faces separately, which is why it admits angles that Eq.~\eqref{eq:bendcap} cuts (Sec.~\ref{sec:boundedB}). Given $\mathsf L_i$, fitting the $\mathsf Z_i$ to the rest angles of a design, with both $\mathsf L_i\pm\mathsf Z_i$ inside Eq.~\eqref{eq:admissible} written as matrix inequalities, is a convex problem, which we solve by least squares weighted with the hinge stiffnesses. The equal-layer reduction is our own, and programming curvature through the metrics of two layers follows Ref.~\cite{vanrees}. Both Eqs.~\eqref{eq:bendcap} and \eqref{eq:layerangle} are small-strain estimates for layers of equal stiffness and thickness. If each layer keeps its own material volume, the two layers of a face with $\operatorname{tr}\mathsf Z_i\ne0$ have different thicknesses, so the equal laminate is an effective assumption. Equation~\eqref{eq:layerangle} also contracts a tensor written in the frame of the sphere face with directions and distances of the target without transporting it, and it measures the change of curvature of the curved sphere by subtracting its angle, both consistent only at small strain. A test on known cylindrical, spherical and saddle deformations of a curved reference, or a bilayer model built from the metrics of the two layers \cite{vanrees}, would validate it. For unequal layers stretching and bending couple, and at $h_e\Delta b_e$ of order one a nonlinear laminate model is needed, so a design that passes them is consistent with the linear laminate model but not certified for a manufactured wall, nor shown to be programmable into a bonded curved precursor by one fixture. Section~\ref{sec:design} poses the inverse design with these layers as variables.

\subsection{Physical realization}\label{sec:fabrication}
Our experiments are simulations. This section describes how each element of the model could be made with current materials and equipment. Each has been demonstrated separately, but not in combination in a closed shell. The triangles of the model are regions of one continuous elastomer film, each with its own director, spontaneous stretches and edge rest angles, joined with the same connectivity in the sphere and the head. Since the sphere is the stress-free reference state, making the shell has three steps, forming a stress-free sphere, writing the metric programme and writing the bend programme, each within the limits of Sec.~\ref{sec:levels}.

A flat sheet bent into a sphere would carry stress before the programme is switched on, so the first-stage network is cast between two concentric spherical molds, or deposited on a removable spherical mandrel, and lightly crosslinked there. A first prototype could instead be assembled from hemispherical films or curved panels bonded along seams that follow edges of the triangulation, provided the seams add no stress of their own. A director field constant on polygons has been analyzed as nonisometric origami \cite{plucinsky}, but our shell may carry stress and does not need its compatibility conditions.

The metric programme can be written in two ways. In a polydomain elastomer of two-stage chemistry, the lightly crosslinked sphere is deformed in its soft state into the programmed shape and held there while a second crosslinking fixes it \cite{barnesbiggins,barnesverduzco}. The material then returns to the isotropic sphere on heating and to the crosslinked shape on cooling. The tool is a fixture of the target that holds every material point of the sphere at its point of the head given by the sphere map, with registration marks or attachments, since a mold alone does not fix where each point lies along the surface. Faces outside Eq.~\eqref{eq:admissible} need a modified fixture, the nearby equilibrium of a projected programme, as for head B in Sec.~\ref{sec:boundedB}. Barnes and Biggins programmed sheets by in-plane tension, and a fixture imposing the compressions and biaxial stretches of a closed shell has not been built.

In a monodomain elastomer the director is written instead, and the stretches follow from the local order, in a uniaxial relation rather than arbitrary pairs. The shell can be printed onto the spherical mandrel by direct ink writing, whose filament aligns the mesogens along its path, so a triangle filled with parallel strokes acquires a uniform director \cite{ambulo,kotikian}. It can also be cast between spherical molds whose walls carry an alignment pattern uniform within each triangle, written by laser with features of 2~$\mu$m as by Aharoni et al.\ \cite{aharoni}, or photo-patterned \cite{ware}. In the two-stage thiol--acrylate chemistry a light-triggered second reaction fixes the alignment \cite{yakacki}, so the exposure could also vary the local order. The model triangles, with edges of 1.2 to 1.8~mm, are much larger than the filaments and alignment features.

In the polydomain route the bend programme follows from the fixture. A wall bent from the sphere into the head is stretched more on one side than on the other, by a strain difference of order $h_e\Delta b_e$, and the second crosslinking records this gradient as a natural curvature, within Eq.~\eqref{eq:bendcap}. How fully it is recorded, and how much the wall relaxes after release, must be measured on bending coupons. In the monodomain route the curvature comes from a twist of the director through the thickness \cite{aharoni} or from laminating layers with different programmes.

An experimental sequence would test one assumption per stage. Coupons of filled and unfilled material give $\lambda_{\rm s}$, the stretches for several biaxial targets, the stiffness, the hysteresis and the bending of programmed strips. A small array of programmed triangles on a curved panel then measures seams, transitions between triangles and the programmed metric. A closed shell with a smooth target, or a single fold, tests release from the sphere at pressure balance, vented and then sealed, and its repeatability over cycles. Only then follows a detailed head. An oven or a liquid bath sets the temperature of the shell, on the time scale of thermal diffusion through the wall, seconds to minutes for millimeter walls. In physical units the code measures lengths in a unit $L$ (the head has area-equivalent radius $1.17L$) and energies in $\mu h_pL^2$, with $h_p=hL$ the wall thickness.

The enclosed air is sealed in the oven at the transition temperature $T_{NI}$, at a pressure $p_{\rm seal}$. For the head to be balanced at room temperature $T_{\rm env}$ and atmospheric pressure $p_{\rm atm}$, the air must satisfy $p_{\rm atm}V_\star/T_{\rm env}=p_{\rm seal}V_{\rm sph}/T_{NI}$, where $V_{\rm sph}$ is the volume of the sphere. If the sphere is also at pressure balance when sealed, $p_{\rm seal}=p_{\rm atm}$ and
\begin{equation}
 \frac{T_{NI}}{T_{\rm env}}=\frac{V_{\rm sph}}{V_\star}.
 \label{eq:seal}
\end{equation}
For head A, $V_{\rm sph}/V_\star=1.21$ with the polyhedral volumes of its sphere map, and Eq.~\eqref{eq:seal} gives $T_{NI}=87\,^\circ$C for $T_{\rm env}=25\,^\circ$C, close to the 80~$^\circ$C transition of the two-stage thiol-acrylate nematic elastomer of Ref.~\cite{yakacki}. Head A thus needs only an oven and the room. Sealing at the transition temperature also keeps the air from cooling while the shell is still an isotropic sphere, when a 1\% pressure drop inside would already press on it with about its buckling pressure, $4\mu(h_p/R_p)^2\approx1.2$~kPa for $\mu=1$~MPa and $h_p/R_p=0.017$, the classical value for an incompressible wall, which imperfections lower. Even so, along the sealed cooling of head A with fixed material volume (Sec.~\ref{sec:headAnematic}) the air cools faster than the shell shrinks. The inside falls below the room by up to 1.3~kPa about half a minute out of the oven, stays more than 1~kPa below it until 1.5 minutes and less than 0.1~kPa below it after 19 minutes. This deficit is about the classical buckling pressure, and imperfections lower the buckling pressure of real spherical shells several times \cite{hutchinson1967}. The simulated sphere does not buckle, but a real shell may, so a sealed shell needs a slower cooling of its air or a vent during the first minutes.

For head B, $V_{\rm sph}/V_\star=1.66$ would require sealing at $222\,^\circ$C. Sealing at $T_{NI}=87\,^\circ$C at the reduced pressure $p_{\rm seal}=0.73\,p_{\rm atm}$ would balance the stored head, but the room would press on the hot sphere with 0.27~atm, far above its buckling pressure. We therefore leave the shell of head B open to the room through a pinhole and assume that its flow conductance keeps the inside pressure atmospheric during cooling and storage, which must be checked for a given hole, together with the support of the soft shell while it cools. The rounded head B of Sec.~\ref{sec:rounded}, with $V_{\rm sph}/V_\star=1.19$, could be sealed at $82\,^\circ$C, but we cool it vented as well. A vented shell is geometrically closed but not a closed thermodynamic system.

\subsection{Enclosed gas and contact interactions}\label{sec:gascontact}
The shell encloses air, which we treat as an ideal gas, and is surrounded by the room at atmospheric pressure $p_e$. In a sealed shell, as for the nematic designs of head A (Sec.~\ref{sec:headAnematic}), the air is sealed in hot, and during retrieval its temperature $T_{\rm g}(t)$ falls toward the room temperature $T_{\rm env}$ (Sec.~\ref{sec:controls}). The gas energy is
\begin{equation}
 H_{\rm g}=p_e(V-V_\star)-\frac{T_{\rm g}(t)}{T_{\rm env}}\,\Pi V_\star\ln(V/V_\star),
 \label{eq:gas}
\end{equation}
where $V$ is the enclosed volume, $V_\star$ the volume of the head, and $\Pi$ the pressure of the sealed air in the head at room temperature, with temperatures in kelvin. The amount of sealed air is fixed by this condition, so by the ideal gas law the pressure inside at temperature $T_{\rm g}$ and volume $V$ is
\begin{equation}
 p_{\rm in}=\frac{T_{\rm g}}{T_{\rm env}}\,\frac{\Pi V_\star}{V}.
 \label{eq:pin}
\end{equation}
Equation~\eqref{eq:gas} is the work against the atmosphere when the volume grows from $V_\star$ to $V$, plus the Helmholtz free energy of the enclosed air at the prescribed temperature $T_{\rm g}$ measured from the head, which is minus the work $\int_{V_\star}^{V}p_{\rm in}\,\mathrm dV'$ done by the air. Hence $\partial H_{\rm g}/\partial V=p_e-p_{\rm in}$, $H_{\rm g}$ vanishes at $V=V_\star$, and the force on the vertices is $-(p_e-p_{\rm in})\nabla_XV$, the net pressure on the surface. Since $T_{\rm g}$ is a prescribed function of time, $H_{\rm g}$ is a time-dependent potential, whose force is exact at every instant while $H$ is not conserved during the cooling.

A shell vented through a pinhole, as for the designs within the material limits, has $p_{\rm in}=p_e$ at all times and $H_{\rm g}=0$. The sealed head is stored at room temperature, $T_{\rm g}=T_{\rm env}$, and we choose $\Pi=p_e$, so the gas exerts no force at the head. It still stiffens the head through the rank-one Hessian $(p_e/V_\star)\nabla_XV\,\nabla_XV^{\mathsf T}$, which resists changes of the volume. A balanced head is also unaffected by the slow exchange of air through the elastomer. The ideal gas law holds here to about 0.1\%. The air has about a fiftieth of the heat capacity of the wall and exchanges heat with it within seconds, while the wall cools over minutes, so the air stays a few degrees warmer than the wall. We take its temperature and pressure to be uniform and its temperature to follow that of the wall with a short lag (Sec.~\ref{sec:controls}). In fast events, such as a snap-through, the air has no time to exchange heat and is stiffer by the ratio of its specific heats, 1.4, which we neglect.

Pressure is measured in units of $\mu h_p/L$, with $h_p=hL$ the physical wall thickness (Sec.~\ref{sec:fabrication}), which is $0.02\mu$ for $h=0.02$. Atmospheric pressure is therefore $p_e=5$ for $\mu=1$~MPa, the value used in our simulations, and $p_e=50$ for $\mu=0.1$~MPa. Both heads are stored at $T_{\rm env}=25\,^\circ$C and atmospheric pressure, so the pressure inside both in storage is the same physical pressure, through $\Pi=p_e$ for a sealed shell and through the pinhole for a vented one. The membrane properties may differ between the heads within the ranges of available materials, and a different modulus or thickness changes $p_e$ in model units at the same atmospheric pressure.

Two parts of the surface must not pass through each other. This is the role of the steric energy
\begin{equation}
 H_{\rm s}=\sum_p\mathcal B(d_p;\hat d_p),\qquad \mathcal B(d;\hat d)=-\kappa_s(d-\hat d)^2\ln(d/\hat d)\ \ (d<\hat d),
 \label{eq:steric}
\end{equation}
and $\mathcal B=0$ for $d\ge\hat d$. The sum runs over all vertex-triangle and edge-edge pairs $p$ of the triangulation that share no vertex, and $d_p$ is the distance between the two elements of the pair. The function $\mathcal B$ is the barrier of incremental potential contact \cite{ipc}, with $\kappa_s=10^{-3}$. Its codimensional extension treats thin shells and rods with physical thickness offsets and continuous collision detection \cite{li2021}, and its guarantees hold only when both are implemented. We implement neither and use the zero-thickness barrier with the target-dependent range described below. It diverges at contact, so the surface cannot pass through itself along a continuous path. It diverges at $d=0$ rather than at $d=\hat d_p$, so it keeps the midsurfaces from crossing but does not keep two walls from overlapping. We check the overlap of the walls separately with their current thickness (Sec.~\ref{sec:roundedcool}). The range $\hat d_p$ stands for the sheet thickness, since the midsurfaces of two sheets of thickness $h$ cannot approach closer than $h$. We take $\hat d_p$ as the smallest $r_v$ over the vertices of the pair, where $r_v$ is the smaller of $h$ and half the smallest gap of vertex $v$ to any element not incident to it, in the head and in the sphere. No pair is then within range in either state, so the steric energy adds no force at the head or the sphere and acts only when two parts of the surface come closer than in the target, for example when the shell folds onto itself. Where distant parts touch in the head, such as the closed lips and eyelids, the range is reduced to half their gap, so they carry no contact force. The ranges $\hat d_p$ thus carry geometric information about the target into the forward model, apart from the material programme, and make the barrier a regularization of zero thickness rather than a model of a wall of thickness $h$. A model of the physical wall would place the barrier on the gap $d_p-h$ and check collisions continuously over each step \cite{ipc}. For the stored head this requires that no two distant parts of the target come closer than $h$, which the closed lips and eyelids of head B violate and a target smoothed on the scale of the wall can satisfy (Sec.~\ref{sec:discussion}).

\subsection{Cooling protocol}\label{sec:controls}
Retrieval is driven by the temperature alone. The programme, the rest metric of every face and the rest angle of every hinge in the head, is written into the material once, at fabrication. The hot shell does not express it, because above the nematic-isotropic temperature $T_{NI}$ the mesogens are disordered and the wall has the rest geometry of the sphere. How much of the programme is expressed is measured by the activation $a\in[0,1]$, the nematic order parameter of the wall divided by its value at room temperature, so $a$ is the fraction of the programmed spontaneous strain that is switched on. The activation is not an additional control. We impose only the thermal history, taking the sealed shell out of the oven at $T_{NI}$ into the room, where its wall cools toward $T_{\rm env}$. The activation then follows the wall temperature through the material law of the elastomer, and the shell deforms freely under the rest data that the activation sets. The wall temperature $T_{\rm w}$, its reduced distance $\chi$ below the transition, the activation and the temperature $T_{\rm g}$ of the enclosed air evolve as
\begin{equation}
 \begin{gathered}
 T_{\rm w}(t)=T_{\rm env}+(T_{NI}-T_{\rm env})\,e^{-t/t_c},\qquad \chi(t)=\frac{T_{NI}-T_{\rm w}(t)}{T_{NI}-T_{\rm env}},\\
 a(t)=\frac{(\chi^2+\chi_s^2)^{\beta/2}-\chi_s^\beta}{(1+\chi_s^2)^{\beta/2}-\chi_s^\beta},\qquad t_g\,\dot T_{\rm g}=T_{\rm w}-T_{\rm g},\quad T_{\rm g}(0)=T_{NI}.
 \end{gathered}
 \label{eq:cooling}
\end{equation}
The relation for $a$ is the material law. Its form follows from the Landau-de Gennes theory of the nematic-isotropic transition \cite{degennesprost}. Minimizing the free energy $\tfrac12A(T-T^\ast)S_{\rm N}^2-\tfrac13BS_{\rm N}^3+\tfrac14CS_{\rm N}^4$ over the scalar order parameter $S_{\rm N}$ gives a weakly first-order transition. Near a tricritical point of this expansion, where the cubic and quartic coefficients are small, mean-field theory gives $S_{\rm N}\propto(T^\ast-T)^{1/4}$. The order parameter of low-molecular-weight nematics follows the empirical form $S_{\rm N}\propto(1-T/T^\ast)^{\beta}$ with $\beta$ between 0.2 and 0.25 \cite{haller}, and measured exponents agree with the tricritical value \cite{keyes1979}. In an elastomer the transition is smoothed. A network crosslinked in the nematic state carries an internal aligning field, which adds a term linear in $S_{\rm N}$ to the free energy and, when strong enough, removes the jump \cite{degennes1975,disch1994}. Quenched disorder also spreads the local transition temperature over the network \cite{selinger}. Measured elastomers show apparent exponents of about 0.2 and a transition smoothed over 5 to 15~$^\circ$C \cite{hogan,selinger}. The order sets the spontaneous stretch through the neo-classical theory of nematic rubber \cite{warner}. For a network crosslinked in the isotropic state, $\lambda_{\rm m}^3=\ell_\parallel/\ell_\perp=(1+2S_{\rm N})/(1-S_{\rm N})$, with $\ell$ the step-length tensor of Sec.~\ref{sec:energy} and $S_{\rm N}$ the order of the chains. For stretches up to 1.6, the range of our designs, $\ln\lambda_{\rm m}$ is proportional to $S_{\rm N}$ within 9\%. Since the principal stretches are interpolated geometrically (below), $a=\ln\lambda(T)/\ln\lambda(T_{\rm env})$, which differs from the order parameter of the wall divided by its value at room temperature by less than 0.02. The relation is written for a monodomain, and we apply it to the polydomain wall as an approximation. Equation~\eqref{eq:cooling} takes the tricritical exponent $\beta=0.25$ and replaces $\chi$ by $(\chi^2+\chi_s^2)^{1/2}$, with a smoothing width of 10~$^\circ$C, $\chi_s=10\,^\circ{\rm C}/(T_{NI}-T_{\rm env})$. The form of the law thus rests on these theories, while its two parameters are chosen from the measurements, since our wall is not a characterized material. For $\chi\gg\chi_s$ the activation follows $a\approx\chi^\beta$, and near the transition its slope stays finite. About 15\% of the programme is switched on half a minute after the shell leaves the oven, 58\% after two minutes and 98\% after ten.

At $a=0$ the rest metric and rest angles are those of the sphere, at $a=1$ those of the programme, and in between the principal stretches are interpolated geometrically and the rest angles linearly. A single activation drives both layers of every face and all hinges, except in the runs with uneven cooling described below. For a layered wall this is not the same as activating the two layers, $a(\mathsf L_i\pm\mathsf Z_i)$, which would give rest angles that depend on the current rest geometry. The interpolation is an effective path between the two endpoints, and since the branch of minima of Sec.~\ref{sec:dynamics} is a property of the whole path, another path could change access.

The wall cools as a single body with time constant $t_c=C_{\rm w}h_p/\alpha_{\rm s}$, where $C_{\rm w}\approx2$~MJ\,m$^{-3}$K$^{-1}$ is its heat capacity per volume and $\alpha_{\rm s}$ the heat transfer coefficient of its outer surface, 10 to 14~W\,m$^{-2}$K$^{-1}$ in still air from convection and radiation in about equal parts. This gives $t_c$ of 2 to 4~minutes for a wall 1~mm thick. The temperature is uniform across the wall, since the Biot number $\alpha_{\rm s}h_p/k_{\rm w}$, with $k_{\rm w}\approx0.2$~W\,m$^{-1}$K$^{-1}$ the thermal conductivity of the elastomer, is about 0.06. We also take it to be the same over the whole shell, neglecting the variation of convective transfer over the surface and the slower cooling of recessed regions. This uniform schedule also ignores the spatial variation of the local thermal time constant, which is proportional to the wall thickness and so varies over the shell when the thickness changes at fixed material volume (Eq.~\eqref{eq:hfix}). A heterogeneous local activation would change the rest angles, stiffness, thickness and drag locally, and the uniform activation is an idealization of the model. The air follows the wall with the shorter lag $t_g$, 5 to 15~s. In the runs with uneven cooling of Sec.~\ref{sec:robust}, each face follows Eq.~\eqref{eq:cooling} with its own $t_c$ and $T_{NI}$, its activation clipped to $[0,1]$, and a hinge takes the mean activation of its two faces, an effective rule rather than Eq.~\eqref{eq:layerangle} evaluated with two local layer programmes. We use $t_c=3$ and $t_g=0.15$ in the units of time of Sec.~\ref{sec:dynamics}.

\subsection{Dynamics, stability and access}\label{sec:dynamics}
The total energy is $H=H_{\rm m}+H_{\rm b}+H_{\rm g}+H_{\rm s}$, the sum of the membrane, bending, gas and steric energies of Eqs.~\eqref{eq:membrane}, \eqref{eq:bending}, \eqref{eq:gas} and \eqref{eq:steric}. Neglecting inertia, the shell moves by overdamped dynamics,
\begin{equation}
 \Gamma\dot X=-\nabla_XH(X),\qquad \Gamma=\operatorname{diag}(\gamma_vI_3),\qquad \gamma_v=\frac13\sum_{i:\,v\in i}\bar A_i,
 \label{eq:dynamics}
\end{equation}
where $X\in\mathbb R^{3N}$ collects the positions $X_v$ of the $N$ vertices and $\dot X$ is their velocity. The drag matrix $\Gamma$ is diagonal, with the $3\times3$ identity $I_3$ multiplied by the drag weight $\gamma_v$ of vertex $v$, one third of the summed rest areas $\bar A_i$ of the faces $i$ that contain $v$, taken at room temperature and held fixed during the cooling. During the cooling the rest data follow the activation $a(t)$ of Eq.~\eqref{eq:cooling}, and we write the energy at the current activation as the driving potential
\begin{equation}
 U(X,t)=H\big(X;a(t)\big),\qquad H_\infty(X)=U(X,t\to\infty),
 \label{eq:drivingU}
\end{equation}
so that Eq.~\eqref{eq:dynamics} reads $\Gamma\dot X=-\nabla_XU(X,t)$. For a sealed shell the potential also depends on the temperature of the air, $U=H(X;a(t),T_{\rm g}(t))$, and with uneven cooling on the activations of the faces. The analysis below is for vented shells with a uniform activation, for which $a$ alone parametrizes the potential. The shell slides downhill on a potential that the cooling deforms under it, as a particle follows a moving trap. The activation, one number shared by every plate and set by the wall temperature, is the only source of this time dependence, and the programme decides how the potential deforms as the activation grows.

Unit drag per unit area fixes the unit of time. We convert it to physical time through the cooling, whose time constant $t_c=3$ corresponds to 2 to 4 minutes for a shell cooling in still air (Sec.~\ref{sec:controls}), so one unit of time is about one minute. This choice fixes the ratio of the thermal to the mechanical time scale. It does not calibrate the mechanical time scale, which is set by a drag per area that we do not know. The area drag describes friction against the surroundings, while a real wall dissipates through viscoelasticity, which can add both fast and slow modes. Physical times are therefore quoted for this ratio, and Sec.~\ref{sec:timescale} varies it by two decades.

We integrate Eq.~\eqref{eq:dynamics} by backward Euler steps. Each step minimizes the incremental potential $H(Y)+|Y-X^n|_\Gamma^2/(2\delta t)$, as in Ref.~\cite{ipc}, by Newton iterations from the current state with sparse Cholesky factors of $\Gamma/\delta t$ plus the Hessian. If the incremental Hessian is not positive definite at the start of a step, the factorization fails and the step is repeated with a quarter of the time step, so every accepted step is a local minimum of the incremental potential. Step doubling controls the local error, and a trial state with a transverse self-intersection is rejected. Self-intersection is tested at the end of each trial step, not along the step. No force derived from the target enters a step beyond the programmed rest data and the activation range of the steric barrier, which is set from the target (Sec.~\ref{sec:gascontact}).

With the activation held fixed, Eq.~\eqref{eq:dynamics} carries the shell downhill in $H$ to a local minimum. The shell begins and ends in equilibrium, at the sphere in the oven, the minimum of its energy with the programme off, and at the head at room temperature, which the design of Sec.~\ref{sec:design} makes a minimum with the programme fully on. Retrieval succeeds when the shell ends in the basin of attraction of the head and not of another minimum. A closed membrane has many such minima, because a surface with a prescribed metric can still take several shapes, differing by the sign of curvature of features such as an eyelid, a lip or the dent at the root of the nose. The stability of an equilibrium is set by the Hessian $\mathsf K=\nabla_X^2H$, with the gas term included and rigid motions excluded. We write its eigenvalues in increasing order as $\omega_1\le\omega_2\le\dots$ and the corresponding modes as $\psi_1,\psi_2,\dots$. If all $\omega_k$ are positive the equilibrium is a strict local minimum, not necessarily the global one. With $\gamma_k=\psi_k^{\mathsf T}\Gamma\psi_k$ the drag of the unit mode $\psi_k$, the ratio $\omega_k/\gamma_k$ approximates its relaxation rate. The exact rates $\rho_k$ and relaxation modes $\Psi_k$ solve $\mathsf K\Psi_k=\rho_k\Gamma\Psi_k$, with $\Psi_k^{\mathsf T}\Gamma\Psi_k=1$, and $\rho_{\min}$ is the lowest of them. A mode with a small positive eigenvalue is a soft direction, along which a displacement relaxes slowly. At an equilibrium a negative eigenvalue marks a saddle, and along the dynamics a transient negative curvature.

We measure every state, hot or cold, by $H_\infty$, the energy at room temperature with the programme fully on, whose zero is the head of a design without prestress. For the layer design of head A, $H_\infty$ is 0.88 at the sphere, in units of $\mu h_pL^2$, or 2.2~J for a wall of 1~mm, $\mu=1$~MPa and a head 10~cm tall, for which the unit is 2.5~J. This is the energy the sphere would have if brought to room temperature without changing its shape. In the oven it is stress-free. Along the retrieval of head A (Sec.~\ref{sec:headA}), $H_\infty$ falls to 0.46 after one unit of time, $2.0\times10^{-2}$ after five, $6.1\times10^{-4}$ after twelve and $7.3\times10^{-5}$ at the head, the energy stored by the prestress of this design. For the bounded design of head B it falls from 0.84 to $5.0\times10^{-6}$.

Along a trajectory the driving potential changes at the rate
\begin{equation}
 \frac{\mathrm d}{\mathrm dt}U(X(t),t)=\frac{\partial U}{\partial t}\Big|_X-\dot X^{\mathsf T}\Gamma\dot X .
 \label{eq:dUdt}
\end{equation}
The first term is the power supplied by the cooling, the rate at which the change of the rest data at fixed shape raises the energy. Physically it comes from the ordering of the mesogens, whose free energy the model does not contain explicitly. The second term is the power dissipated by the drag. Integrating from the oven to time $t$,
\begin{equation}
 U(X(t),t)-U(X(0),0)=W_{\rm p}(t)-Q_{\rm d}(t),\qquad W_{\rm p}=\int_0^t\frac{\partial U}{\partial t'}\Big|_X\mathrm dt',\qquad Q_{\rm d}=\int_0^t\dot X^{\mathsf T}\Gamma\dot X\,\mathrm dt',
 \label{eq:ebalance}
\end{equation}
with $W_{\rm p}$ the work of the cooling protocol and $Q_{\rm d}\ge0$ the dissipated energy. The shell starts at $U=0$, and for a design without prestress it ends at $U=0$ as well, so all the work of the cooling is dissipated, $W_{\rm p}=Q_{\rm d}$. The energy does not stay at zero along the way, however slowly the shell is cooled. At an intermediate activation the rest metric of every face lies between its metric on the sphere and its metric in the head, and these rest data cannot in general be realized together by one closed surface. Every shape then carries some stress, and only the two ends, the hot sphere and the cold head, are free of it. This frustration of the intermediate potentials is also where wells other than the one that leads to the head can appear.

We evaluate Eq.~\eqref{eq:ebalance} along the time steps of the retrievals. The integrator holds the activation fixed within a step, and its control of the local error does not see the change of the activation, so for these runs we also bound that change by 0.0025 per step. We accumulate $W_{\rm p}$ as the change of $U$ at fixed shape when the activation is updated, and $Q_{\rm d}$ as the trapezoidal integral of the drag force over each displacement, and Eq.~\eqref{eq:ebalance} then closes to $2\times10^{-5}$ of $W_{\rm p}$. The sum of $|\Delta X|^2_\Gamma/\delta t$ over the steps underestimates $Q_{\rm d}$ by 3\%, because a single step relaxes the stiffest modes completely. For head A the driving potential rises from zero to $8.6\times10^{-3}$ at $t=1.2$, when 40\% of the programme is on, and then decays. The cooling does the work $W_{\rm p}=0.047$, about 0.12~J, 91\% of it in the first three units of time, and the drag dissipates all of it but the $7.3\times10^{-5}$ stored at the head. With a bound four times larger, $W_{\rm p}=0.050$ and the peak is $8.9\times10^{-3}$, and a first-order extrapolation in the bound gives $W_{\rm p}=0.045$. Without the bound, with steps of up to 0.2 units, the peak of the potential is 40\% too large and the work up to twice too large, while the distance $D$ to the head differs by at most about 3\%, and we take errors of this size for the shapes of the other retrievals, computed without the bound. For head B the potential peaks at $1.1\times10^{-2}$ at $t=1.0$, and $W_{\rm p}=0.074$. The work of the cooling is thus 5\% of $H_\infty$ at the sphere for head A and 9\% for head B, since the shell moves while the programme switches on and never carries the stress that the sphere would have at room temperature.

Without noise and in the limit of slow cooling, the shell stays at a minimum of the driving potential and is carried with it. Let $X_{\rm m}(t)$ be a local minimum of $U(\cdot,t)$, so that $\nabla_XU(X_{\rm m}(t),t)=0$ at every time, with the Hessian $\mathsf K(X_{\rm m},t)=\nabla_X^2U(X_{\rm m},t)$ positive definite, rigid motions excluded. The total time derivative of the stationarity condition, $\mathsf K\dot X_{\rm m}+\nabla_X\partial_tU=0$, gives
\begin{equation}
 \dot X_{\rm m}=-\mathsf K(X_{\rm m},t)^{-1}\,\nabla_X\frac{\partial U}{\partial t}(X_{\rm m},t),
 \label{eq:movingmin}
\end{equation}
the exact equation of motion of a continuously evolving, nondegenerate local minimum, which in one dimension reduces to $\dot x_{\rm m}=-U_{xt}/U_{xx}$. The inverse is taken on the deformations, since $U$ is invariant under rigid motions and $\nabla_X\partial_tU$ has no component along them. By the implicit function theorem \cite{krantzparks} the branch $X_{\rm m}(t)$ exists and is differentiable as long as $\mathsf K$ stays nonsingular. In our retrievals it starts at the sphere, the minimum of the hot shell.

Equation~\eqref{eq:movingmin} does not contain the drag, which sets how far the shell lags behind the minimum. Linearizing Eq.~\eqref{eq:dynamics} about $X_{\rm m}$ gives $\Gamma(\dot X_{\rm m}+\tfrac{\mathrm d}{\mathrm dt}(X-X_{\rm m}))=-\mathsf K(X-X_{\rm m})$. When the minimum moves slowly compared with the relaxation rates $\rho_k$, the lag is, to leading adiabatic order,
\begin{equation}
 X-X_{\rm m}\simeq-\mathsf K^{-1}\Gamma\dot X_{\rm m},
 \label{eq:lag}
\end{equation}
which is small for slow cooling. Its component along the relaxation mode $\Psi_k$ is $\Psi_k^{\mathsf T}\Gamma(X-X_{\rm m})\simeq\Psi_k^{\mathsf T}\nabla_X\partial_tU/\rho_k^2$, so a soft mode lags much only if the cooling drives it. Since $\Gamma^{-1}\mathsf K$ is self-adjoint in the inner product of $\Gamma$, the linearized relaxation contracts the norm $|v|_\Gamma=(v^{\mathsf T}\Gamma v)^{1/2}$ at least at the lowest rate $\rho_{\min}$. With $\mathsf K$ held fixed, the estimate of Ref.~\cite{ashwin2012} then holds with unit constant,
\begin{equation}
 |X-X_{\rm m}|_\Gamma\le\sup_{s\le t}|\dot X_{\rm m}(s)|_\Gamma/\rho_{\min},
 \label{eq:lagbound}
\end{equation}
and Eq.~\eqref{eq:lag} is its first term, without the history of the drive. A lagging state is not at a minimum, and its Hessian can have negative eigenvalues even when $\mathsf K(X_{\rm m},t)$ has none.

Along the branch the stationarity condition also gives $\tfrac{\mathrm d}{\mathrm dt}U(X_{\rm m},t)=\partial_tU|_{X_{\rm m}}$, so in the slow limit the work of the cooling is the change of the energy of the minimum, if the branch stays smooth and uniformly stable. A jump between branches dissipates a finite energy even in the slow limit. To leading order the shell dissipates at the rate $\dot X_{\rm m}^{\mathsf T}\Gamma\dot X_{\rm m}$. With $\dot X_{\rm m}=\dot a\,\partial_aX_{\rm m}$ the dissipation is
\begin{equation}
 Q_{\rm d}\simeq\int\Gamma_a(a)\,\dot a^2\,\mathrm dt,\qquad \Gamma_a=(\partial_aX_{\rm m})^{\mathsf T}\Gamma\,\partial_aX_{\rm m},
 \label{eq:qslow}
\end{equation}
where the friction $\Gamma_a$ of the branch depends on the activation but not on the rate. Since $\dot a$ scales as $1/t_c$ over a time of order $t_c$, $Q_{\rm d}$ falls in proportion to $1/t_c$. For a design without prestress the energy of the minimum rises from zero at the sphere through the frustrated intermediate potentials and returns to zero at the head, so $W_{\rm p}$ and $Q_{\rm d}$ both vanish as $t_c\to\infty$. The values $W_{\rm p}\approx Q_{\rm d}\approx0.047$ for head A belong to the finite rate $t_c=3$.

A branch can end only where $\mathsf K$ becomes singular. At a generic fold the minimum merges with a saddle, the right-hand side of Eq.~\eqref{eq:movingmin} diverges along the null mode $\psi_1$ when the cooling drives it, $\psi_1^{\mathsf T}\nabla_X\partial_tU\ne0$, and the shell must leave the branch for another minimum, which need not lead to the head. At a symmetric bifurcation the parent branch can continue as a saddle while two minima split from it, and a perturbation or the lag of Eq.~\eqref{eq:lag} then selects one. In the classification of Ref.~\cite{ashwin2012}, leaving the branch at a fold or a bifurcation is a bifurcation-induced tipping. A branch that continues to the head is necessary for retrieval but not sufficient. A shell that lags behind a moving minimum can cross a moving basin boundary when the driving is fast, or be pushed across by a perturbation, although the minimum never loses stability, a rate-induced or noise-induced tipping. Since the dynamics is a gradient flow, the shell settles, once the cooling ends, in a minimum of the final potential. A lasting failure by fast cooling therefore needs a second minimum of that potential, and for a design whose final potential has a single minimum fast cooling can only delay retrieval, unlike the systems of Ref.~\cite{ashwin2012} that tip away from a unique stable equilibrium. Retrieval by cooling thus succeeds when the branch that starts at the sphere reaches the head and the lagging shell stays in its basin, and it fails when the branch ends elsewhere or the shell leaves it.

Perturbations that act during the cooling enter Eq.~\eqref{eq:dynamics} as a random force. For a bath with noise energy $\Theta$,
\begin{equation}
 \Gamma\,\mathrm dX=-\nabla_XU(X,t)\,\mathrm dt+(2\Theta\Gamma)^{1/2}\,\mathrm dW_t,
 \label{eq:langevin}
\end{equation}
where $W_t$ is a standard Wiener process in $\mathbb R^{3N}$. For a frozen potential, shapes are then distributed in proportion to $e^{-U/\Theta}$. For thermal noise $\Theta=k_{\rm B}T$. Mechanical agitation of the oven or the bath can be modeled by the same equation, but its $\Theta$ is then a parameter, because the agitation need not satisfy the fluctuation-dissipation relation.

Let $X_I$ and $X_J$ be two minima of the frozen potential and $X_{\rm s}$ an index-one saddle between their basins, where $\mathsf K$ has a single negative generalized rate $\rho_{\rm s}$. The barrier out of $I$,
\begin{equation}
 \Delta U_{IJ}=U(X_{\rm s},t)-U(X_I,t),
 \label{eq:barrierIJ}
\end{equation}
changes during the cooling at the rate $\partial_tU|_{X_{\rm s}}-\partial_tU|_{X_I}$, since the stationarity condition holds at a saddle as at a minimum. The cooling thus deepens a well where it raises the energy of the saddle more than that of the minimum. To leading order in $\Theta/\Delta U_{IJ}$, the shell escapes from $I$ to $J$ at the Eyring-Kramers rate \cite{hanggi1990}
\begin{equation}
 k_{IJ}\simeq\frac{|\rho_{\rm s}|}{2\pi}\left(\frac{\det\mathsf K(X_I)}{|\det\mathsf K(X_{\rm s})|}\right)^{1/2}e^{-\Delta U_{IJ}/\Theta},
 \label{eq:kramers}
\end{equation}
with the rigid motions removed from both determinants. Equation~\eqref{eq:kramers} assumes isolated nondegenerate stationary points and relaxation within the well faster than both the escape and the drive. Near a fold the barrier and the lowest rate vanish together, and the rate must then be taken from the local normal form or from simulation.

If a shell that has escaped does not return, the probability that it is still in the well $I$ it started in decays at the total rate $k_I=\sum_Jk_{IJ}$. Since the activation rises monotonically during the cooling,
\begin{equation}
 P_{\rm stay}(a)=\exp\left(-\int_{a_0}^a\frac{k_I(a')}{\dot a(a')}\,\mathrm da'\right).
 \label{eq:survival}
\end{equation}
Slower cooling reduces the lag of Eq.~\eqref{eq:lag} but gives the noise more time to act, so the two effects compete. For an ensemble of shells, the probabilities $p_I$ of occupying the minima obey the master equation
\begin{equation}
 \dot p_I=\sum_{J\ne I}\left(k_{JI}\,p_J-k_{IJ}\,p_I\right),
 \label{eq:master}
\end{equation}
as long as every minimum persists and relaxation within the wells is fast compared with the hops between them.

Equation~\eqref{eq:master} does not describe the end of a branch or a shell that lags across a moving basin boundary. Such deterministic events move the whole occupation of a minimum at once. If they occur at activations $a_e$, the occupations change there by
\begin{equation}
 p_J(a_e^+)=\sum_I\pi_{IJ}\,p_I(a_e^-),
 \label{eq:jumpmap}
\end{equation}
where $\pi_{IJ}$ is the fraction of the shells in $I$ that land in $J$. At an unperturbed fold, $\pi_{IJ}$ is 1 for the minimum that the jump reaches and 0 otherwise. The perturbations of a macroscopic shell are errors of its start, its programme and its cooling. They spread $\pi_{IJ}$ over several minima, and at a rate-induced event the size of the lag decides where each shell lands. Between events the occupations evolve by Eq.~\eqref{eq:master}. The probabilities of Eq.~\eqref{eq:jumpmap} thus refer to an ensemble of fabricated shells and their cooling, not to thermal fluctuations of one shell.

Three time scales place a retrieval among these mechanisms: the relaxation time $1/\rho_{\min}$, the time over which the cooling changes the activation, and the escape time $1/k_I$. We compare the first two by the change of activation per relaxation time,
\begin{equation}
 \epsilon_{\rm ad}=\dot a/\rho_{\min},
 \label{eq:adiab}
\end{equation}
evaluated along the branch that carries the shell. For $\epsilon_{\rm ad}\ll1$ and an escape time long compared with the cooling, the shell tracks its minimum and leaves it only where the branch ends, by bifurcation-induced tipping. When the escape time is comparable with the cooling, Eq.~\eqref{eq:survival} gives the probability of noise-induced tipping. When it is much shorter, many hops bring the occupations of Eq.~\eqref{eq:master} to the equilibrium weights $e^{-U_I/\Theta}(\det\mathsf K(X_I))^{-1/2}$, and the deepest well wins. For $\epsilon_{\rm ad}\gtrsim1$ the shell lags behind a minimum that moves appreciably within one relaxation time, and it can cross a moving basin boundary by rate-induced tipping.

\begin{figure}[htbp]\centering
\includegraphics[width=\linewidth]{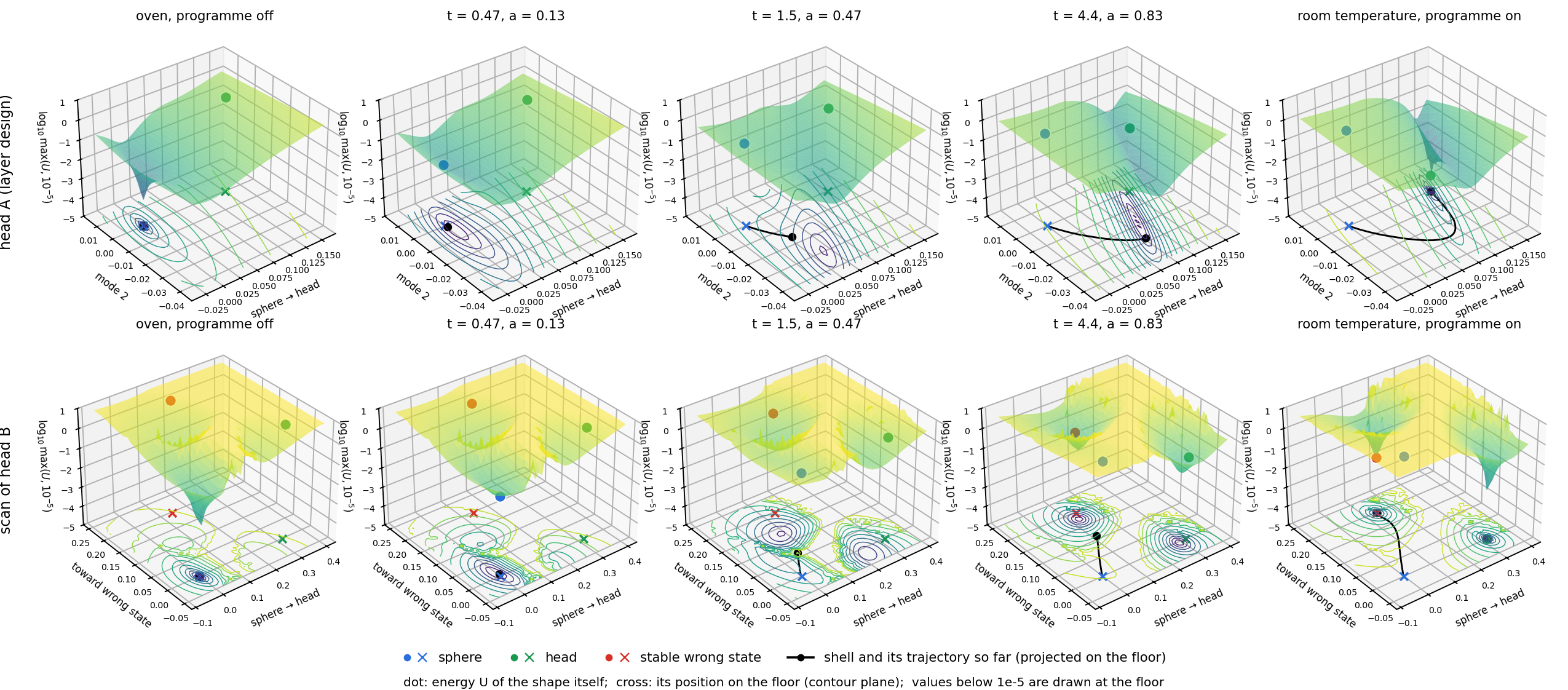}
\caption{Driving potential $U(X,t)$ of Eq.~\eqref{eq:drivingU} on planes of shapes at five stages of the cooling, from the oven ($a=0$) to room temperature ($a=1$), vented. Surfaces show $\log_{10}\max(U,10^{-5})$, capped at $U=10$, with contours on the floor, so values below $10^{-5}$ are drawn at the floor. Coordinates are in units of $R$, as $D$ in Eq.~\eqref{eq:distance}, with the sphere at the origin. Three shapes are marked in two ways, the sphere in blue, the head in green and the stable wrong state in red. A dot of that color gives the energy $U$ of the shape itself, computed at the shape, and a cross of the same color marks its position on the floor, the plane of the contours. The marked shapes lie in the plane, so their dots lie on the surface. The black curve is the retrieval trajectory projected on the plane, up to the time of the panel (black dot), and only its projection is drawn. The shell lies off the plane, and its own energy differs from the value of the surface above its projection. Top row: head A, layer design, in the plane of the sphere-to-head direction and the leading orthogonal direction of the trajectory. Bottom row: scan of head B, baseline design, in the plane through the sphere, the head and the wrong state. Its trajectory lies up to 0.067 from the plane, so the energies of the intermediate panels exceed those of the shell (0.34 against 0.026 at $t=1.5$), and the spikes and the capped corner are shapes in which the lips interpenetrate, where the steric barrier is large.}\label{fig:landscape}
\end{figure}

Figure~\ref{fig:landscape} shows the driving potential of Eq.~\eqref{eq:drivingU} on a two-dimensional section of the space of shapes at five stages of the cooling. We take two directions $u_1$ and $u_2$ in $\mathbb R^{3N}$, orthonormal in the inner product $\sum_vw_v\,a_v\cdot b_v$ with the weights of Eq.~\eqref{eq:distance}, and evaluate the exact energy on the plane of shapes
\begin{equation}
 X(y_1,y_2)=X_{\rm sph}+R\,(y_1u_1+y_2u_2),
 \label{eq:section}
\end{equation}
where $X_{\rm sph}$ is the sphere and $y_1,y_2$ are in units of $R$, like $D$, after all shapes are brought to the head by the rigid motion of Eq.~\eqref{eq:distance}. The surface of each panel is $U(X(y_1,y_2),t)$ at the activation of the panel, with nothing minimized. It is a section of the potential, not a projection, which would minimize $U$ over the remaining $3N-2$ directions at every point. Only the trajectory is projected, by $y_k=\sum_vw_v(X_v-X_{{\rm sph},v})\cdot u_{k,v}/R$, so the shell drawn on the floor lies off the plane by the distance that the projection discards. For head A, $u_1$ points from the sphere to the head, and $u_2$ is the leading principal direction of the trajectory orthogonal to $u_1$, weighted by the time spent between saved states. The first principal direction carries 98\% of the variance and lies at $7^\circ$ to $u_1$, so the plane contains the two directions along which the shell moves most, and the trajectory stays within 0.011 of it. For the scan of head B, retrieved with the baseline design of Appendix~\ref{sec:unconstrained}, $u_1$ again points from the sphere to the head, and $u_2$ toward the stable wrong state $X_{\rm trap}$ of Sec.~\ref{sec:headB0}, orthogonalized against $u_1$, so the plane contains all three shapes. A minimum of $U$ is also a minimum of its restriction to any plane through it, so these shapes appear as minima of the sections. The converse does not hold, and minima of $U$ off the plane are not seen.

For head A the section has a single well at every stage. In the oven it lies at the sphere. As the programme switches on, it becomes a narrow valley that moves toward the head, and the shell follows it with the lag of Eq.~\eqref{eq:lag}. At room temperature the valley ends at the head, and on a grid four times finer around the head its floor falls monotonically to it. For the scan of head B the well of the sphere moves, from the first stage on, toward the wrong state. By $a=0.47$ a second valley appears in this plane near the head, separated from the first by a ridge. Both deepen as the cooling proceeds, and at room temperature both are minima, the head with $U=0$ to round-off ($2\times10^{-18}$), as for any design without prestress, and the wrong state with $8.6\times10^{-3}$. The shell is carried by the well in which it started and ends in the wrong state. In neither section is the shell offered a choice between wells, since wells that form at intermediate stages stay separated by ridges from the one it follows. A section samples two of the $3N$ directions, so it cannot show that the final potential has no other minima, only which well carries the shell.

For the scan of head B we follow the minima in the full space by natural-parameter continuation in the activation \cite{keller1977}. Each step predicts the next minimum from the tangent of the branch, corrects it by Newton iterations on $\nabla_XU=0$ and accepts it only if the correction is smaller than $3\times10^{-3}R$ and all relaxation rates are positive. Otherwise the step is halved, and when it falls below $2\times10^{-4}$ in $a$, we relax the predicted state under $U$ at the new activation and continue from where it comes to rest. Continued down from $a=1$, the branch of the head stays stable to $a\approx0.03$, 0.26 from the branch of $X_{\rm trap}$ at $a=1$, 0.13 from the branch of the sphere at $a=0.1$ and 0.08 at $a=0.03$. There the corrector fails, and the relaxed state lies within 0.011 of the branch of the sphere. Near a fold the lowest rate vanishes as $\rho_{\min}^2\propto|a-a_{\rm f}|$, the square root of the normal form of Sec.~\ref{sec:controlled}. On the last four converged points of the branch of the head, $\rho_{\min}$ falls from 0.057 to 0.033, and a linear fit of $\rho_{\min}^2$ vanishes at $a_{\rm f}=0.024$, 0.005 beyond the last converged point, so the branch of the head most likely ends at a fold there. Continued up from the sphere, the branch of the sphere reaches $a=0.35$ at $D=0.285$. Continued down from $X_{\rm trap}$, its branch reaches $a=0.27$ at $D=0.293$. Between $a=0.27$ and 0.35 the two coexist, 0.015 apart and with energies differing by up to 2\%, so the shell passes through a cluster of neighboring minima rather than along one branch. The minimum of the head thus exists and is stable from $a\approx0.03$ on, apart from the minima that carry the shell, and above $a\approx0.2$ it is the lowest of them in energy. The scan therefore does not fail by leaving the branch of the head, which the shell never occupies. The branches that carry the shell lead to wrong states.

Along all three branches the corrector also failed at 35 other activations, where relaxation moved the state by $10^{-4}$ to 0.025. By the same test, 12 of them are folds, with $\rho_{\min}^2$ extrapolating to zero within 0.006 ahead of the end. At the others the lowest rate stays finite and the corrector fails for another reason. The minima that carry the shell of the scan are thus not smooth on these scales. For head A and the rounded head B, the same continuation finds no branch end at all (Sec.~\ref{sec:robust}).

\begin{figure}[htbp]\centering
\includegraphics[width=\linewidth]{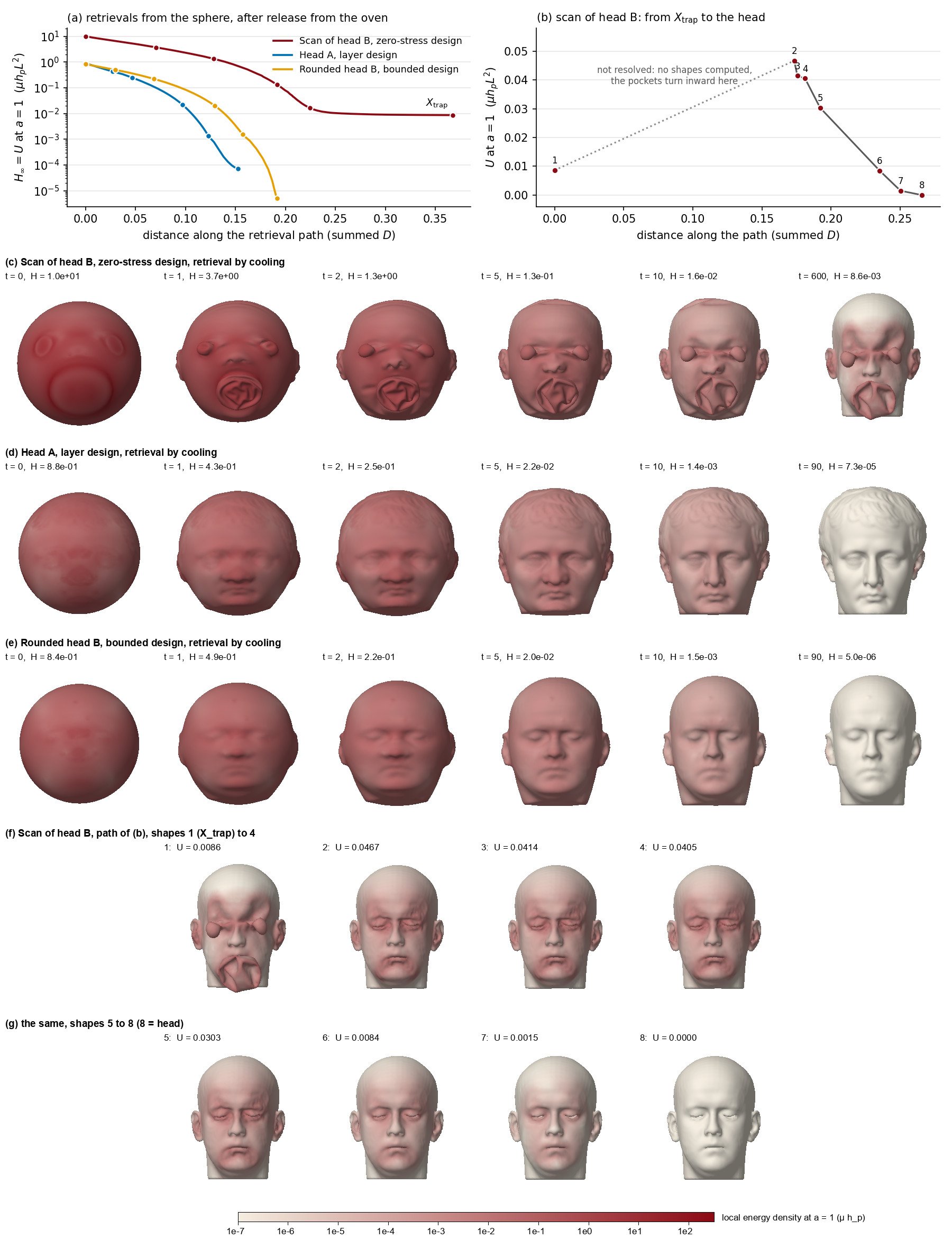}
\caption{Energy along paths in the space of shapes, with the shapes colored by their local elastic energy density at $a=1$ on one logarithmic scale. (a) Energy $H_\infty$ of Eq.~\eqref{eq:drivingU} along the three retrievals by vented cooling, from the release of the sphere from the oven, against the distance traveled, the sum of $D$ of Eq.~\eqref{eq:distance} between successive saved states. Scan of head B (design without prestress, continued at $a=1$ to $t=600$, where it ends at $X_{\rm trap}$), head A (layer design) and the rounded head B (bounded design). Dots mark the states drawn in (c) to (e). (b) Scan of head B: energy $U$ at $a=1$ along the best path found by the string method from $X_{\rm trap}$ to the head, against the distance along the path. The dotted first step, in which the pockets turn in, contains no computed shapes, so the highest point of the curve is not a bound on the barrier. (c to e) Six states of each retrieval, at the times shown. (f, g) The eight shapes of the path in (b), front view. The energy of a face is its stretching energy plus half the bending energy of each of its hinges, per rest area, in units of $\mu h_p$.}\label{fig:pathenergy}
\end{figure}

Our shells sit in one corner of this map. For thermal noise at room temperature, $\Theta/\mu h_pL^2=1.6\times10^{-21}$. For the scan of head B at $a=1$ we searched for the saddle between the head and $X_{\rm trap}$ with a climbing-image string method \cite{henkelman2000} and by following the lowest mode up from points of the path. Neither converged to a saddle with a single unstable direction. The shapes between the two minima, with partly everted pockets, have several unstable directions at once along every path we found, so $\Delta U_{IJ}$ and the prefactor of Eq.~\eqref{eq:kramers} are not determined. Figure~\ref{fig:pathenergy}a follows the three retrievals from the moment the sphere leaves the oven, through the energy $H_\infty$ that each state would have with the programme fully on. In all three it falls at every saved state. For the scan of head B it falls from 10 at the sphere to $8.6\times10^{-3}$ at $X_{\rm trap}$, and for head A and the rounded head B from about 0.9 to the prestress of the head. The colored shapes show the energy fading over the whole surface as heads A and B form, while in the scan it remains on the everted pockets (Fig.~\ref{fig:pathenergy}c--e). Figure~\ref{fig:pathenergy}b continues from where the scan stops, along the best path we found from $X_{\rm trap}$ to the head. The pockets turn in during the first step of this path, along which the energy was not computed, so the path gives no bound on the barrier. At the first computed shape $U=0.047$, mostly bending around the closed eyelids and lips, and from there the energy falls to zero at the head (Fig.~\ref{fig:pathenergy}f,g). A denser path with points restrained near the trap reached $U=0.074$ before it stalled. An estimate from below follows from the curvature of the well. To quadratic order the energy rises from $X_{\rm trap}$ by at least $2\pi\rho_{\min}R^4D^2$, with $\rho_{\min}=0.0048$ and $D$ the distance of Eq.~\eqref{eq:distance}. A barrier of a few tens of $\Theta$ would thus need a saddle within $D\approx10^{-9}$ of $X_{\rm trap}$, $6\times10^{-11}$~m for $R=53.1$~mm, far below the mesh spacing of about 1.5~mm. We have not computed the barrier, but we expect it to exceed $\Theta$ by many orders of magnitude. Thermal escape therefore does not occur on any time scale of the experiment, which is the regime of shells whose barriers are thousands of $k_{\rm B}T$ or more, unlike thin microscopic shells whose barriers can be a few $k_{\rm B}T$ \cite{baumgarten2018}. We have not modeled mechanical agitation. In Eq.~\eqref{eq:langevin} it acts on all $3N\approx5.8\times10^4$ directions at once, so a $\Theta$ of $10^{-3}$, a few percent of the energies along the path, would carry a total energy $3N\Theta/2\approx29$, about thirty times the energy $H_\infty$ of the sphere of head A. A shell shaken this hard would keep no shape, and below we consider thermal noise only. The rates $k_{IJ}$ vanish, and the occupations change only at the events of Eq.~\eqref{eq:jumpmap}. Retrieval is thus a deterministic problem of access, decided by bifurcation-induced and rate-induced events.

Along the branch of head A, $\epsilon_{\rm ad}$ peaks at 2.1 near $a=0.17$ for $t_c=3$, exceeds 0.1 over 60\% of the cooling, and falls below 0.21 everywhere for $t_c=30$. For the rounded head B the peak is 1.4. Both designs are thus outside the adiabatic limit early in the cooling and close to it late. Because each has a single stable branch from the sphere to the head (Sec.~\ref{sec:robust}), a lagging shell has no other basin to cross into, and $\pi_{IJ}$ is the identity. The frozen relaxations of Sec.~\ref{sec:robust} follow this branch in the full space without a fold or a bifurcation at the sampled times. All 16 perturbed runs of the two designs, with dented starts, fabrication errors, faster cooling and uneven cooling, end at the head, and so do the coolings of head A at five rates.

The branches that carry the shell of the scan relax at rates between $3\times10^{-4}$ and 0.02 for $a\ge0.2$, so $\epsilon_{\rm ad}$ reaches 290 for $t_c=3$ and 29 for $t_c=30$, and exceeds 1 over 60\% and 37\% of the cooling. These branches also end at the fold-like points found by the continuation, so both bifurcation-induced and rate-induced events act. The two coolings of the scan end in different wrong minima, which shows that $\pi_{IJ}$ depends on the rate. We have not estimated $\pi_{IJ}$ for the scan, which would need an ensemble of perturbed coolings. The rate thus selects among wrong minima, but slower cooling and smaller perturbations only make the shell follow its branches more closely, and they cannot bring it to the head when the branches end elsewhere. Whether the branch from the sphere ends at the head is a property of the programme and the target. Rounding the scan changes the target and its programme together, so that the branch from the sphere ends at the head (Sec.~\ref{sec:roundedcool}).

\section{Inverse design under material constraints}\label{sec:design}\label{sec:headBmat}
\subsection{Design problem and uniqueness}\label{sec:designform}
A design assigns to every face $i$ the two layer strains $\mathsf L_i\pm\mathsf Z_i$ of Sec.~\ref{sec:levels}. The mean $\mathsf L_i$ fixes the rest metric of the face relative to its face on the sphere, $\bar G_i=\mathsf C_i^{\mathsf T}e^{2\mathsf L_i}\mathsf C_i$, where $\mathsf C_i$ maps the edge coordinates of the face to an orthonormal frame of its sphere face, so that $\mathsf C_i^{\mathsf T}\mathsf C_i$ is its Gram matrix on the sphere. The half-difference $\mathsf Z_i$ fixes the rest angles through Eq.~\eqref{eq:layerangle}, and the rest thickness follows from $\bar G_i$ by Eq.~\eqref{eq:hfix}. We write $\mathcal P=\{\mathsf L_i,\mathsf Z_i\}$ for the programme and $H(X;\mathcal P)$ for the energy of Sec.~\ref{sec:model} with these rest data. The layers of a face are admissible when both lie in the set
\begin{equation}
 \mathcal A=\big\{\mathsf M:\ -\tfrac12\ln\lambda_{\rm s}\,I\preceq\mathsf M\preceq\ln\lambda_{\rm s}\,I,\ \ -\ln\lambda_{\rm s}\le\operatorname{tr}\mathsf M\le\tfrac12\ln\lambda_{\rm s}\big\},
 \label{eq:aset}
\end{equation}
the form of Eq.~\eqref{eq:admissible} in logarithmic strain, where $\mathsf M\preceq\mathsf M'$ means that $\mathsf M'-\mathsf M$ has no negative eigenvalue. These are linear matrix inequalities, and $\mathcal A$ is convex. The design problem, for either head, is
\begin{equation}
 \min_{\mathcal P}\ \mathcal R(\mathcal P)\quad\text{subject to}\quad\nabla_XH(X^\star;\mathcal P)=0,\qquad\mathsf L_i\pm\mathsf Z_i\in\mathcal A\ \ \text{for every face }i,\qquad\omega_1(X^\star;\mathcal P)\ge\omega_{\min}.
 \label{eq:design}
\end{equation}
The first constraint makes the head an equilibrium, with every vertex force balanced, the second keeps both layers of every face within the material, and the third gives the head a stability margin $\omega_{\min}>0$, with $\omega_1$ the lowest eigenvalue of the Hessian of Sec.~\ref{sec:dynamics}, rigid motions excluded. The two heads differ only in the target $X^\star$, the sphere map and the constraints that are active.

We solve Eq.~\eqref{eq:design} in the variables of force balance. At the fixed head geometry the energy gradient of face $i$ is linear in its in-plane stress $\sigma_i$, and that of hinge $e$ is $\tau_e\nabla\theta_e$, with $\tau_e$ its hinge moment. With $z$ collecting all $\sigma_i$ and $\tau_e$, balance becomes the linear equation $\mathsf Qz=\varphi_{\rm g}$ of Eq.~\eqref{eq:balance} (Appendix~\ref{sec:unconstrained}), with $\varphi_{\rm g}=0$ for a vented shell and for a sealed one at pressure balance. The stress of a face determines its rest metric in closed form (Eq.~\eqref{eq:invert}), and the moment of a hinge its rest angle. We take $\mathcal R=\tfrac12z^{\mathsf T}Wz$, the least prestress of Appendix~\ref{sec:unconstrained} with $W$ positive definite. The weights $W$ are fixed once, from the target areas and the hinge stiffnesses of the design without prestress, so $\mathcal R$ is a fixed quadratic and not reweighted during the solve. We impose the stability margin by checking the result rather than inside the solve. Equation~\eqref{eq:design} then reads
\begin{equation}
 \min_{z,\,\{\mathsf Z_i\}}\tfrac12z^{\mathsf T}Wz\quad\text{subject to}\quad \mathsf Qz=\varphi_{\rm g},\quad\bar\theta_e(\tau_e)\ \text{given by Eq.~\eqref{eq:layerangle}},\quad\mathsf L_i(\sigma_i)\pm\mathsf Z_i\in\mathcal A,
 \label{eq:layerdesign}
\end{equation}
where $\mathsf L_i(\sigma_i)$ is the logarithmic strain, relative to the sphere face, of the rest metric recovered from the stress by Eq.~\eqref{eq:invert}, and $\bar\theta_e(\tau_e)$ is the rest angle recovered from the hinge moment.

Equation~\eqref{eq:design} is not convex, although its objective is strictly convex and balance linear in $z$, and $\mathcal A$ is convex in $\mathsf L_i\pm\mathsf Z_i$, with Eq.~\eqref{eq:layerangle} linear in $\mathsf Z_i$ at fixed thickness. Nonconvexity enters through three maps: from the stress to the logarithmic strain $\mathsf L_i$ (Eq.~\eqref{eq:invert}), from the moment to the rest angle (Eq.~\eqref{eq:bending}), and from the rest metric to the thickness of Eq.~\eqref{eq:hfix} that enters Eq.~\eqref{eq:layerangle}. A set convex in $\mathsf L_i$ is not convex in $\sigma_i$, and balance, linear in $\sigma_i$, is not linear in $\mathsf L_i$. The stability margin is a fourth source, since the Hessian depends nonlinearly on the rest data and the programmes with $\omega_1\ge\omega_{\min}$ need not form a convex set. We solve Eq.~\eqref{eq:layerdesign} by sequential convex programming. Each step linearizes the three maps at the current design and solves a convex problem for the increments of $\sigma_i$ and $\tau_e$ and for the $\mathsf Z_i$, with a proximal term $\mathcal R(\Delta z)$ of unit weight that limits the step. The matrix inequalities of $2\times2$ tensors are second-order cones, so the step is a second-order cone program, which we solve by the interior-point solver Clarabel \cite{clarabel} through CVXPY \cite{cvxpy}. We stop when the relative step falls below $10^{-8}$ with the exact constraints satisfied, or after a fixed number of linearizations, 30 for head A and 40 for the rounded head B. Both designs stopped at this limit, with relative steps of $3\times10^{-7}$ and $2\times10^{-8}$. Their layer bounds are violated by at most $10^{-9}$ in logarithmic strain, the rest angles match Eq.~\eqref{eq:layerangle} to $2\times10^{-6}$ and $3\times10^{-9}$ degrees, and balance holds to $2\times10^{-15}$. We do not compute the multipliers of the full problem, so the result is a feasible point at which the linearized problem returns a vanishing step, not a certified local optimum. The rest areas, thicknesses and hinge stiffnesses are recomputed from the rest metric at every linearization, since the prestress strains of this design reach 0.08. Balance is a linear equality of every step and holds to machine precision throughout. Every rest angle of the result then comes from an admissible pair of layers by construction, within the small-strain laminate model of Eq.~\eqref{eq:layerangle}.

Equilibrium alone does not fix the programme, and counting shows why. For head A the unknowns of balance number 172,584, three stress components on each of 38,352 faces and one moment on each of 57,528 hinges, against 57,534 equations. Before any material limit, the programmes that make the head an equilibrium therefore form a family of dimension at least 115,050, and each member holds the head with a different locked-in stress $z$. Requiring zero prestress picks one member. With $z=0$ every face takes its metric in the target as its rest metric and every hinge its angle in the target as its rest angle, so for a given sphere map the programme without prestress is unique. This is the baseline design of Appendix~\ref{sec:unconstrained}.

We do not impose zero prestress as a constraint, because together with the material limits it usually has no solution. The programme without prestress either lies within Eqs.~\eqref{eq:admissible} and \eqref{eq:bendcap} or it does not, and nothing in it can be adjusted. For the scan of head B it does not (Sec.~\ref{sec:whynot}). For the rounded head B a single face violates the limits, and for head A the layer design must depart from it on a small part of the area. Closeness to the programme without prestress enters instead as a regularizer. The objective $\mathcal R$ is a weighted $L_2$ penalty on the locked-in stress, and it plays the role of the penalty in the regularization of ill-posed inverse problems, where a constraint that leaves many solutions is supplemented by a norm \cite{tikhonov} or an entropy \cite{jaynes} that selects one of them. Here the selected programme has a physical meaning. It holds the head with the least stored stress, which keeps the head close to a stress-free global minimum of the energy (see below). At the ideal level the regularized problem has a unique solution, since balance is linear and $\mathcal R$ strictly convex, and for $\varphi_{\rm g}=0$ it is the programme without prestress.

When material limits are active, the regularization alone no longer guarantees uniqueness, and three freedoms remain. The first is the nonconvexity of Eq.~\eqref{eq:design}. The objective of each convex step is strictly convex in the stresses and moments, so their increments are unique, but it does not contain the half-differences $\mathsf Z_i$, which the step leaves free within the feasible set. For the full problem we obtain a local solution, which satisfies the constraints and the first-order conditions of the linearized problem at convergence, from a start at the programme without prestress. We have not checked whether other local solutions exist. Both layer designs stay close to that start. That of head A changes the rest metric by more than $10^{-2}$ in logarithmic stretch on 0.14\% of its area, and that of head B changes it by at most $2.2\times10^{-3}$ and every rest angle by less than $0.02^\circ$ (Sec.~\ref{sec:boundedB}). The second freedom is the sphere map, which assigns a point of the sphere to every point of the head. It is chosen before the design (Sec.~\ref{sec:rounded}), and a different map gives a different programme for the same head. The third is the split of the bend programme between the two layers. A face carries three components of its half-difference $\mathsf Z_i$, against one and a half hinges per face on average, so the rest angles do not fix the split. The joint solve returns the split chosen by the interior-point solver, and the independent fit of Sec.~\ref{sec:levels} selects one by least squares weighted with the hinge stiffnesses.

For retrieval, the uniqueness that matters is that of the stored shape for a given programme. The energy $H(X;\mathcal P)$ is not convex in $X$, and a closed shell has many local minima (Sec.~\ref{sec:dynamics}). For a design without prestress the head is nevertheless the global minimum, unique up to rigid motions, since every term of $H$ is nonnegative. This holds for the membrane, bending and steric energies by Eqs.~\eqref{eq:membrane}, \eqref{eq:bending} and \eqref{eq:steric}, and the gas energy vanishes for a vented shell, and for a sealed shell at room temperature with $\Pi=p_e$ it equals $p_eV_\star[V/V_\star-1-\ln(V/V_\star)]\ge0$. A state of zero energy has every face at its rest metric and every hinge at its rest angle, and since the faces are connected through their hinges, it is the head up to a rigid motion. A retrieval of such a design that fails, as for the scan of head B, therefore ends in a local minimum of higher energy, $H=8.6\times10^{-3}$ against zero at the head (Sec.~\ref{sec:headB0}). The failure is one of access, not of storage. A design with prestress loses this guarantee. Its head stores the energy $H(X^\star;\mathcal P)>0$, $7.3\times10^{-5}$ for the layer design of head A, $1.1\times10^{-8}$ for that of head B and $5.0\times10^{-6}$ for the bounded design of head B, and a state of lower energy elsewhere cannot be excluded. Such a state would have to be nearly free of stress over the whole shell, but a small stored energy gives no bound on the basin of the head and does not exclude such competitors. A positive $\omega_1$ makes the head a strict local minimum but does not bound the size of its basin of attraction, which convexity would have done. Access is therefore tested by the retrievals of Sec.~\ref{sec:release}, from the sphere and from perturbed starts, and by relaxations under the potential frozen at intermediate stages of the cooling (Sec.~\ref{sec:robust}).

Appendix~\ref{sec:unconstrained} gives the construction at the ideal level, without material constraints: the assembly of Eq.~\eqref{eq:balance}, its closed-form least-prestress solution, the inversion from stresses and moments to rest data, and the hinge-wise bounded design of head B, which keeps independent rest angles and is then tested against Eq.~\eqref{eq:design}. The baseline design is used for the retrievals of the scan of head B (Sec.~\ref{sec:headB0}), and the programme statistics of Sec.~\ref{sec:programme} are computed from it.

\subsection{The programme of the scanned head}\label{sec:programme}
The statistics of this section are those of head B. Relative to the sphere, the programmed metric of each face is $\bar g_i=\lambda_{\parallel}^2nn^{\mathsf T}+\lambda_\perp^2n_\perp n_\perp^{\mathsf T}$, with $n$ the director in the sphere's tangent plane, $n_\perp$ its in-plane perpendicular and $\lambda_\parallel\ge\lambda_\perp$ the spontaneous stretches. This is the metric of a nematic elastomer sheet with a director field \cite{aharoni2014}, on a curved reference surface and with both stretches variable. In the baseline design the median stretches are $\lambda_\parallel=1.19$ and $\lambda_\perp=0.89$, weighted by the area of the head. Their 1st and 99th percentiles are 0.88 and 2.31 for $\lambda_\parallel$ and 0.30 and 1.76 for $\lambda_\perp$, and 91\% of the area has both stretches between 0.5 and 2. The remaining faces, at the front of the face around the eyes and the mouth, need contractions down to $\lambda_\perp=0.06$, at the corner of the mouth, that no elastomer provides. The programme is thus a patterned director with two patterned stretches, and it reduces to the material of Ref.~\cite{aharoni} only if both stretches are uniform.

We compare the programme with what a material provides by the diagnostic of Eq.~\eqref{eq:sreq}, relative to the sphere of each design. For a material of intrinsic elongation $\lambda_{\rm s}=2$, the baseline design of head B is admissible on 67\% of its area. Its required elongation is 1.67 at the median of the area, 12.6 at the 99th percentile and 322 in the worst face. The design of head A is admissible on 98.2\% of its area, with a required elongation of 1.22 at the median and 2.26 at the 99th percentile. Head A is thus close to the range of an ideal polydomain material, and head B is not. Separate bounds on the two stretches, such as $[0.5,2]$, are not equivalent to Eq.~\eqref{eq:admissible}, and we do not use them.

We measure the distance between a state $X$ of the shell and the head by
\begin{equation}
 D=\frac1R\min_{O\in SO(3),\,x_{\rm sh}}\Big(\sum_vw_v|OX_v+x_{\rm sh}-X^\star_v|^2\Big)^{1/2},
 \label{eq:distance}
\end{equation}
with $w_v\ge0$ the normalized barycentric areas of the head, $\sum_vw_v=1$, and $X^\star_v$ its vertices, with the material correspondence of the vertices fixed. The optimal proper rotation is found by the weighted Kabsch method \cite{kabsch}, after both states are centered at their weighted centroids. The quantity $D$ is dimensionless.

The baseline design and its programme belong to the ideal level of Sec.~\ref{sec:intro}. Every face and hinge of head B takes its own rest metric and angle, and the closed lips and eyelids bring distant parts of the surface closer than the wall thickness. The baseline design is admissible for $\lambda_{\rm s}=2$ on only 67\% of its area. In the rest of this section we design both heads at the second level, a candidate material: a layered polydomain nematic elastomer whose programme obeys Eq.~\eqref{eq:admissible}, whose faces keep their material volume, and whose rest angles are limited to what a two-layer wall can provide. We start with the scan of head B, show that it cannot be stored in this way, round it until it can, and then design head A by the same construction.

Unless stated otherwise, $h=0.02$ (1~mm for a head 10~cm tall) and $\mu=1$~MPa.

\subsection{Why the scanned head cannot be stored}\label{sec:whynot}
We found no way to store the scan in such a material. It has folds one triangle wide at the lips, the eyelids and the rims of the ears, and 77 pairs of faces, on 79 faces, that are more than 0.3 apart on the sphere but closer than the wall thickness in the head. Its bend programme is also beyond a two-layer wall. With $\Delta b_e$ the change of normal curvature across hinge $e$, its change of dihedral angle from the sphere to the target divided by the distance between the centroids of its two faces, the strain difference $h_p\Delta b_e$ that the wall must provide reaches 8.1 and exceeds 1 at 441 hinges. In the rank-one test of Eq.~\eqref{eq:bendcap}, two admissible layers provide at most $h_p\Delta b_e=3\zeta\le\tfrac94\ln\lambda_{\rm s}$, which is 2.5 for $\lambda_{\rm s}=3$, a screening bound rather than a limit on every bend programme. Smoothing the target by implicit heat flow on the scale of the wall, 1 to 2~mm, changes little, because the sharpest hinges are folds of single triangles. A smoothing length of 4~mm removes every close pair but moves the surface by $0.013R$ rms and still leaves $h_p\Delta b_e$ up to 4.2, and above 1 at 211 hinges. The stretches are a second obstruction. On the sphere of least distortion only 83\% of the area of the smoothed head is admissible for $\lambda_{\rm s}=3$, and registering the sphere against Eq.~\eqref{eq:admissible} (Sec.~\ref{sec:rounded}) raises this to 90 to 94\% but not to all faces, the rest lying on the front of the face and on the neck, where the head must stretch strongly and anisotropically. Projecting the programme of every face onto the admissible set, with a margin of 0.2 in logarithmic strain left for bending, and limiting the rest angles of the remaining 924 hinges to the capacity of Eq.~\eqref{eq:bendcap}, gives a programme within the ideal range of a polydomain elastomer with $\lambda_{\rm s}=3$. It stores no stable head. Turned on from the target over 20 units of time, it leaves the shell at $D=0.032$ from the target, at a saddle with Hessian eigenvalues down to $-1.5\times10^{-2}$, and the least-prestress design with the limits as constraints does not converge, because the faces outside the admissible set need stresses large compared with $\mu h$. These failures do not prove that no design exists for every sphere map and wall thickness, but none was found under the stated model, and Sec.~\ref{sec:rounded} removes the folds from the target by rounding.

\begin{figure}[htbp]\centering
\includegraphics[width=\linewidth]{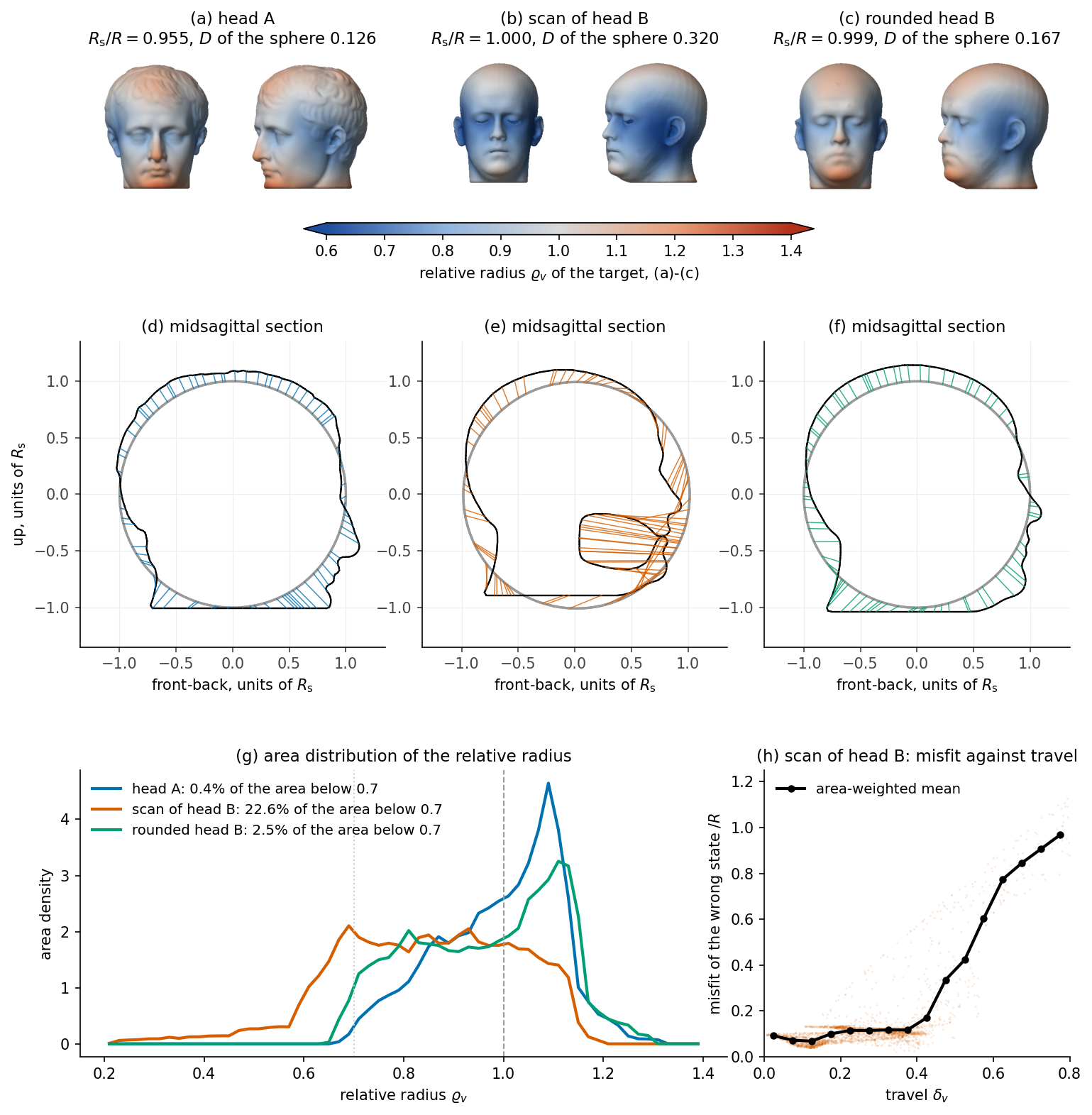}
\caption{The sphere and the target. (a)-(c) Head A, the scan of head B and the rounded head B, colored by the relative radius $\varrho_v$, blue inside the sphere and red outside, with the ratio $R_{\rm s}/R$ and the distance $D$ of the sphere from the target. (d)-(f) Midsagittal sections of the target (black) and the aligned sphere (gray), with segments joining sampled points of the sphere to their points on the target. (g) Distribution of $\varrho_v$ over the area. (h) Scan of head B: distance of each vertex of the wrong state from its point on the target against its travel $\delta_v$, both in units of $R$.}\label{fig:overlap}
\end{figure}

The scan is also far from its sphere (Fig.~\ref{fig:overlap}). After the rigid alignment of Eq.~\eqref{eq:distance}, we measure at every material point $v$ the relative radius $\varrho_v$, the distance of the target point from the center of the sphere divided by the sphere radius $R_{\rm s}$, and the travel $\delta_v=|X^\star_v-X_{{\rm sph},v}|/R$ from the sphere to the target. The sphere of equal area has $R_{\rm s}=R$, but the eye pockets and the mouth cavity add area hidden inside the head. As a result, 77\% of the area of the scan lies inside its sphere and 23\% at $\varrho_v<0.7$, against 0.4\% for head A and 2.5\% for the rounded head B, and the sphere lies at $D=0.320$ from the scan, against 0.126 and 0.167. In the wrong state that cooling reaches with the design without material limits (Sec.~\ref{sec:headB0}), the 41\% of the area with $\delta_v>0.3$ carries 92\% of the squared misfit, while points that travel less than about $0.4R$ end close to the target. The failure is thus concentrated where the sphere must move far inward to fill the pockets. The radius of the sphere is set by the area of the target in every design, so we have not separated its effect from that of this geometry.

\subsection{A target within the material limits}\label{sec:rounded}
Since smoothing leaves the closed eyelids and lips as folds and the bounded programme stores no stable head (Sec.~\ref{sec:whynot}), we change the target until a programme close to the one without prestress (target metric and angle on every face and hinge) satisfies Eqs.~\eqref{eq:admissible} and \eqref{eq:bendcap}. The target is rounded by two morphological operations on the solid it bounds \cite{serra}. In the continuum, an opening with a ball of radius $r_{\rm op}$ (erosion by $r_{\rm op}$, then dilation by $r_{\rm op}$) gives every convex rim, such as the ear rims and the cut of the neck, a radius of at least $r_{\rm op}$, and removes sheets thinner than $2r_{\rm op}$. A closing with a ball of radius $r_{\rm cl}$ (dilation, then erosion) fills every slit narrower than $2r_{\rm cl}$ and gives every concave crease a radius of at least $r_{\rm cl}$. Both use the distance field of the surface on a grid of 0.4 to 0.5~mm cells, followed by isotropic remeshing to about the original number of faces. The radii $r_{\rm op}$ and $r_{\rm cl}$ are those of the structuring ball of these operations on the solid. They are not guaranteed lower bounds on every principal radius of the remeshed surface, since the grid of 0.4 to 0.5~mm is not small against 1~mm, and we check curvature and clearance directly on the result (Sec.~\ref{sec:roundedcool}). The opening comes first, so that the closing seals any slit it widens.

We apply $r_{\rm op}=1$~mm and $r_{\rm cl}=4$~mm to the unsmoothed scan. Smaller closings, or a larger opening first, left a pocket in one eye with a rim of radius 0.2 to 0.3~mm, gave surfaces that the remeshing could not close, or cut a handle through the surface. The target smoothed over 4~mm (Sec.~\ref{sec:whynot}) with $r_{\rm op}=2$~mm and $r_{\rm cl}=6$~mm also gave a stable design, but at four times the distance from the scan, because the smoothing moves the whole surface by 0.5 to 1~mm.

\begin{figure}[htbp]\centering
\includegraphics[width=\linewidth]{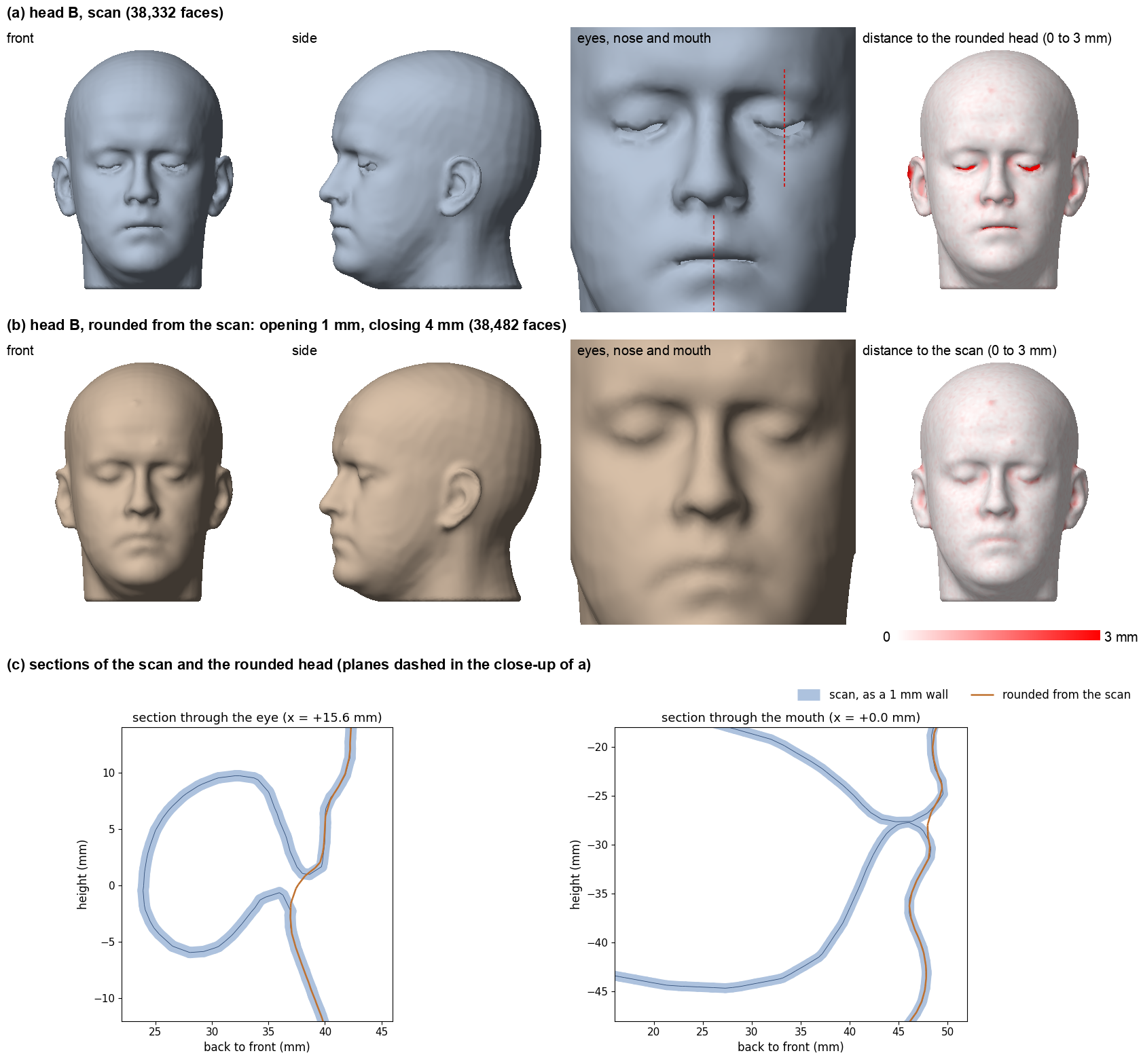}
\caption{Head B before and after rounding. (a) The scan (38,332 faces) from the front and the side, a close-up of eyes, nose and mouth, and the front colored by the distance of each vertex to the rounded head (white 0, red 3~mm or more). Red marks the eye and mouth slits, behind which the scan continues inside the head, and the ear rims. (b) The rounded head of Sec.~\ref{sec:rounded} (opening 1~mm, closing 4~mm, 38,482 faces) in the same views, colored by the distance to the scan. (c) Sections by the two vertical planes dashed in the close-up of (a), through an eye and through the midline of the mouth. The scan is drawn as a 1~mm wall to scale (blue band) and the rounded head as a line.}\label{fig:headBrounded}
\end{figure}

The rounded head (Fig.~\ref{fig:headBrounded}) has 38,482 faces and is a closed surface of spherical topology without self-intersections. Weighted by area, the distance from the rounded head to the scan has a mean of 0.14~mm, an rms of 0.18~mm, a 99th percentile of 0.69~mm and a maximum of 2.1~mm. The distance in the other direction is much larger. From the scan to the rounded head it has a mean of 1.75~mm, an rms of 4.9~mm, a 99th percentile of 23~mm and a maximum of 32~mm. The symmetric rms (Chamfer) distance is 3.5~mm, and the Hausdorff distance is 32~mm (23~mm at the 99th percentile). The eyes and the mouth are sealed, and the closed eyelids and lips become shallow grooves. The surfaces behind the eye and mouth slits are removed with the thin ear rims, so 16\% of the scan area lies more than 1~mm from the rounded head. A third of it lies in the band of the eyes and the mouth, and the rest inside the head behind the slits and at the rims of the ears. The rounded head has 84\% of the area of the scan.

Two sections through the scan (Fig.~\ref{fig:headBrounded}c) show why a wall of the nominal thickness of 1~mm cannot form these features. Through the mouth, the centerlines of the two lips are 0.24~mm apart, a quarter of the wall thickness, so the walls of the closed lips would overlap. Behind the lips the surface continues for more than 30~mm into the mouth cavity, which accounts for the largest distances from the scan to the rounded head. Through the eye, the edges of the lids are 2.7~mm apart in this plane, but the lid rims turn with radii of curvature down to 0.22~mm, less than half the wall thickness, so the inner surface of the wall would cross itself there. Behind the lids the surface continues into a pocket about 13~mm deep. Over the whole scan, 36 hinges have radii of curvature below half the wall thickness, the smallest being 0.13~mm at the lips, and 13 of the 36 lie at the eyes and the mouth. The rounded head crosses both openings with a smooth surface close to the outer face of the scan.

For each face, let $\Lambda_\parallel\ge\Lambda_\perp$ be the logarithms of the principal stretches of the target relative to the sphere, half the logarithms of the generalized eigenvalues of the Gram matrices of Eq.~\eqref{eq:gram} of the target and the sphere. Fabricating the sphere larger or smaller than the sphere of equal area by a factor $e^{c_{\rm s}}$ shifts both by $-c_{\rm s}$, and a face is admissible for $\lambda_{\rm s}$ if $(\Lambda_\parallel-c_{\rm s},\Lambda_\perp-c_{\rm s})$ satisfies Eq.~\eqref{eq:admissible}. The stretches are set by the sphere map, which is a design choice (Sec.~\ref{sec:headAnematic}). We register it by minimizing
\begin{equation}
 E_{\rm reg}=100\sum_iA_i\sum_{k=1}^4\eta_{ik}^2+10^{-3}E_{\rm D},
 \label{eq:breg}
\end{equation}
where $A_i$ is the area of face $i$ in the target, $\eta_{i1}=\max(0,\Lambda_\parallel-c_{\rm s}-\ln\lambda_{\rm s})$, $\eta_{i2}=\max(0,-\tfrac12\ln\lambda_{\rm s}-\Lambda_\perp+c_{\rm s})$, $\eta_{i3}=\max(0,\Lambda_\parallel+\Lambda_\perp-2c_{\rm s}-\tfrac12\ln\lambda_{\rm s})$ and $\eta_{i4}=\max(0,-\ln\lambda_{\rm s}-\Lambda_\parallel-\Lambda_\perp+2c_{\rm s})$ are the violations of the four inequalities, and $E_{\rm D}$ is the symmetric Dirichlet energy with the orientation barrier of Sec.~\ref{sec:model}, which keeps the map smooth and injective. The size $c_{\rm s}$ is optimized inside the penalty at every evaluation. The gradient follows from first-order perturbation of the generalized eigenvalues, checked against central differences to seven digits, and we minimize by L-BFGS from the sphere of least distortion. Where the two eigenvalues of a face coincide its eigenvectors are not unique and this spectral gradient is not smooth, a known limitation of the method. Equation~\eqref{eq:breg} is a penalty, not a hard feasibility method, so admissibility is always evaluated on the final map.

The sphere is mapped to the rounded head by the map of least distortion (Sec.~\ref{sec:model}), with rms logarithmic stretch 0.17. At the best size $c_{\rm s}$, every face is admissible for $\lambda_{\rm s}=3$, the largest $\lambda^{\rm req}_{\rm s}$ of Eq.~\eqref{eq:sreq} being 3.00. Faces on its boundary, however, have no strain left for bending. By Eq.~\eqref{eq:bendcap}, a hinge $e$ needs the half-difference of layer strains $h_e\Delta b_e/3$, with $\Delta b_e$ the change of normal curvature across the hinge (Sec.~\ref{sec:levels}), its change of angle from sphere to target divided by the distance $d_e$ between the centroids of its faces in the target. A face $i$ therefore needs the margin
\begin{equation}
 \zeta_i^{\rm req}=\max_{e\ni i}\frac{h_e\,|\Delta b_e|}{3},
 \label{eq:zetareq}
\end{equation}
with $h_e$ the mean thickness of the two faces of hinge $e$ by Eq.~\eqref{eq:hfix}, the maximum running over the hinges of the face. If the shifted logarithmic stretches of face $i$ satisfy the inequalities of Eq.~\eqref{eq:admissible} tightened by $\zeta=\zeta_i^{\rm req}$,
\begin{equation}
 -\tfrac12\ln\lambda_{\rm s}+\zeta\le\Lambda_\perp-c_{\rm s},\qquad \Lambda_\parallel-c_{\rm s}\le\ln\lambda_{\rm s}-\zeta,\qquad -\ln\lambda_{\rm s}+\zeta\le\Lambda_\parallel+\Lambda_\perp-2c_{\rm s}\le\tfrac12\ln\lambda_{\rm s}-\zeta,
 \label{eq:margin}
\end{equation}
then both layers $\mathsf L_i\pm\zeta\hat p_e\hat p_e^{\mathsf T}$ of Sec.~\ref{sec:levels} are admissible for every hinge of the face. Adding $\zeta\hat p_e\hat p_e^{\mathsf T}$ raises each eigenvalue of $\mathsf L_i$ by at most $\zeta$ and their sum by exactly $\zeta$, and subtracting it lowers them in the same way. Equation~\eqref{eq:margin} is thus a sufficient condition for Eq.~\eqref{eq:bendcap} at the design without prestress. The margin is not an unknown of the registration but is computed from the target and the current map.

We register the sphere by Eq.~\eqref{eq:breg} with the violations $\eta_{ik}$ taken relative to Eq.~\eqref{eq:margin}, refresh $\zeta_i^{\rm req}$ on the current map every 500 iterations, and stop at the first refresh at which every face satisfies Eq.~\eqref{eq:margin}, or at convergence. Without this stop $E_{\rm D}$ pulls the map out of the admissible set again while $c_{\rm s}$ drifts. For the rounded head, the map of least distortion satisfies Eq.~\eqref{eq:margin} on 99.2\% of the area, and the registration converges with 99.97\%. The margins $\zeta_i^{\rm req}$ then have a median of 0.016, a 99th percentile of 0.21 and a maximum of 0.60, against $\ln3=1.10$, and the fabricated sphere has the radius of the sphere of equal area to within 0.1\%. Every face of the registered map is admissible for $\lambda_{\rm s}=3$, whether the area is weighted in the target or on the sphere. Weighted by target area, $\lambda^{\rm req}_{\rm s}$ has a median of 1.30 and 90th, 99th and 99.9th percentiles of 1.69, 2.37 and 2.89. Weighted by sphere area, the same percentiles are 1.68, 2.20 and 2.85. The largest value, 2.99, lies on the flat cap of the neck.

The value $\lambda_{\rm s}=3$ is an assumption (Sec.~\ref{sec:levels}), and the margin of Eq.~\eqref{eq:zetareq} grows with the wall thickness. Table~\ref{tab:sensitivity} repeats the registration of the rounded head for smaller $\lambda_{\rm s}$ and thinner walls. These are separate registrations, capped at 3,000 iterations, so the fractions of its first row differ slightly from those of the design map above. The stretches alone stay admissible down to $\lambda_{\rm s}=2$, apart from 0.2\% of the area. The bend programme of a 1~mm wall is what degrades. Below $\lambda_{\rm s}=2.5$ faces appear that have no room at all for the curvature they need, 22 of them (21~mm$^2$) at $\lambda_{\rm s}=2$. A thinner wall needs proportionally smaller layer differences, and with $\lambda_{\rm s}=3$ walls of 0.5 and 0.25~mm satisfy their margins on every face after 500 iterations.

\begin{table}[htbp]\centering
\caption{Registration of the rounded head B with the margin of Eq.~\eqref{eq:margin} for several intrinsic elongations $\lambda_{\rm s}$ and wall thicknesses, from the map of least distortion with the stop rule (at most 3,000 iterations). Areas are fractions of the target area. No-room faces have $\zeta_i^{\rm req}>\tfrac34\ln\lambda_{\rm s}$.}\label{tab:sensitivity}
\begin{tabular}{lcccc}\toprule
$\lambda_{\rm s}$, wall & outside Eq.~\eqref{eq:admissible} & outside Eq.~\eqref{eq:margin} & no-room faces & no-room area (mm$^2$)\\\midrule
3, 1~mm & 0.0001 & 0.0013 & 0 & 0\\
2.5, 1~mm & 0.0001 & 0.0058 & 0 & 0\\
2.3, 1~mm & 0.0008 & 0.0135 & 2 & 1.7\\
2, 1~mm & 0.0019 & 0.0354 & 22 & 20.8\\
3, 0.5~mm & 0 & 0 & 0 & 0\\
3, 0.25~mm & 0 & 0 & 0 & 0\\\bottomrule
\end{tabular}
\end{table}

\subsection{The bounded design of the rounded head B}\label{sec:boundedB}
The programme without prestress on this map, with the thickness of Eq.~\eqref{eq:hfix}, holds the head exactly and is stable with the vent open. After registration with the margin of Eq.~\eqref{eq:margin}, which is a penalty, and before the constrained solve below, it exceeds the limits slightly: one face needs $\lambda^{\rm req}_{\rm s}=3.02$, and 27 of the 57,723 hinges exceed Eq.~\eqref{eq:bendcap}, by at most $6.4^\circ$, at the ear rims, the rim of the neck and its flat cap. We remove them by the hinge-wise bounded design of Appendix~\ref{sec:unconstrained}, with every face inside Eq.~\eqref{eq:admissible} for $\lambda_{\rm s}=3$ and every hinge inside Eq.~\eqref{eq:bendcap}.

The result is an exact equilibrium, with a residual force of $3\times10^{-17}$ per vertex rms. Its prestress is confined to the active constraints, one face and 27 hinges, and the rest metric differs from the metric of the head by at most 0.3\% in logarithmic stretch. Every face is admissible for $\lambda_{\rm s}=3$, with the largest $\lambda^{\rm req}_{\rm s}$ equal to 3 to six digits and no face above it. After the constrained solve, twelve hinges exceed their capacity by at most $0.004^\circ$, against angle changes of $0.5^\circ$ and more, an error of the inversion from moment to rest angle at faces exactly on the admissible boundary, which we accept as a declared tolerance of $0.01^\circ$. The design also passes the joint layer test of Eq.~\eqref{eq:layerangle}. One pair of admissible layers per face reproduces all 57,723 rest angles exactly, with a layer bound active on one face, and the same holds for the rounded head of Sec.~\ref{sec:rounded} built from the smoothed target. The test does reject designs. Head A designed by the construction of head B (Sec.~\ref{sec:designA}), without rounding, fails it at 25 hinges, by up to $19^\circ$ at the rims of the ears and the neck, and has two faces with no admissible pair of layers. The layer design of Eq.~\eqref{eq:layerdesign} removes both failures (Sec.~\ref{sec:designA}). The half-differences $\mathsf Z_i$ of the passing design reach 0.53, beyond the small strains for which Eq.~\eqref{eq:layerangle} holds, so these few regions of highest curvature need a nonlinear laminate model or a measured coupon before fabrication. Between the 1st and 99th percentiles, $0.94\le\lambda_\parallel\le1.35$, $0.71\le\lambda_\perp\le1.19$, and the rest thickness lies between 0.65 and 1.28 times $h$. The lowest Hessian eigenvalue at the head, rigid motions excluded, is $5.2\times10^{-5}$ vented and $5.8\times10^{-5}$ sealed at atmospheric pressure, comparable to the nematic designs of head A (Sec.~\ref{sec:headAnematic}). The stored head is stable.

The layer design of Eq.~\eqref{eq:layerdesign}, by which head A is designed (Sec.~\ref{sec:designA}), also stores the rounded head B, so both heads follow from the single formulation of Eq.~\eqref{eq:design}. Applied to the same registered map with $\lambda_{\rm s}=3$ and started from the design without prestress, it reaches its final prestress after two linearizations, and the remaining ones reduce the mismatch of Eq.~\eqref{eq:layerangle} to $3\times10^{-9}$ degrees. Every face has both layers admissible, the residual force is $3\times10^{-17}$ per vertex rms, and the head is stable, with lowest eigenvalue $5.1\times10^{-5}$ vented. The joint layer fit of Eq.~\eqref{eq:layerangle}, which this design enforces, admits the 27 rest angles that the hinge-wise estimate of Eq.~\eqref{eq:bendcap} had cut. The layer design keeps every rest angle within $0.016^\circ$ of the design without prestress, and it changes the rest metric by at most $2.2\times10^{-3}$ in logarithmic stretch, on the one face whose stretches lie outside Eq.~\eqref{eq:admissible} without prestress, and by more than $10^{-4}$ on 0.06\% of the area. The largest eigenvalue of $\mathsf Z_i$ is 0.55 in magnitude, and it exceeds 0.1, 0.2 and 0.3 on 9.8\%, 2.7\% and 0.9\% of the faces. Cooled vented by the protocol of Sec.~\ref{sec:roundedcool}, it follows the path of the bounded design, with equal $D$ at $t=20$, 42 and 90, and ends at $D=1.7\times10^{-4}$ with energy $2.7\times10^{-8}$, approaching the $1.1\times10^{-8}$ stored in its head, against $5.0\times10^{-6}$ stored by the bounded design. The retrievals of Sec.~\ref{sec:roundedcool} use the bounded design.

\subsection{Head A within the material limits}\label{sec:designA}
We design head A by the same construction, a programme without prestress on a sphere map registered with the margin of Eq.~\eqref{eq:margin}, with $\lambda_{\rm s}=3$ and fixed material volume, but without rounding. This design is stable, with lowest eigenvalue $3.4\times10^{-5}$ vented, although 190 hinges at the sharpest carved features exceed Eq.~\eqref{eq:bendcap}. It also fails the joint layer test of Eq.~\eqref{eq:layerangle} at 25 hinges, by up to $19^\circ$ at the rims of the ears and the neck, and has two faces with no admissible pair of layers (Sec.~\ref{sec:boundedB}). Its registered sphere has 1.05 times the volume of the head, so a sealed preparation of this design would need a seal at about $41\,^\circ$C by Eq.~\eqref{eq:seal} rather than at the transition, and we use it vented.

The layer design of Eq.~\eqref{eq:layerdesign}, applied to the same unrounded head A on the same registered map with $\lambda_{\rm s}=3$, stops at its limit of 30 linearizations (Sec.~\ref{sec:designform}). Every face then has both layers admissible, the rest angles match Eq.~\eqref{eq:layerangle} to $2\times10^{-6}$ degrees, and the residual force is $3\times10^{-17}$ per vertex rms. The head is stable, with lowest eigenvalue $3.4\times10^{-5}$ vented. Run independently on the saved material, the fit of Sec.~\ref{sec:levels} reproduces every rest angle within $0.01^\circ$ with both layers admissible. The price is a prestress spread thinly over the surface. The rest metric differs from that of the design without prestress by less than $10^{-4}$ in logarithmic stretch on 90\% of the area and by more than $10^{-2}$ on 0.14\% (54 faces), with the largest change, 0.083, at the rims of the ears and the neck. The rest angles change by $0.15^\circ$ rms, by more than $1^\circ$ at 113 of the 57,528 hinges, and by at most $12^\circ$ at the ears. The largest eigenvalue of $\mathsf Z_i$ is 0.77 in magnitude, again beyond the small strains of Eq.~\eqref{eq:layerangle}, and it exceeds 0.1, 0.2 and 0.3 on 31\%, 7.7\% and 2.7\% of the faces. This tail lies at the sharpest carved features, and a nonlinear laminate model or bending coupons would be needed there. Relative to the fabricated sphere, the programme lengthens each face along its director by $0.99\le\lambda_\parallel\le1.61$ and changes it across the director by $0.72\le\lambda_\perp\le1.18$, between the 1st and 99th percentiles of the area of the head, with medians of 1.11 and 1.00. This layer design is the design of head A whose retrievals we report in Secs.~\ref{sec:headA} and \ref{sec:robust}.

\section{Retrieval from the sphere}\label{sec:release}
All retrievals of this section follow the room protocol of Sec.~\ref{sec:controls}. The shell leaves the oven at $T_{NI}=87.3\,^\circ$C, vented through a pinhole for the designs within the material limits and sealed with the hot air for the nematic designs of head A, and cools in room air by Eq.~\eqref{eq:cooling} with $t_c=3$. Times are in the unit of Eq.~\eqref{eq:dynamics}, with $t_c=3$ corresponding to the 2 to 4 minutes in which a 1~mm wall cools in still air, so one unit is about one minute. The cooling sets the pace of the first minutes, while the programme switches on. The later approach is set by the drag of Eq.~\eqref{eq:dynamics}, whose physical value is not known, and Sec.~\ref{sec:timescale} shows how the time to form the head depends on it.

\subsection{Retrieval by cooling}\label{sec:headA}\label{sec:headAnematic}\label{sec:headB0}\label{sec:roundedcool}
Head A is retrieved by cooling with the layer design of Sec.~\ref{sec:designA} (run \texttt{A38klayer\_vented\_t90} in the repository). The shell starts from its fabricated sphere at $D=0.126$. The face, the back of the head and the neck form together. The distance falls to $D=0.070$ at $t=3$, 0.050 at $t=5$ and 0.027 at $t=10.6$, while the programme switches on. The shell then approaches the head along its softest modes, without self-intersection, and reaches $D=0.011$ at $t=26$, $2.0\times10^{-3}$ at $t=63$ and $7.5\times10^{-4}$, or 0.04~mm rms, at $t=90$. The design without prestress on the same map follows the same path, with $D$ equal within $10^{-4}$ at every logged time. The two differ in energy. At $t=90$ the elastic energy is $7.3\times10^{-5}$, the prestress stored in the head, against $2.3\times10^{-7}$ without prestress. Parts of the surface that are more than 5~mm apart on the fabricated sphere keep a gap of at least 0.15~mm between their walls, but at six hinges of the ears the radius of curvature falls to 0.8 times half the thickness. These hinges remain because the design keeps the target. The layer design corrects the programme of the material, not the geometry, and these hinges would need the rounding of Sec.~\ref{sec:rounded}.

\begin{figure}[htbp]\centering
\includegraphics[width=\linewidth]{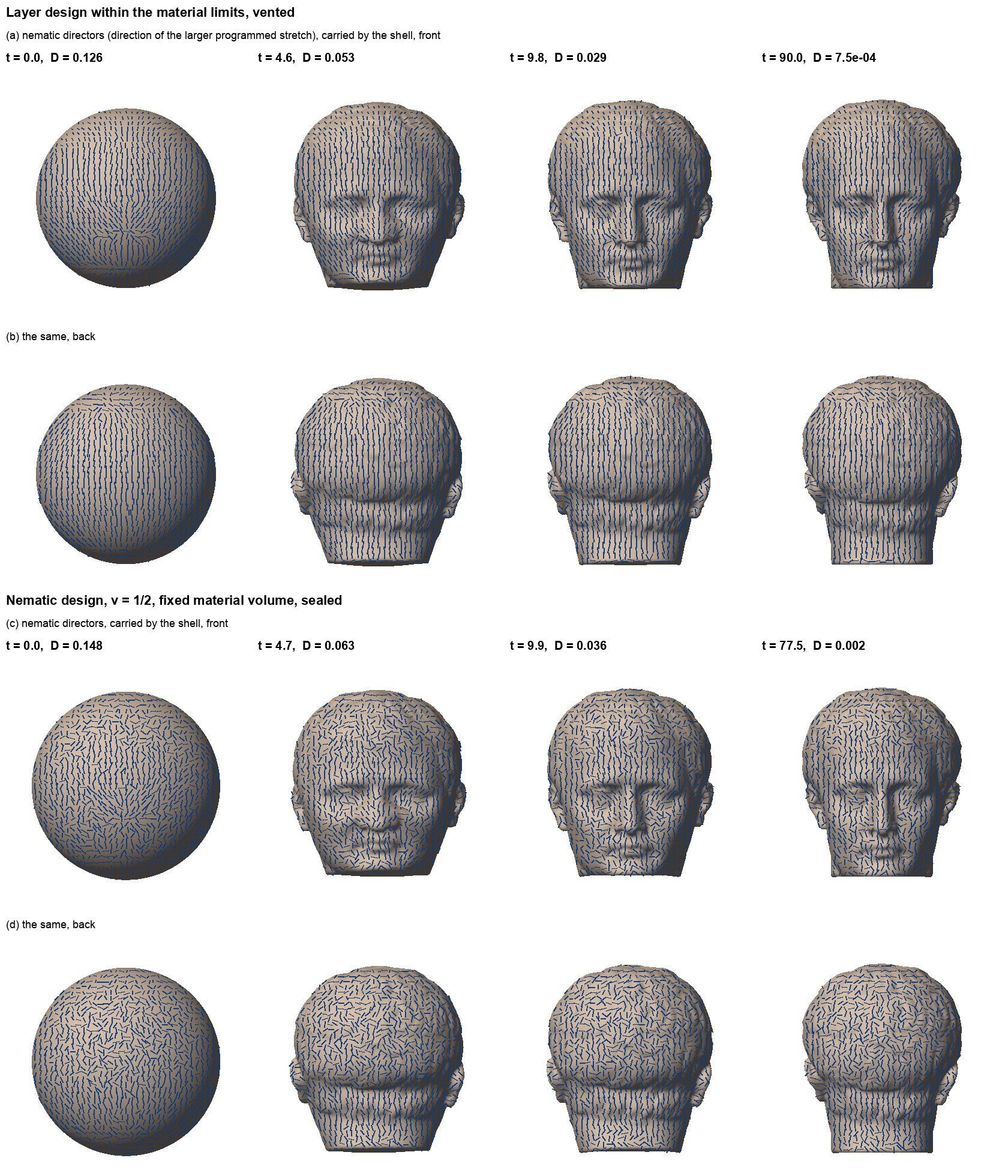}
\caption{Material carried by the shell during the cooling of head A (Sec.~\ref{sec:headA}). Each short line is the director of a face, the direction of its larger programmed stretch, one per cell of a pixel grid, transported with the deformation of its face. (a) Layer design within the material limits, vented, faces visible from the front. (b) The same from the back. (c) Nematic design with $\nu=1/2$, nominal $\lambda_\parallel\le2$ (largest value 2.01) and fixed material volume, air sealed at 87~$^\circ$C and cooled to 25~$^\circ$C, front. (d) The same from the back. Labels give the time and $D$ (Eq.~\eqref{eq:distance}). Movies: \texttt{HeadA\_layer\_directors.mp4}, \texttt{HeadA\_nematic\_nu05\_fixedvolume\_cooling.mp4}, \texttt{HeadA\_nematic\_nu05\_fixedvolume\_directors.mp4}.}\label{fig:directors}
\end{figure}

Figure~\ref{fig:directors}a,b follows the material during this cooling. The director of a face, the direction of its larger programmed stretch relative to the sphere, is fixed in the material, and we draw it along the image of that direction under the current deformation of the face. Between the 1st and 99th percentiles of the area, the larger stretch ranges from 0.99 to 1.60 and the smaller one from 0.72 to 1.18. On most of the sphere the directors run from the crown toward the neck, because the head is taller than the sphere is wide. Near the mouth and the chin they turn across this direction, in a band visible on the front of the sphere. On cooling, the pattern is carried with the surface into its arrangement in the target.

A monodomain nematic elastomer ties the two programmed stretches, $\lambda_\perp=\lambda_\parallel^{-1/2}$ (Sec.~\ref{sec:levels}). With the sphere of Sec.~\ref{sec:model}, no single exponent $\nu$ of a relation $\lambda_\perp=\lambda_\parallel^{-\nu}$ fits the designed metric (rms logarithmic misfit about 0.06 for head A, 0.2 for head B). The misfit belongs to the sphere map, which has two degrees of freedom per vertex against one condition per face. We therefore choose the map so that every face satisfies $\log\lambda_\perp-c_{\rm s}=-\nu(\log\lambda_\parallel-c_{\rm s})$, where the constant $c_{\rm s}$, common to all faces, sets the size of the sphere. The case $\nu=1$ is a mathematical benchmark rather than the standard incompressible monodomain material, for which $\nu=1/2$. It requires an area-preserving map, which exists for smooth surfaces of equal area \cite{moser}. For a triangulation with inequality and regularity conditions, existence is a numerical question, which we resolve by registration only for our targets. The small residual of the map is removed exactly by the least-prestress design of Sec.~\ref{sec:design}, with the nematic condition as a constraint on each face.

For head A this gives exact and stable equilibria, both retrieved by cooling. With $\nu=1$ the nematic condition holds to $10^{-9}$, the residual force is $2\times10^{-16}$ per vertex, the lowest Hessian eigenvalue is $4.0\times10^{-5}$, and $\lambda_\parallel\le1.67$ on 99\% of the faces. Cooled with the air sealed at 87~$^\circ$C, this shell reaches $D=0.0026$ at $t=63$. With $\nu=1/2$, the value of an incompressible monodomain, the map needs $\lambda_\parallel=3.5$ at the 99th percentile, which a penalty on larger stretches brings to 1.99. The bound $\lambda_\parallel\le2$ is therefore nominal, with largest value 2.01. The design then has a residual force of $3\times10^{-17}$ per vertex and a lowest eigenvalue of $3.6\times10^{-5}$, and the nematic condition holds to $5\times10^{-5}$ rms and $4\times10^{-3}$ in the worst face. In 95 faces (0.25\% of the area) the order $\log\lambda_\parallel-c_{\rm s}$ is negative but at most 0.0025 in magnitude, so these faces need practically no nematic order. The uniaxial relation thus holds approximately rather than exactly. This shell reaches $D=0.0036$ at $t=61$. Redone with fixed material volume (Eq.~\eqref{eq:hfix}), the design is again an exact and stable equilibrium, with residual force $3\times10^{-17}$ per vertex and lowest eigenvalue $3.5\times10^{-5}$, and reaches $D=0.0020$ at $t=77$ without self-intersection (Fig.~\ref{fig:directors}c,d). Unlike the rounded head B, this design is not bounded in curvature, since its bend programme was not limited by the two-layer capacity.

\begin{figure}[htbp]\centering
\includegraphics[width=\linewidth]{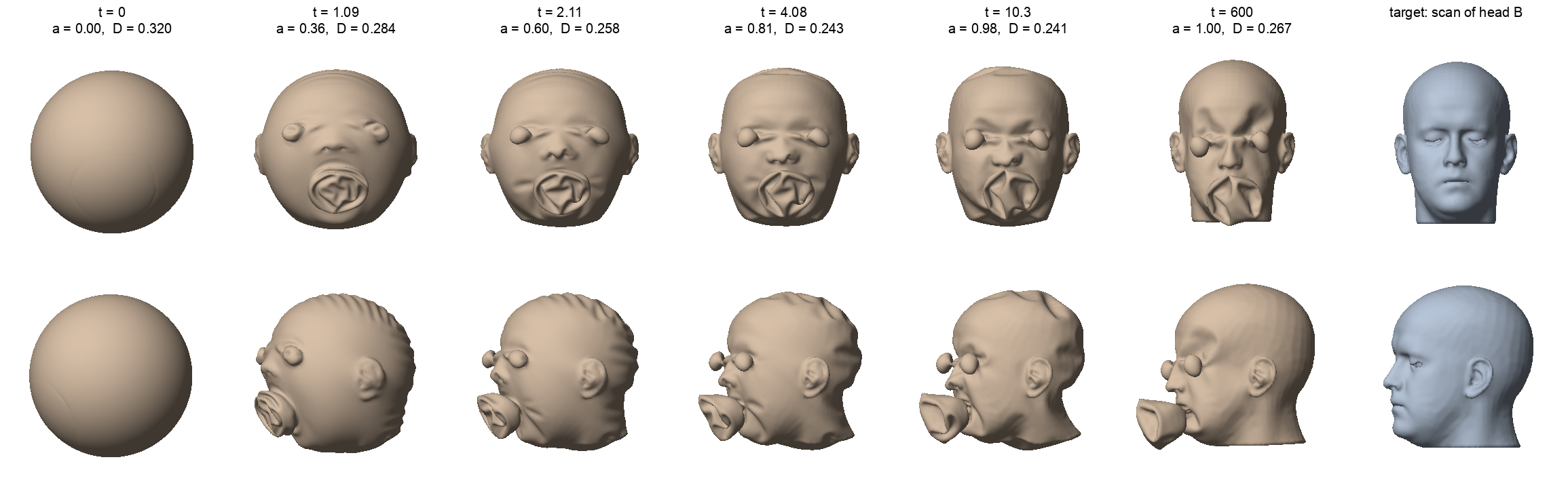}
\caption{Sculpting a monster: an attempt to recover the original scan of head B. The baseline design of Appendix~\ref{sec:unconstrained} is cooled vented with $t_c=3$ and continued at full activation to $t=600$. Top row: front view, bottom row: side view, both aligned to the scan by the rigid motion of Eq.~\eqref{eq:distance}. Labels give the time, the activation $a$ of Eq.~\eqref{eq:cooling} and $D$ of Eq.~\eqref{eq:distance}. The last column is the target. Movie: \texttt{HeadB\_scan\_wrong\_shape\_cooling.mp4} (repository).}\label{fig:monster}
\end{figure}

For the scan of head B the baseline design of Appendix~\ref{sec:unconstrained}, vented, starts from its stress-free sphere at $D=0.320$. The shell reaches $D=0.241$ at $t=10$, while the programme switches on, and then drifts slowly away from the head, to $D=0.255$ at $t=61$, without self-intersection and with volume $1.09V_\star$. At that time the shell is not yet at rest: its Hessian, rigid motions excluded, has three negative eigenvalues, down to $-1.0\times10^{-5}$. Continued at full activation, it reaches $D=0.267$ at $t=600$ and creeps on, to $D=0.264$ at $t=4000$, while its energy falls from $9.04\times10^{-3}$ to $8.63\times10^{-3}$. A Newton solve at $a=1$ with the magnetic moments removed, started from the state at $t=600$, converges to a largest vertex speed of $3\times10^{-8}$ at a state within $6\times10^{-6}$, in the distance of Eq.~\eqref{eq:distance}, of that at $t=4000$, with all relaxation rates positive, the lowest 0.0048. We call this equilibrium $X_{\rm trap}$. The shell thus comes to rest in a stable shape far from the head, a local minimum of the programmed energy, and further cooling does not move it. Figure~\ref{fig:monster} shows the shell at six times. The pockets behind the eyelids and the cavity behind the lips turn outward by $t\approx1$, when about a third of the programme is on, and stay out for the rest of the run.

\begin{figure}[htbp]\centering
\includegraphics[width=\linewidth]{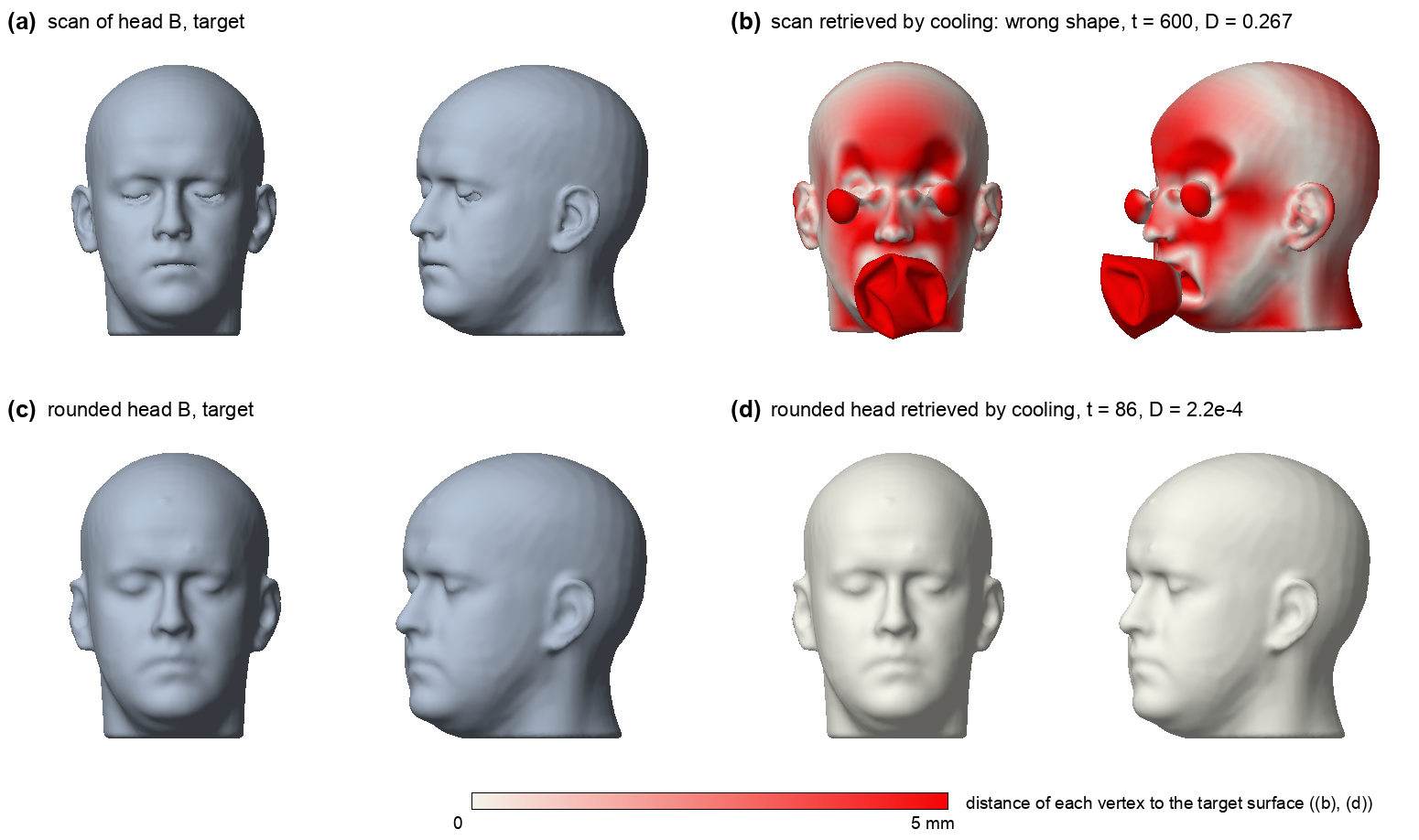}
\caption{The wrong shape of the scan and the retrieval of the rounded head B, each from the front and obliquely. (a) The scan of head B, target of the baseline design of Appendix~\ref{sec:unconstrained}. (b) The last state of its retrieval by cooling, vented, with $t_c=3$, continued at full activation to $t=600$ ($D=0.267$). The pockets behind the eyelids and the cavity behind the lips are turned inside out. (c) The rounded head B of Sec.~\ref{sec:rounded}. (d) The last state of the retrieval of its bounded design (Sec.~\ref{sec:roundedcool}), at $t=86$ ($D=2.2\times10^{-4}$). The shells in (b) and (d) are aligned to their targets by the rigid motion of Eq.~\eqref{eq:distance} and colored by the distance of each vertex to the target surface, from white (0) to red (5~mm or more). This distance has a median of 2.3~mm and a maximum of 26~mm in (b), and a median of 0.01~mm and a maximum of 0.06~mm in (d).}\label{fig:headBwrong}
\end{figure}

A closed surface with the programmed metric can take several shapes, differing in the sign of curvature of its features. In the stable shape (Fig.~\ref{fig:headBwrong}b) the nose is formed, but the pockets behind the eyelids and the cavity behind the lips are turned inside out and stand out of the face, while the rounded head B is recovered almost exactly (Fig.~\ref{fig:headBwrong}d). We split the squared distance of Eq.~\eqref{eq:distance} over regions of the head with its weights $w_v$. The surfaces that the rounding of Sec.~\ref{sec:rounded} removes, the slits of the eyes and the mouth with the pockets and the cavity behind them, are 15\% of the weight and carry 88\% of the squared distance, with an rms distance of 37~mm. The ears carry 4\% of the weight and 0.4\% of the squared distance. The rest of the head, 81\% of the weight, carries 12\%, with an rms distance of 5.9~mm, so the skull, cheeks and jaw are distorted as well but far less. The misfit is thus concentrated at the folded features. These are distances between each vertex and its own vertex of the head, the correspondence of Eq.~\eqref{eq:distance}. The coloring of Fig.~\ref{fig:headBwrong} instead gives the distance of each vertex to the nearest point of the target surface, which is smaller, since an everted pocket can lie near another part of the face.

This failure is why the results for head B are given for a rounded version of the scan. The rounding of Sec.~\ref{sec:rounded} approximates the target, not the model. It replaces the solid bounded by the scan by its morphological opening with a ball of radius 1~mm, which blunts the thin rims of the ears, followed by a closing with a ball of radius 4~mm, which fills the slits of the closed eyelids and lips and with them the pockets and the cavity behind them. The visible surface of the face is kept, and the rounded head lies on average 0.14~mm from the scan. What is lost is the inside of the slits, hidden behind the closed eyes and mouth, so that 16\% of the area of the scan lies more than 1~mm from the rounded head (Fig.~\ref{fig:headBrounded}). The rounded head has no gap narrower than the 1~mm wall, it can be programmed within the material limits (Sec.~\ref{sec:boundedB}), and it is recovered by cooling (Fig.~\ref{fig:headBwrong}d).

\begin{figure}[htbp]\centering
\includegraphics[width=\linewidth]{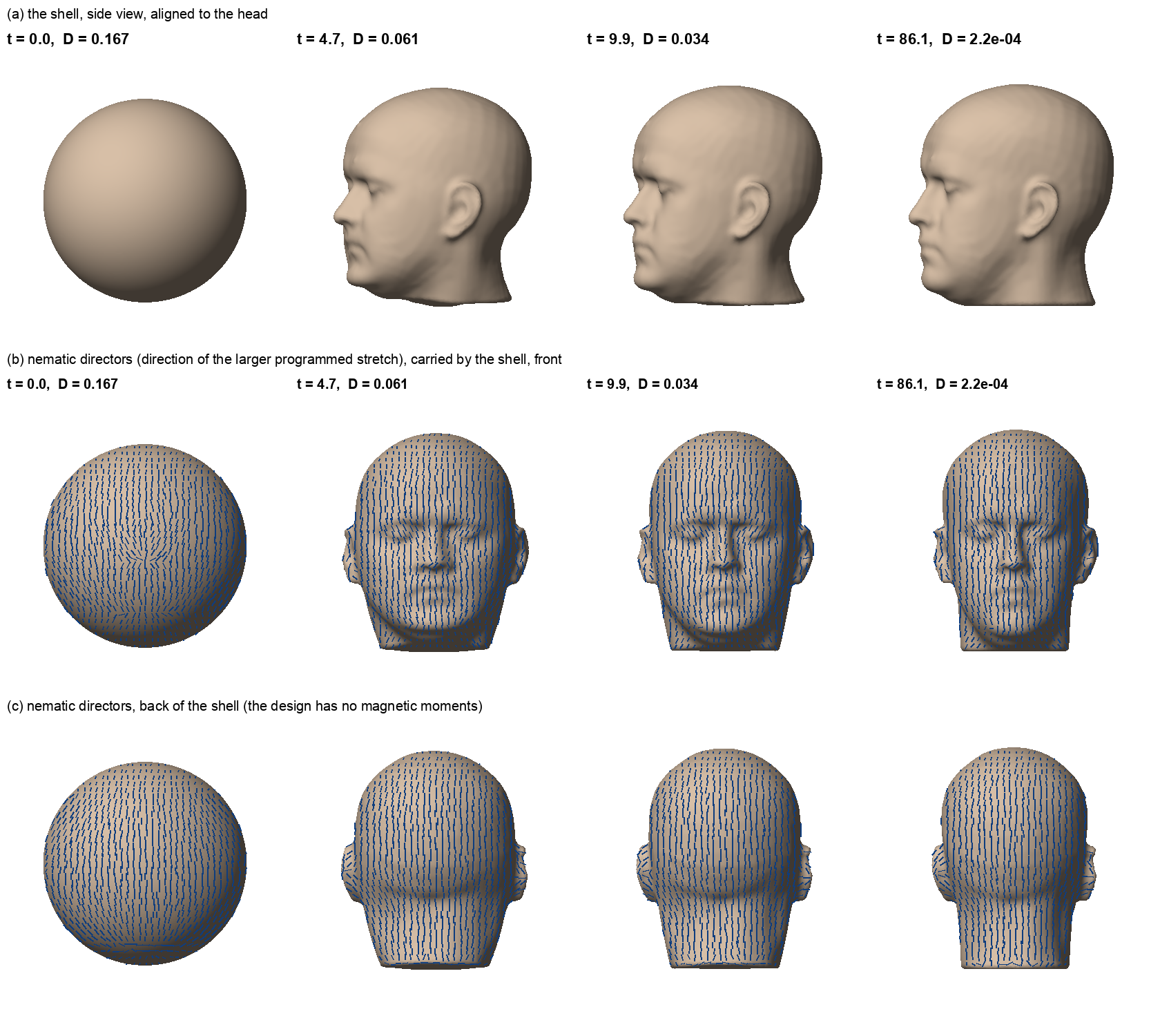}
\caption{Retrieval of the rounded head B (Fig.~\ref{fig:headBrounded}b) by cooling, for the bounded design (polydomain elastomer with $\lambda_{\rm s}=3$, Eqs.~\eqref{eq:admissible} and \eqref{eq:bendcap}, fixed material volume, 1~mm wall), vented and cooled from 87.3 to 25~$^\circ$C. (a) The shell from the side, aligned by the rotation of Eq.~\eqref{eq:distance}, at four times. (b) Directors (direction of the larger programmed stretch), on faces visible from the front, carried by the deformation. (c) The same from the back. Labels give the time and $D$ of Eq.~\eqref{eq:distance}, from 0.167 at the sphere to $D=2.2\times10^{-4}$ at $t=86.1$. Movies: \texttt{HeadB\_scanrounded\_cooling.mp4}, \texttt{HeadB\_scanrounded\_directors.mp4} (repository).}\label{fig:headBcool}
\end{figure}

The bounded design of the rounded head B (Sec.~\ref{sec:boundedB}) is cooled vented by the same protocol (Fig.~\ref{fig:headBcool}). From the fabricated sphere at $D=0.167$, the distance of Eq.~\eqref{eq:distance} falls to $D=0.084$ at $t=3$, when about three quarters of the programme is on, to $D=0.034$ at $t=10$, $D=0.014$ at $t=20$ and $D=0.0031$ at $t=40$. At $t=86$ it is at $D=2.2\times10^{-4}$. After alignment its vertices lie on average 0.008~mm and at most 0.065~mm from the rounded head, and, measured one-sided from the shell to the scan, on average 0.15~mm and at most 2.0~mm from the scan. There are no self-intersections or steric contacts, and the smallest ratio of face area to rest area is 0.950. We also check the clearance of the wall with its current thickness $hA_i^{\rm s}/A_i$ at every saved state. Parts of the surface that are more than 5~mm apart on the fabricated sphere keep a gap of at least 0.38~mm between their walls over the whole run. The radius of curvature at every hinge stays at least 1.10 times half the current thickness, the smallest value occurring at the rims of the ears, so the inner and outer surfaces of the wall do not cross. These checks are made on the saved states, and on straight paths between consecutive saved states none of 1,755 intermediate states intersects itself, which is still not a continuous collision test along the actual trajectory. As for head A, the directors run from crown to neck on most of the surface, turn around the nose and the mouth, and are carried with the shell into the head.

Rounding thus trades the closed eyelids and lips and the sharpest rims for a head that a polydomain elastomer with $\lambda_{\rm s}=3$ and a 1~mm wall can store and reach by cooling. The slits remain beyond such a wall, since the lips are closer together than the wall is thick and the lid rims bend more sharply than the wall allows (Fig.~\ref{fig:headBrounded}c), and forming them would need a thinner wall or a bend programme beyond the two-layer estimate.

\subsection{Robustness of retrieval and numerical checks}\label{sec:robust}\label{sec:numchecks}
We perturb the retrieval of the layer design of head A in three ways, all under the room protocol with the vent open. Two starts are spheres dented by a random normal displacement of rms $0.01R$, smoothed over a few triangles. Two programmes carry random fabrication errors. Every rest metric is replaced by $\bar G_i^{1/2}e^{\varepsilon N}\bar G_i^{1/2}$, written in an orthonormal frame, with $N$ a random symmetric matrix of standard normal entries and $\varepsilon=0.04$, which changes the principal logarithmic stretches by 0.020 rms. On the faces whose two stretches differ by more than 0.05 in logarithm, it turns the director by a median of $4^\circ$ and by more than $12^\circ$ to $14^\circ$ on a tenth of them, and more where the stretches nearly coincide and the director is ill defined, and every rest angle receives a random error of 0.02~rad rms. The fifth run cools three times faster, with $t_c=1$.

\begin{figure}[htbp]\centering
\includegraphics[width=\linewidth]{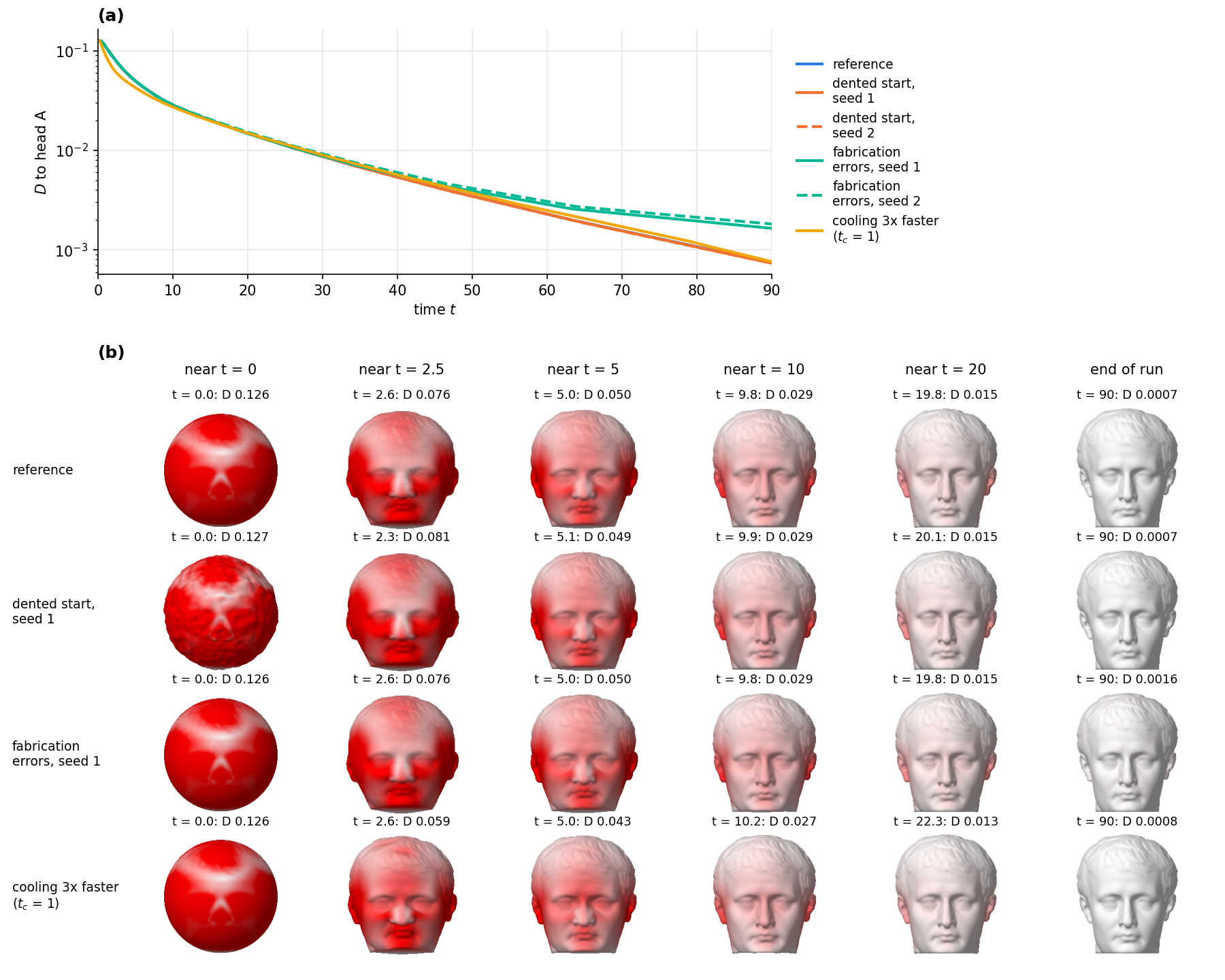}
\caption{Perturbed retrievals of the layer design of head A by cooling in room air, vented. (a) Distance to the head, Eq.~\eqref{eq:distance}, against time for the reference cooling ($t_c=3$), two starts from dented spheres (rms $0.01R$), two programmes with fabrication errors (0.020 rms in logarithmic stretch, a median of $4^\circ$ in director, 0.02~rad in rest angles) and a cooling three times faster ($t_c=1$). The reference curve is hidden under the curves of the fabrication-error runs up to $t\approx40$ and under those of the dented starts afterwards. (b) Shells of four runs at the times shown, front view aligned to the head, colored by the distance of every vertex to its position in the head, from white (0) to red ($0.1R$ or more). The last column is the last saved state of each run. Movie: \texttt{HeadA\_robustness.mp4}.}\label{fig:robustness}
\end{figure}

Every run reaches the head (Fig.~\ref{fig:robustness}). The dented starts begin at $D=0.127$ against 0.126 for the sphere, and their distance to the head exceeds that of the reference by at most 0.005 at $t=2.5$ and differs from it by less than $10^{-3}$ from $t=5$ on. They end at $D=7.3\times10^{-4}$, 0.04~mm for a head 10~cm tall, with the energy of the reference, $7.31\times10^{-5}$, to three digits. The distance of the runs with fabrication errors differs from that of the reference by less than $10^{-3}$ up to $t=40$, and they end at $D=1.6$ and $1.8\times10^{-3}$, about 0.1~mm. They end at a shape slightly different from the head because their programme is different, and their final energies of $1.8\times10^{-2}$ measure the frustration of the perturbed rest data, which no shape satisfies exactly. Faster cooling brings the shell closer to the head early, $D=0.059$ against 0.076 at $t=2.5$, and ends at $D=7.6\times10^{-4}$. No run produces a self-intersection, and the smallest ratio of current to rest face area stays above 0.87.

A shell taken from an oven also cools unevenly and starts imperfect, and we model both. The cooling time $t_c$ of Eq.~\eqref{eq:cooling} grows with the local wall thickness and falls with the local heat transfer of natural convection, which varies over a body in still air by tens of percent. The transition temperature varies with the local crosslink density by a degree or two. In each of three noisy runs, every face $i$ cools with its own time $\phi_it_c$ and switches on at its own transition temperature $T_{NI}+\delta T_i$, and a hinge follows the mean activation of its two faces. Here $\ln\phi_i$ and $\delta T_i$ are independent smooth Gaussian random fields on the fabricated sphere, with correlation length $0.3R$ and rms values 0.15 and $1.5\,^\circ$C, so that $\phi_i$ lies between 0.69 and 1.48 between its 1st and 99th percentiles. The start is dented in addition by a smooth random normal displacement of rms $0.02R$ with correlation length $0.4R$, twice the dents above. All three runs reach the head, at $D=6.9$ to $7.8\times10^{-4}$ against $7.5\times10^{-4}$ for the reference, with the final energy of the reference to three digits. We measure the difference between a noisy run and the reference by Eq.~\eqref{eq:distance}, with the reference state interpolated to the same time in place of the head. It is 0.018 to 0.020 at the start. The dent heals first, and by $t=0.5$ the difference has fallen to 0.005 to 0.009. While the faces switch on at different times it stays between 0.004 and 0.006, up to $t\approx4$, and it then decays, to 1 to $2\times10^{-3}$ at $t\approx15$ and to $10^{-4}$ at $t=90$. After the first instant the difference never exceeds its value at the start, so the noisy trajectories do not separate from the reference at any time we resolve.

The rounded head B passes the same tests, with the same perturbations of its bounded design. The two dented starts end at $D=1.7\times10^{-4}$ with the energy of the reference, $5.00\times10^{-6}$, and their distance to the head differs from that of the reference by at most 0.004 throughout. The two programmes with fabrication errors end at $D=1.5$ and $1.7\times10^{-3}$, about 0.09~mm, with final energies of $1.9\times10^{-2}$, and cooling three times faster ends at $D=1.9\times10^{-4}$. The three runs with uneven cooling and larger dents described above end at $D=1.3$ to $1.6\times10^{-4}$ against $1.7\times10^{-4}$ for the reference, again with its final energy. Their difference from the reference follows that of head A, from 0.017 to 0.019 at the start to 0.005 to 0.007 up to $t\approx3$, $2\times10^{-3}$ at $t\approx15$ and $10^{-4}$ at the end. No run produces a self-intersection.

We test the picture of Sec.~\ref{sec:dynamics} by freezing the cooling. From the states of the reference run and of two noisy runs at five times, we relax the shell under the reference potential $U(\cdot,t)$ held fixed at that time, until the largest vertex speed falls below $10^{-8}$, and compute the lowest relaxation rates $\rho$ of $\mathsf K\Psi=\rho\Gamma\Psi$ (Sec.~\ref{sec:dynamics}) at the end. For both heads, all three states relax to the same minimum at every time, with energies equal to five digits and shapes within $10^{-5}$ of one another in the distance of Eq.~\eqref{eq:distance}. For head A the lowest rate of this minimum is 0.76 at $a=0.13$, 0.25 at $a=0.47$, 0.10 at $a=0.74$, 0.052 at $a=0.91$ and 0.044 at $a=0.996$. For head B it is 0.93, 0.25, 0.10, 0.080 and 0.068 at $a=0.13$, 0.42, 0.71, 0.90 and 0.996. A search for the lowest eigenvalues from below finds no negative one. The minimum $X_{\rm m}(t)$ of Eq.~\eqref{eq:movingmin} thus exists at every sampled time, its lowest rate falls smoothly without approaching zero, and its distance to the head falls from 0.111 to $5.5\times10^{-4}$ for head A and from 0.145 to $7.4\times10^{-4}$ for head B. We find no sign of a fold or a bifurcation at these times. The continuation of Sec.~\ref{sec:dynamics} closes the gaps between them. For head A the branch continued up from the sphere reaches the head, and the branch continued down from the head reaches the sphere. Neither has a branch end, and the two lie within $4\times10^{-4}$ of each other at every activation, which is the error of interpolating between continuation points. The lowest rate along the branch never falls below 0.043. For the rounded head B the same holds, with the two branches within $2\times10^{-4}$ and the lowest rate above 0.064. For both designs the minimum that carries the shell is thus a single stable branch from the sphere to the head.

The shell does not sit at this minimum. Its distance from it, the lag of Eq.~\eqref{eq:lag}, is 0.016 at $t=0.47$, about 0.036 between $t=1.5$ and 6, and still 0.019 at $t=15$ for head A, and similar for head B. Measured against the continued branch at every saved state of the runs with the activation resolved (Sec.~\ref{sec:dynamics}), the lag grows to 0.036 at $a=0.63$ for head A and to 0.038 at $a=0.77$ for the rounded head B, and falls to 0.023 and 0.026 at $a=0.99$.

To test Eqs.~\eqref{eq:lag} and \eqref{eq:qslow} over the rate, we cooled head A with $t_c=0.3$, 1, 10 and 30 besides $t_c=3$, with the activation step bounded as in Sec.~\ref{sec:dynamics}. All five runs reach the head, ending at $D\le2.4\times10^{-3}$, so even cooling ten times faster than the reference retrieves it. The largest lag behind the continued branch is 0.078, 0.056, 0.036, 0.018 and 0.0078 for $t_c=0.3$, 1, 3, 10 and 30. It falls by 2.2 from $t_c=10$ to 30, close to the factor 3 of Eq.~\eqref{eq:lag}, and much less at fast cooling, where the shell does not keep up with the minimum and Eq.~\eqref{eq:lag} no longer applies. The measured dissipation is $Q_{\rm d}=0.170$, 0.093, 0.046, 0.0195 and 0.0084, equal to the work $W_{\rm p}$ to within 1\%. Evaluated on the continued branch, Eq.~\eqref{eq:qslow} gives $0.225/t_c$, with $\Gamma_a$ between 0.26 and 0.47 along the branch. The measured value is 0.23, 0.41, 0.61 and 0.87 of this estimate for $t_c\le10$ and 1.12 times it for $t_c=30$. We take $\Gamma_a$ from differences between continuation points 0.05 apart in $a$, which underestimate it where the branch curves, and this is the likely source of the 12\% excess, although we have not checked it on a finer branch. The dissipation thus approaches the slow limit of Eq.~\eqref{eq:qslow} from below, because a lagging shell cuts the corners of the branch. We evaluate Eq.~\eqref{eq:lag} at the frozen minima, with $\dot X_{\rm m}$ from Eq.~\eqref{eq:movingmin}. It points along the measured lag, with cosines of 0.75 to 0.98 in the inner product of $\Gamma$ for both heads, but its size is right only in the middle of the cooling. For head A it gives 0.039, 0.063, 0.056 and 0.040 at the first four times, 2.4 times the measured lag at $t=0.47$ and 1.2 times it at $t=6.2$, and 0.002 against 0.019 at $t=15$. Both deviations come from the history term that Eq.~\eqref{eq:lag} omits \cite{ashwin2012}. Early in the cooling the lag has not yet grown to its adiabatic value, since $t=0.47$ is shorter than $1/\rho_{\min}=1.3$. Late, the lag left from the fast stage decays at the lowest rate, 0.044, while the minimum has nearly stopped. The estimate $|\dot X_{\rm m}(t)|_\Gamma/\rho_{\min}$, the right-hand side of Eq.~\eqref{eq:lagbound} with the current speed of the minimum in place of the supremum, exceeds the measured lag by factors of 2 to 5 at the first four times for both heads, and the supremum keeps the bound at $t=15$, where the current speed alone does not. The softest rates near the head, about 0.05, are slow compared with $1/t_c$, so the retrieval at $t_c=3$ is not quasi-static. It succeeds because the lagging and noisy shells stay in the basin of the minimum that the cooling carries to the head. The negative rates of the Hessian evaluated at the moving states, down to $-0.21$ in the noisy runs, belong to these lagging states, which are not equilibria, and not to the minimum.

The same test on the scan of head B, with its baseline design, gives the opposite result. We stopped each relaxation at a relaxation time of 300. Frozen at $a=0.11$, the shell relaxes to a stable minimum at $D=0.311$, still near the sphere, with a lowest rate of 0.041, twenty times below that of the rounded head B at the same stage. Frozen at $a=0.49$, it has not come to rest, ending at $D=0.277$ with a negative rate of $-0.0048$, so this relaxation does not locate the minimum at that stage. Frozen at $a=0.90$, it ends at $D=0.261$, 0.035 from the wrong state $X_{\rm trap}$ of Sec.~\ref{sec:headB0}, with a lowest rate of $5\times10^{-4}$ and a largest speed of $2.5\times10^{-3}$. Frozen at $a=0.996$, it ends within 0.010 of $X_{\rm trap}$, at $D=0.265$, with a lowest rate of $3\times10^{-4}$ and a largest speed of $6\times10^{-4}$. Cooling ten times more slowly, with $t_c=30$, does not reach the head either, but it ends in a different wrong state. The slow shell tracks the reference run at equal activation within 0.005 in $D$, comes closest to the head at $D=0.252$, and at $t=400$ drifts at $D=0.287$, 0.041 from $X_{\rm trap}$, with an energy of $7.7\times10^{-3}$ against $8.6\times10^{-3}$ for $X_{\rm trap}$. Relaxed further at $a=1$ to $t=4000$, with the magnetic moments removed, it settles at $D=0.290$, 0.045 from $X_{\rm trap}$, with energy $7.63\times10^{-3}$. A Newton solve there converges to a largest vertex speed of $4\times10^{-7}$, with all relaxation rates positive, the lowest 0.0041. This state, $X_{\rm slow}$, is a second stable wrong minimum, of lower energy than $X_{\rm trap}$. Under the same final potential the two rates of cooling thus end in different wrong minima, and neither reaches the head.

Finally, we checked the forward model on the bounded design of the rounded head B at full activation, vented, at the fabricated sphere, at the head, and at the head with random vertex displacements of $5\times10^{-4}R$. Along four random directions, central differences of the energy reproduce its gradient to a relative error of at most $2.5\times10^{-5}$ at the sphere and $5\times10^{-8}$ at the displaced head, and central differences of the gradient reproduce the products of the Hessian with these directions to $6\times10^{-9}$ in all three states. The Hessian is symmetric to machine precision, a rigid motion changes the energy by at most $2\times10^{-12}$ relative to its value, and the gradient has no component along the rigid motions beyond $10^{-6}$ of its norm. At the head the six lowest eigenpairs, with rigid motions excluded, have relative residuals of order $10^{-10}$. The contact and cutoff switches of the steric term are not exercised by these states.

To test the dependence on the mesh, we repeated the construction of Secs.~\ref{sec:rounded} and \ref{sec:roundedcool} on a mesh of 9,572 faces. There the design without prestress already lies within Eqs.~\eqref{eq:admissible} and \eqref{eq:bendcap}, with $\lambda^{\rm req}_{\rm s}\le2.61$, and is stable, with a lowest eigenvalue of $2.8\times10^{-4}$. Cooled in the same way, it follows the finer mesh closely while the programme switches on, at $D=0.083$ against 0.084 at $t=3$ and 0.055 against 0.059 at $t=5$, and then converges faster, by factors of 1.4 to 2 between $t=10$ and 60, ending at $D=5.7\times10^{-5}$ at $t=90$. The early stage, set by the cooling, is thus converged in the mesh, while the late approach depends on the soft modes of the stored head and with them on the resolution.

To test the time integration, we repeated the cooling of the rounded head B with the local error tolerance $2\times10^{-4}R$ instead of $2\times10^{-3}R$ (65 instead of 43 accepted steps). The distances agree to about 2\% while the head forms, $D=0.082$ against 0.084 at $t=3$ and 0.034 at $t=10$ in both runs, and to 5 to 25\% in the late approach, $D=0.0024$ against 0.0029 at $t=40$. The final distance at $t=90$ is $9.1\times10^{-5}$ against $1.7\times10^{-4}$. A local error tolerance is not a bound on the global shape error, and these differences, of order $10^{-4}$ in $D$ or 0.005~mm, are the accuracy of the late distances that we quote.

\subsection{Comparison of the two heads}\label{sec:compareAB}
\begin{figure}[htbp]\centering
\includegraphics[width=\linewidth]{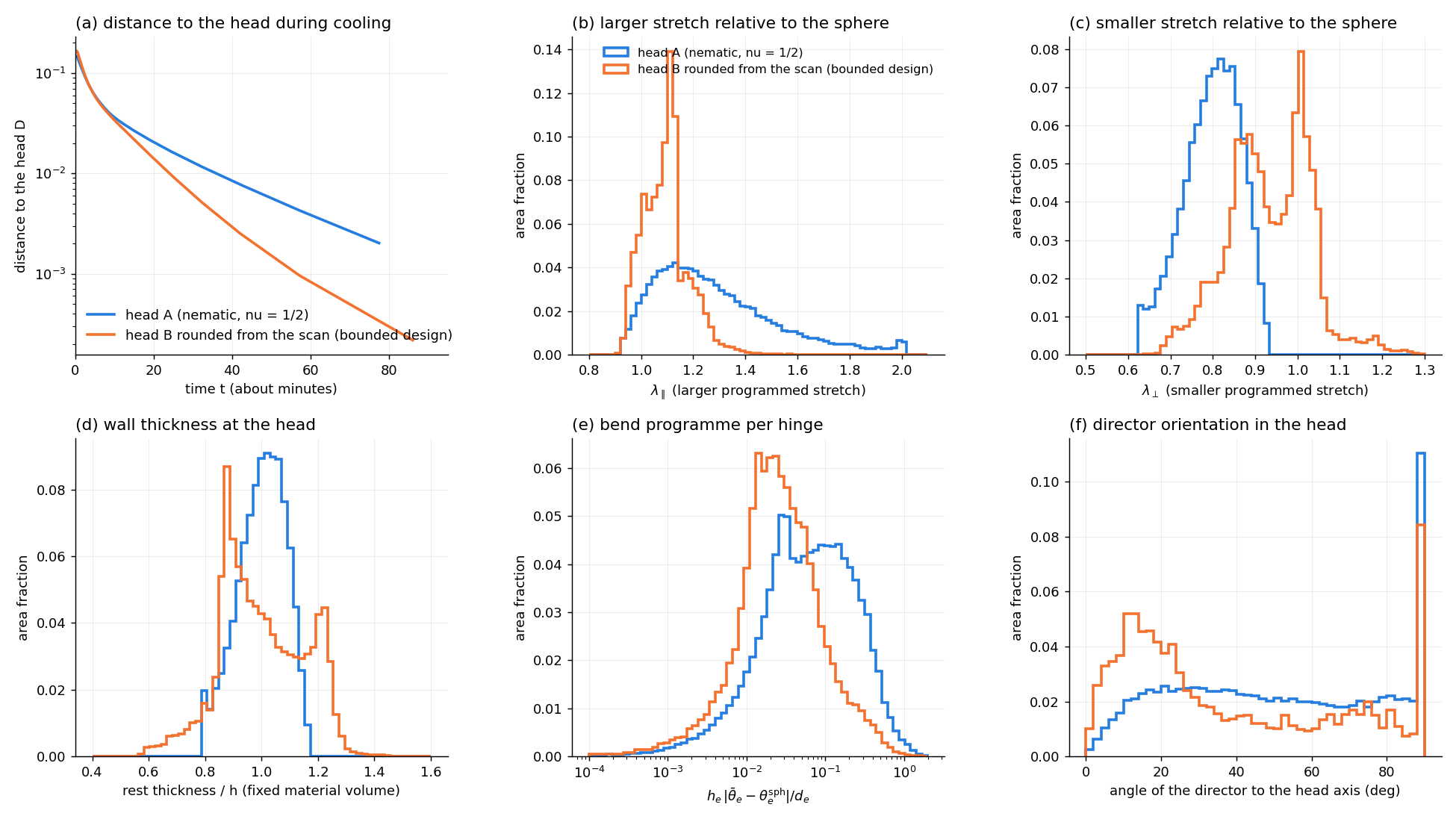}
\caption{Head A, nematic design ($\nu=1/2$, fixed material volume, sealed, Sec.~\ref{sec:headAnematic}), and rounded head B, bounded design (vented, Sec.~\ref{sec:roundedcool}), both cooled from 87.3 to 25~$^\circ$C by Eq.~\eqref{eq:cooling}. (a) Distance $D$ of Eq.~\eqref{eq:distance} against time. (b), (c) Principal stretches $\lambda_\parallel\ge\lambda_\perp$ of the rest metric relative to the fabricated sphere, per face, area-weighted in the head. (d) Rest thickness of Eq.~\eqref{eq:hfix} in units of $h$. (e) Bend programme per hinge, $h_e$ times the rest-angle change from the sphere over the centroid distance $d_e$, weighted by the area of the two faces. (f) Angle between the director in the head and the neck-to-crown axis. The peak at $90^\circ$ comes mostly from the flat cap of the neck (10\% of the area of head A, 7.5\% of head B).}\label{fig:compareheads}
\end{figure}

Sealed, head B resembles the carved head A, and Fig.~\ref{fig:compareheads} compares the two retrievals and programmes. Head A is shown with its nematic design of $\nu=1/2$ at fixed material volume (Sec.~\ref{sec:headAnematic}), sealed, and head B with the bounded design above, vented. The designs belong to different classes: head A follows the uniaxial relation of a monodomain on a nematic sphere map, while head B uses the polydomain range, so the comparison concerns these two designs and not the heads alone. The starting membranes are nearly identical: spheres with a uniform 1~mm wall, of radius 52.0~mm for head A, 0.955 times the radius of its sphere of equal area, and 53.1~mm for head B, the radius of its sphere of equal area, with 1.21 and 1.19 times the volume of the head.

The programmes differ strongly. Head A is anisotropic everywhere: between the 1st and 99th percentiles of the area, each face lengthens along its director by $0.95\le\lambda_\parallel\le1.99$ and shortens across it by $0.63\le\lambda_\perp\le0.92$, with area changes of only 0.87 to 1.26 and directors in all orientations. Head B is close to isotropic, with $0.94\le\lambda_\parallel\le1.35$ and $0.71\le\lambda_\perp\le1.19$. It forms mainly by area changes, between 0.78 and 1.54, so its wall varies more, from 0.65 to 1.28 times $h$ against 0.79 to 1.15 for head A. Where head B is anisotropic, its director runs mostly from crown to neck, and 53\% of its area has the director within $30^\circ$ of the head axis, against 28\% for head A. Head B has the smaller bend programme. The wall times the programmed curvature change has a median of 0.025 against 0.062, exceeds 0.3 on 2.8\% of the hinges against 11\%, and peaks at 1.6 against 2.3. Head B passes the joint layer test of Eq.~\eqref{eq:layerangle}, while the design of head A was not limited by Eq.~\eqref{eq:bendcap}. Head B needs $\lambda_{\rm s}=3.00$ at its most demanding face and head A 2.53, with medians of 1.30 and 1.55.

The two distances fall together for the first five units of time, from $D=0.148$ and 0.167 to about 0.06, while the programme switches on. Afterwards head B converges faster: $D=0.014$ against 0.021 for head A at $t=20$, and 0.0031 against 0.0084 at $t=40$. Head A ends at $D=0.0020$ at $t=77.5$, head B at $D=2.2\times10^{-4}$ at $t=86$. The design of head A within the material limits (Sec.~\ref{sec:headA}), cooled vented from $D=0.126$, reaches $D=0.015$ at $t=20$, 0.0054 at $t=40$ and $2.0\times10^{-3}$ at $t=63$. Much of the difference is therefore due to the design. At $t=20$ the two heads are at about the same distance, and the later difference, a factor of about 1.7 at $t=40$, may come from the sharper features of the unrounded bust. The comparison of the two heads changes the target, the registration, the class of programme, the pressure and the material parameters at once, so it does not show that the folds alone prevent the retrieval of the scan. A controlled test would round a single fold step by step on a fixed mesh, with the same map procedure, material law, venting, drag and protocol.

The failure of the scan is not topological. Its triangulation has the connectivity of the sphere from which it is retrieved, with Euler characteristic 2 and every edge shared by two faces, and as a surface of zero thickness the scan does not intersect itself. By Alexander's theorem a polyhedral sphere embedded in three-dimensional space bounds a ball \cite{alexander}, so it can be deformed into the sphere through surfaces that do not intersect themselves. The physical wall, however, is 1~mm thick. At the closed eyelids and lips, parts that lie more than 0.3 apart on the sphere, in units of its radius, come within $0.0073R$ of each other in the head, about 0.4~mm, so a wall of this thickness would have to overlap itself there (Sec.~\ref{sec:whynot}). The scan is therefore not a shape that the physical shell can take, by any deformation. The model does not see this obstruction, since its steric ranges $\hat d_p$ are set from the gaps of the target (Eq.~\eqref{eq:steric}) and stand for a wall of zero thickness. Within the model the scan is reachable in principle, and the retrieval fails for the dynamical reason of Sec.~\ref{sec:robust}: the minimum carried from the sphere turns the pockets outward (Sec.~\ref{sec:headB0}). The two obstructions are distinct. Rounding removes both, since sealing the slits keeps every gap above the wall thickness and lets the branch from the sphere reach the head.

\subsection{Physical time of retrieval}\label{sec:timescale}
The drag of Eq.~\eqref{eq:dynamics} sets how fast the shell follows its programme, and its physical value is not known. We therefore repeat the vented cooling of the rounded head B and of head A designed by the construction of head B, with the mechanical response made 10 and 100 times faster relative to the cooling. In code units this sets $t_c=30$ and 300, with $t_g$, the ramp of the step size and the end time scaled alike, so that the cooling in physical minutes is unchanged. The runs with the fastest response use a local error tolerance ten times smaller than Table~\ref{tab:params}, which changes the times below by at most 0.4~min for $D<0.03$ and $D<0.01$.

\begin{figure}[htbp]\centering
\includegraphics[width=\linewidth]{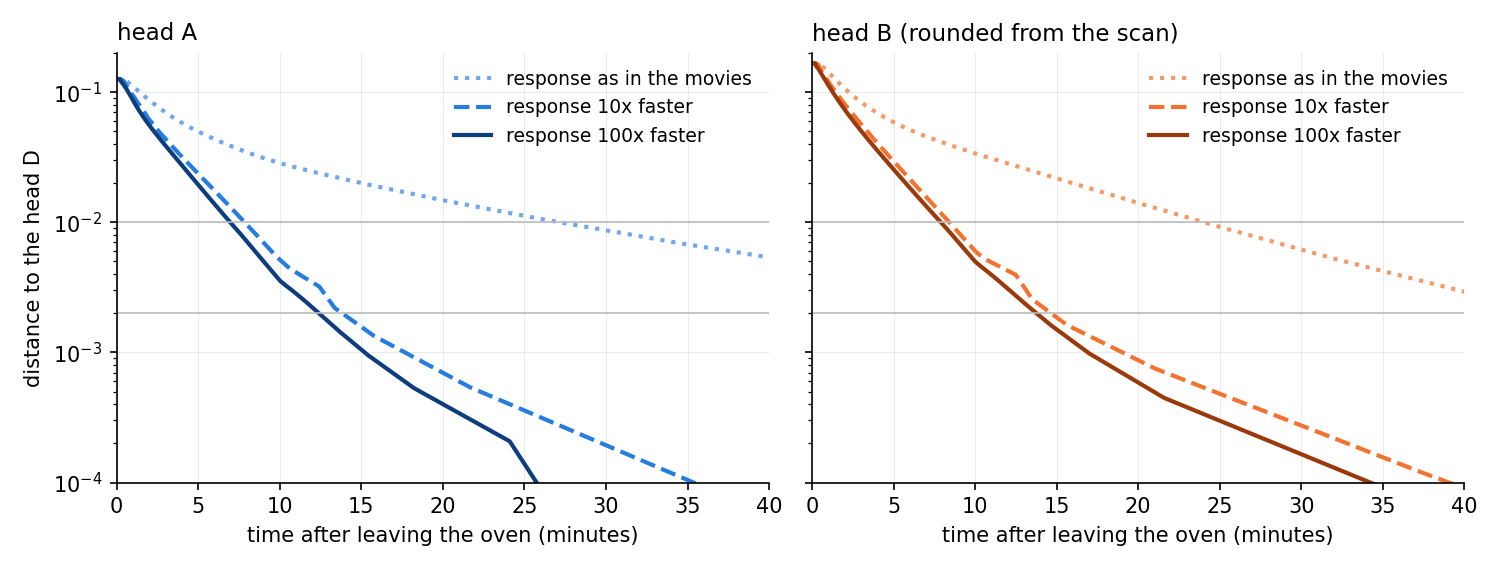}
\caption{Distance $D$ of Eq.~\eqref{eq:distance} against physical time for head A (left) and the rounded head B (right), designed by the construction of head B and cooled vented, with the mechanical response of the runs above (dotted) and 10 (dashed) and 100 (solid) times faster relative to the cooling. Gray lines mark $D=0.01$ and 0.002.}\label{fig:timescale}
\end{figure}

Figure~\ref{fig:timescale} and Table~\ref{tab:timescale} show the result. With the response of the runs above, the approach after the first minutes is slow, and the heads come within $D=0.01$, about 0.5~mm rms, after 25 to 34 minutes. With a ten times faster response this takes 8.2 to 8.5 minutes, and with a hundred times faster response 7.2 to 8.0 minutes. The two faster responses agree to within about a minute, so they approach the limit in which the shell follows its programme without lag and the cooling alone sets the pace, without showing that this limit is reached. In this limit the head is essentially formed when the programme is essentially on, 90\% after about 6 minutes and 98\% after 10. A wall that responds within seconds, as an elastomer wall without slow internal relaxation would, would therefore form the head in about 8 minutes, if $t_c$ is the 3 minutes of cooling in still air. A faster cooling, in a cold bath for instance, would form it proportionally faster if the motion stays limited by the cooling, the activation law is unchanged and viscoelastic and hydrodynamic effects stay small. Slow stress relaxation of the elastomer, which the model omits, would lengthen the last stage of the approach. The time to reach $D<0.002$, about 0.1~mm rms, is 12 to 15 minutes in the fast limit and is resolved only to about a minute, since the steps of the integrator there last several minutes.

\begin{table}[htbp]\centering
\caption{Physical time (minutes after leaving the oven) at which the shell first comes within $D$ of the head, for the vented cooling of head A and of the rounded head B, both designed by the construction of head B, with the mechanical response 1, 10 and 100 times faster relative to the cooling.}\label{tab:timescale}
\begin{tabular}{llccc}\toprule
Head & Response & $D<0.03$ & $D<0.01$ & $D<0.002$\\\midrule
A & as above & 9.8 & 34 & 63\\
A & 10 times faster & 4.2 & 8.2 & 16\\
A & 100 times faster & 4.0 & 7.2 & 12.5\\
B & as above & 12.5 & 25 & 57\\
B & 10 times faster & 5.3 & 8.5 & 16\\
B & 100 times faster & 4.6 & 8.0 & 14.7\\\bottomrule
\end{tabular}
\end{table}

\section{Discussion and outlook}\label{sec:discussion}
\subsection{Physical feasibility}
Taken one at a time, three elements of the design are within reach of the techniques of Sec.~\ref{sec:fabrication}. First, on the mesh of 38,352 faces of our final designs, a head 10~cm tall has triangle edges of 1.2 to 1.8~mm (1st and 99th percentiles), three orders of magnitude above the 2~$\mu$m alignment features of Ref.~\cite{aharoni}. Second, the sphere of the nematic designs of head A holds 1.21 times the volume of the head, so by Eq.~\eqref{eq:seal} it is sealed at 87~$^\circ$C with only an oven, while the designs within the material limits are vented through a pinhole. Third, the model leaves out gravity. For the layer design of head A, vented and with fixed material volume, the wall of 1~mm with density 1.1~g\,cm$^{-3}$ weighs 0.37~N. Standing on the base of its neck, held fixed, the stored head sags in linear response by at most 0.14~mm for $\mu=1$~MPa, a distance $D=8\times10^{-4}$ of Eq.~\eqref{eq:distance} from the unloaded head, and by ten times more for $\mu=0.1$~MPa. The bounded design of the rounded head B, which weighs 0.38~N, sags by up to 0.25~mm ($D=1.2\times10^{-3}$) for $\mu=1$~MPa, more than the distance $D=2.2\times10^{-4}$ at which cooling leaves it, so in storage its accuracy is set by gravity rather than by retrieval. For $\mu=0.1$~MPa the linear estimate, 2.4~mm, is at the limit of linear response. A uniformly softer material scales these sags as $1/\mu$. A semisoft response of the programmed polydomain (Sec.~\ref{sec:levels}), which we do not model, could add softer anisotropic modes.

Head A is retrieved by cooling with its rest metrics restricted to uniaxial nematic relations (Sec.~\ref{sec:headAnematic}). Two-stage thiol--acrylate elastomers of the chemistry of Ref.~\cite{yakacki} reach stress-free actuation strains of 35 to 115\%, measured relative to the original polydomain sample rather than the hot state \cite{saed}. These strains do not establish a value of $\lambda_{\rm s}$ relative to the hot sphere, and we use $\lambda_{\rm s}=2$ and 3 as assumed values. At $\lambda_{\rm s}=2$ the polydomain diagnostic of Eq.~\eqref{eq:sreq} admits 94\% of the area for $\nu=1$, 91\% for $\nu=1/2$, and 98.2\% for the unrestricted design of head A. A uniaxial relation is thus stricter than the polydomain range, and the nematic design with $\nu=1/2$ serves as a benchmark of a monodomain material.

The bend programme is the hardest part of the design to provide. In the nematic designs of head A the rest angle of a hinge equals its angle in the head to within $1.4^\circ$, so each hinge must acquire on cooling the full change of curvature from sphere to head. We estimate this change as the change of hinge angle divided by the distance between the centroids of the two faces. Its product with the wall thickness $h_p=1$~mm has a median of 0.06 and a 99th percentile of 0.81 for head A, and exceeds 0.3 at 11\% of the hinges, along the rims of the ears, nostrils and lips. A twist $\Delta\theta$ of the director through the thickness gives a reference curvature of order $(\lambda_\parallel^2-\lambda_\parallel^{-2\nu})\Delta\theta/(2h_p)$ \cite{aharoni}, whose product with $h_p$ is 0.3 for $\lambda_\parallel=1.2$, $\nu=1/2$ and one radian of twist. A laminate of two equal layers whose spontaneous strains differ by $\Delta\varepsilon$ has, at small strain, a natural curvature $3\Delta\varepsilon/(2h_p)$. With polydomain layers of $\lambda_{\rm s}=2$, whose logarithmic strains range from $-\tfrac12\ln2$ to $\ln2$, the product could reach about 1.5 where the mean metric leaves room, but at products of order one thin-shell theory is no longer accurate.

The layer design of Eq.~\eqref{eq:layerdesign} makes the bend programme part of the inverse design. For the unrounded head A with $\lambda_{\rm s}=3$ and a 1~mm wall it gives a stable head whose rest angles all come from admissible pairs of layers, at the price of a small prestress (Sec.~\ref{sec:compareAB}). Its layer half-differences reach 0.77, beyond the small strains of the laminate model, and six hinges at the ears remain more sharply curved than the wall allows. Features of the target sharper than the wall must therefore be rounded on the scale of the wall, as for head B, whatever the programme.

The scan of head B is further from realization. Its baseline design needs contractions down to $\lambda_\perp=0.06$ (Sec.~\ref{sec:programme}) and is admissible for $\lambda_{\rm s}=2$ on only 67\% of its area. Cooled under the room protocol, its shell reaches $D=0.241$ at $t=10$ and then drifts away from the head. Continued to $t=600$, it comes to rest in a stable shape at $D=0.267$ (Sec.~\ref{sec:headB0}).

The material-constrained design of Sec.~\ref{sec:headBmat}, with a target smoothed on the scale of the wall, a sphere registered against Eq.~\eqref{eq:admissible}, fixed material volume and a bend programme limited to a two-layer wall, stores no stable head, and feasible magnetized plates cannot hold the exact target (Sec.~\ref{sec:magnets}). Rounding the target removes the difficulty at the price of the folds. With the eyelids and lips sealed, convex rims opened with a ball of 1~mm, concave creases closed with a ball of 4~mm, and the sphere registered with the margin of Eq.~\eqref{eq:margin}, a least-prestress design lies within Eqs.~\eqref{eq:admissible} and \eqref{eq:bendcap} for $\lambda_{\rm s}=3$ and a wall of 1~mm. Its surface lies on average 0.14~mm from the scan, measured from the rounded head, and it is stable (lowest eigenvalue $5.2\times10^{-5}$). Vented cooling reaches it at $D=2.2\times10^{-4}$ with no field or other control (Fig.~\ref{fig:headBcool}).

\subsection{Magnetized plates}\label{sec:magnets}
A natural extension adds couplings between distant plates. Elastomers loaded with hard-magnetic particles such as NdFeB keep a remanent magnetization that turns with the material \cite{luzhao,zhao2019}, and such patches can be printed with programmed magnetization \cite{kim2018}. Two magnetized plates interact through the dipole energy, which contains the scalar product $m_i\cdot m_j$ of their moments, as a Hopfield weight contains the product of the stored states of two units, and magnetic systems that implement Hebbian or self-learning Hopfield dynamics exist \cite{yu2021,niu2024}. Esp\'indola-P\'erez et al.\ magnetized a printed magnetic liquid crystal elastomer by a uniform field while it was held in its actuated shape, so that its magnetization encoded that shape \cite{espindola2026}. Magnetic kirigami has been designed to be stable in its target shape at zero field and to switch under a field \cite{wangkiri}, and a field tunes the buckling of magnetized shells \cite{yan2021} and switches them between stable states \cite{stewart}.

In an earlier version of this work every plate carried a moment $m_i$ fixed in its material frame, and the moments were designed jointly with the elastic programme so that the head remained a stable equilibrium with the field off. They did not help. For head A the jointly designed moments were tiny, with a median remanence of 0.4~mT for a modulus of 0.1~MPa, because head A has no contacts for them to hold, and the designs without moments are retrieved as well. For the scan of head B we magnetized every plate to 0.1~T along its normal, with $\mu=1$~MPa. In a regularized dipole approximation, which omits the near field, the internal dipolar forces at the target reach at most $1.2\times10^{-5}$ in units of $\mu h_pL=50$~N, against elastic forces of the bounded programme of Sec.~\ref{sec:whynot} with a median of $2.2\times10^{-4}$ and a 99th percentile of 0.04, and a field of 100~mT adds forces 20 to 300 times below them. An exact calculation for two facing slabs, from the magnetic charges on their faces, gives more. Square plates 2 to 10~mm wide and 0.5 to 1~mm thick, magnetized to 0.1~T, attract across gaps of 0.1 to 1~mm with mean pressures of 0.07 to 1.7~kPa, nine times more at 0.3~T. Near the closed lips the bending that the material cannot provide needs pressures with a median of 25~kPa and a 90th percentile of 800~kPa for $\mu=1$~MPa, ten times less for $\mu=0.1$~MPa. Magnetic latches at 0.3~T could thus carry the median demand of a soft wall but not its most demanding hinges, and we leave the moments out of the designs of this paper.

A controlled test of magnetic memory would compare designs with no moments, random moments, moments imprinted by a uniform field while the shell is held in the head \cite{espindola2026}, and jointly optimized moments, at equal volume of magnetic material and equal field budgets, over ensembles of perturbed starts. A benefit from the internal dipole energy at zero field, such as a larger basin of the head, would show that the moments add to the memory written into the fabric of the shell. A benefit that needs the field would be control rather than memory (Sec.~\ref{sec:controlled}).

\subsection{Controlled retrieval}\label{sec:controlled}
All retrievals in this paper are open loop, with the cooling of Eq.~\eqref{eq:cooling} as the only control and no feedback from the observed shape. For head A and the rounded head B this is enough, and we found no need for further control. For the folded scan it is not, and a controlled retrieval would have to decide the side of each fold. A fold that forms on cooling may pass through a bifurcation, a point of the path at which the lowest eigenvalue $\omega_1$ of a force-converged equilibrium reaches zero \cite{kuznetsov}. Near it, the amplitude $\varepsilon=\psi_1^{\mathsf T}(X-X_{\rm eq})$ along the softest mode obeys, to lowest order in a pitchfork,
\begin{equation}
 \gamma_1\dot\varepsilon=-\omega_1\varepsilon-C_3\,\varepsilon^3+f,
 \label{eq:normalform}
\end{equation}
with $\gamma_1=\psi_1^{\mathsf T}\Gamma\psi_1$, $C_3>0$ and $f=\psi_1^{\mathsf T}F$ the generalized force of any additional force $F$ on the shell. When $\omega_1$ turns negative the shell leaves $\varepsilon=0$ on the side of the sign of $f$, which without control is set by the small asymmetries of the current state. A head lacks the symmetry an exact pitchfork requires, so a generic bifurcation is a fold, with normal form $\gamma_1\dot\varepsilon=\upsilon-C_2\varepsilon^2+f$, where $\upsilon$ changes sign with the activation at the fold and $C_2\neq0$. For $\upsilon/C_2>0$ a minimum and a saddle coexist at $\varepsilon=\pm\sqrt{\upsilon/C_2}$, they merge at $\upsilon=0$, and beyond it the shell jumps to a distant state, which does not return when the controls are reversed. If the equilibrium moves with the cooling, $\varepsilon$ measured from it gains the term $-\gamma_1\psi_1^{\mathsf T}\dot X_{\rm eq}$ on the right, the lag of Eq.~\eqref{eq:lag} along the deciding mode. This term shifts $\upsilon$ by $-\gamma_1\psi_1^{\mathsf T}\dot X_{\rm eq}$, as a steady drift shifts the saddle-node in the co-moving frame of Ref.~\cite{ashwin2012}. A fast drift toward the saddle thus removes the co-moving stationary state ahead of the fold, a rate-induced tipping, while a slow passage through the fold delays the jump beyond it, so the rate of cooling moves the activation at which the shell jumps.

Laboratory instruments could supply $f$. Helmholtz coils give a uniform field of any direction and time course, and an array of electromagnets adds a few smooth gradient modes, with pulses of tens of millitesla lasting milliseconds to seconds, as used to switch hard-magnetic arches and shells between stable states \cite{luzhao,stewart}. A laser steered by scanning mirrors switches off the programme of chosen triangles of an elastomer doped with a photothermal absorber \cite{mehta}. A 1~W beam heats a triangle with an edge of 2~mm in about 0.2~s, the heat crosses the wall in about 10~s, and the programme returns within half a minute as the triangle cools. A magnet tip gives 0.1 to 0.5~T over its pole size and bends regions about a centimeter across. A mechanical probe pushes the outer surface, with about 0.01 to 0.05~N for an indentation of 1~mm over a region 1~cm across, and a water jet 1~mm wide pushes with 0.02 to 0.08~N without contact and, if cold, quenches the spot it hits. All act within a second, while the slowest modes of the shell relax over minutes, so their pulses are kicks along the deciding mode.

Magnetized plates could serve as such handles even though they are too weak to hold the folds (Sec.~\ref{sec:magnets}). For moments within a remanence cap of 0.1~T, we estimated the largest generalized force that a uniform field of 100~mT can exert along each of the four softest modes, at three states of the cooling of the scan of head B, with every moment oriented for one mode and one field direction. These upper bounds, 80 to 150~mN with 80 to 100\% of them from 5\% of the area, exceed the instantaneous elastic force along the mode by factors of 17 to 85, and a one-second pulse would move the shell by 0.4 to 1.2~mm. The unit of time is not calibrated against a measured relaxation, so these displacements are estimates. Within these limits, hard-magnetic particles printed into a few percent of the plates could steer the deciding modes of a head whose folds the programme alone cannot form. The rounded head of Secs.~\ref{sec:rounded} and \ref{sec:roundedcool} does not need them.

A schedule of temperature and field could be learned from the forward process. Starting from the stored head, the controls are changed in small steps and the shell is relaxed after each step. While $\omega_1$ stays positive the shell follows one equilibrium branch, which the reversed steps retrace to the head, and a path from the head to the hot state that crosses no fold is a retrieval schedule. Choosing among such paths by minimizing the dissipated work at a given duration is the thermodynamic-length problem of optimal finite-time protocols \cite{sivak}. Even along a single branch the schedule matters. If the oven temperature can be programmed, Eq.~\eqref{eq:qslow} is least for a given duration $\tau$ when $\sqrt{\Gamma_a}\,\dot a$ is constant, and then $Q_{\rm d}=\mathcal L_a^2/\tau$ with $\mathcal L_a=\int_0^1\sqrt{\Gamma_a}\,\mathrm da$. For head A, $\mathcal L_a=0.57$. Exponential cooling with $t_c=1$ reaches $a=0.99$ in $\tau=4.2$ with a slow-limit dissipation of 0.225, while the optimal schedule of the same duration dissipates 0.079. Because $\Gamma_a$ varies by less than a factor of 2 along the branch, the optimal schedule is close to a constant rate of activation, and the gain comes from spreading the activation that exponential cooling concentrates at its start. Patch-specific onset temperatures, which select the side of a fold by the order in which patches switch on, are a second candidate. Such schedules are open loop. A closed-loop policy, which responds to the shape observed by a camera or a structured-light scanner and is learned by reinforcement learning \cite{suttonbarto,whitelam,falk}, would be the next step for targets that open-loop schedules cannot reach.

\subsection{Summary}
We have studied the storage of a three-dimensional shape in a closed elastic shell and its retrieval from a sphere. The shell is made of nematic elastomer plates whose rest metrics and rest angles are programmed at fabrication and switch on as the shell cools, so the target is written into the fabric of the shell and recall is the motion of the material toward it. We separated the encoding of a stable target from its retrieval and applied both to two scanned heads, under the limits of an ideal polydomain elastomer with an assumed $\lambda_{\rm s}=3$, a wall of 1~mm and a bend programme provided by two layers. Head A, a carved bust, is designed within these limits and recovered by cooling alone, also from dented spheres, with fabrication errors and with faster cooling. The scan of head B, with closed eyelids and lips, cannot be stored within them, because its folds are narrower than the wall and its bend programme exceeds what two layers provide. Its rounded version, on average 0.14~mm from the scan, is stable and is recovered by vented cooling without a sustaining field or pressure difference. If the wall follows its programme without lag, a head forms in about 8 minutes of cooling in still air. These results establish reachability in an effective shell model, not fabrication of the laminate.

The inverse problem has many solutions. For head A the programmes that make the head an equilibrium form a family of dimension at least 115,050, each holding the head with a different locked-in stress (Sec.~\ref{sec:designform}). A penalty on this stress, which plays the role of the regularizer of an ill-posed inverse problem, selects one of them. Without material limits it selects the programme without prestress, for which the head is the global minimum of the final energy. With the limits the regularized problem is not convex, and the sphere map and the split of the bend programme between the two layers remain free. The scan shows that the choice among these solutions decides retrieval rather than storage. Its design without prestress makes the head the global minimum, yet the cooled shell ends in a wrong state with everted eye pockets and mouth. A stored shape need not be accessible, and the uniqueness that matters is that of the shape reached from the sphere.

The dynamics of Sec.~\ref{sec:dynamics} turn this into a criterion of access. The cooling deforms the energy landscape under the shell, and the shell follows the minimum that the activation carries from the hot sphere, with a lag bounded by the speed of the minimum divided by the lowest relaxation rate (Eq.~\eqref{eq:lagbound}). For a macroscopic shell the barriers between minima exceed the thermal energy by many orders of magnitude, so noise does not choose among them. The shell changes minimum only where its branch ends at a fold or where it lags across a moving basin boundary, and retrieval is a deterministic problem of access. Among the programmes that store the target, the one to choose is one whose branch of minima runs from the sphere to the target without such an event, a property that continuation in the activation tests directly. Head A and the rounded head B each have a single such branch. For the scan, the branch of the head ends at a fold near the start of the cooling and is never occupied, so slower cooling cannot bring the shell to the head. The geometry of the scan is consistent with this failure: its sphere lies at $D=0.320$ from it, against 0.126 and 0.167 for the other two heads, and the misfit of the wrong state is concentrated where the sphere must move far inward to fill the pockets (Fig.~\ref{fig:overlap}). Once a connected branch exists, the cooling schedule sets the cost of following it. For a given duration the dissipated work is least when the activation advances at a constant rate in the thermodynamic length of the branch (Eq.~\eqref{eq:qslow}), and for head A such a schedule dissipates 0.079 against 0.225 for exponential cooling of the same duration. Where no connected branch is found, the side of each fold must be decided by control, with a kick along the deciding mode as the fold is approached (Eq.~\eqref{eq:normalform}), and a schedule can be sought by changing the controls in small steps from the stored head and reversing the path.

Several directions follow. The criterion of access could enter the design itself, by choosing the sphere map and the free part of the programme so that the branch from the sphere reaches the target, with a penalty on folds or on the lag along the continued branch in addition to the least prestress. Rounding a single fold step by step on a fixed mesh would show where access is lost. The physical model needs the laminate beyond small strain, contact that accounts for the thickness of the wall, with continuous collision detection, and a measured constitutive response, including semisoft modes, viscoelastic relaxation and the drag that sets the time scale. Magnetized plates are too weak to hold the folds of the scan but could steer its deciding modes, and a closed-loop policy that responds to the observed shape could retrieve targets that open-loop schedules cannot reach. An open question suggested by the analogy with associative memory is whether one shell can store several shapes, selected by the order in which its patches switch on.

The approach also suggests applications. In 3D printing, a closed shell printed as a sphere, with its director and stretches written triangle by triangle, would form a complex shape when its temperature is changed. Printing a simple form and letting the material shape it, in the spirit of four-dimensional printing \cite{tibbits2014,gladman2016}, could reduce the supports needed to print closed shapes with overhangs. The tolerance of head A to fabrication errors of 2\% in the stretches of every triangle, with director errors of several degrees, is the kind such a process would need, although real printing errors are correlated in space and include systematic biases and seams, which our random perturbations do not represent. Such programming belongs to the move toward physical intelligence in smart manufacturing \cite{wangpi}. Other possible uses are deployable enclosures, soft robotic arms and grippers, and parts of prosthetic limbs that keep their shape after the control is removed, each of which would require demonstrations of load bearing, accuracy, speed and fatigue.
\appendix
\section{Notation}\label{sec:notation}
Table~\ref{tab:notation} lists the symbols of the paper, grouped by topic, with the equation or section where each is defined. Indices $i,j$ run over faces, $e$ over hinges (interior edges), $v$ over vertices and $k$ over modes, pulses or stored patterns, as stated where they are used. Code units are those of Appendix~\ref{sec:ledger}.

{\small
\begin{longtable}{>{\raggedright\arraybackslash}p{0.18\linewidth}>{\raggedright\arraybackslash}p{0.54\linewidth}>{\raggedright\arraybackslash}p{0.2\linewidth}}
\caption{Symbols used in the paper.}\label{tab:notation}\\
\toprule Symbol & Meaning & Defined in\\\midrule\endfirsthead
\toprule Symbol & Meaning & Defined in\\\midrule\endhead
\bottomrule\endfoot
\multicolumn{3}{l}{\emph{Geometry and reference sphere}}\\
$X$, $X_v$ & vertex positions of the shell, position of vertex $v$ & Eq.~\eqref{eq:dynamics}\\
$N$ & number of vertices & Eq.~\eqref{eq:dynamics}\\
$X^\star$, $X^\star_v$ & vertex positions of the target (head) & Sec.~\ref{sec:model}\\
$G_i(X)$, $\mathsf E_i$ & Gram matrix of face $i$ and the matrix of its two edge vectors & Eq.~\eqref{eq:gram}\\
$S_i$ & Gram matrix of face $i$ on the sphere & Sec.~\ref{sec:model}\\
$A_i$, $A_i^\star$ & current area of face $i$, its area on the target & Sec.~\ref{sec:model}\\
$A_i^{\rm s}$ & area of face $i$ on the (fabricated) sphere & Eq.~\eqref{eq:hfix}\\
$s_1$, $s_2$ & singular values of the map of a face from the sphere to the head & Sec.~\ref{sec:model}\\
$q_i$, $\hat z_i$ & normal of a sphere triangle and unit direction of its centroid (orientation barrier) & Sec.~\ref{sec:model}\\
$R$ & area-equivalent radius of the head, $\sqrt{A/4\pi}$, in code units (not the design objective $\mathcal R$) & Sec.~\ref{sec:model}\\
$R_p$ & physical radius of the head or sphere & Sec.~\ref{sec:fabrication}\\
$R_{\rm s}$, $\varrho_v$, $\delta_v$ & radius of the fabricated sphere, relative radius of the target at vertex $v$, travel of $v$ from the sphere to the target & Sec.~\ref{sec:whynot}\\
$V$, $V_\star$, $V_{\rm sph}$ & enclosed volume, volume of the head, volume of the sphere & Eqs.~\eqref{eq:seal}, \eqref{eq:gas}\\
$D$ & dimensionless distance of a state from the head, weighted and rigidly aligned & Eq.~\eqref{eq:distance}\\
$w_v$, $O$, $x_{\rm sh}$ & barycentric weights of the head, rotation and translation in $D$ & Eq.~\eqref{eq:distance}\\
$c_{\rm s}$ & logarithm of the size of the fabricated sphere relative to the sphere of equal area & Sec.~\ref{sec:headBmat}\\
\multicolumn{3}{l}{\emph{Elasticity and programme}}\\
$\bar G_i$, $\bar A_i$ & programmed rest Gram matrix and rest area of face $i$ & Eq.~\eqref{eq:membrane}\\
$\bar g_i$ & programmed metric of face $i$ relative to the sphere & Sec.~\ref{sec:programme}\\
$g$, $g_j$ & rest metric in the current orthonormal frame of a face, its principal values & Eq.~\eqref{eq:invert}\\
$\mu$ & shear modulus & Eq.~\eqref{eq:membrane}\\
$h$, $h_p$, $L$ & wall thickness in code units, physical wall thickness $hL$, unit of length & Eq.~\eqref{eq:membrane}, Sec.~\ref{sec:fabrication}\\
$H_{\rm m}$, $H_{\rm b}$ & membrane and bending energies & Eqs.~\eqref{eq:membrane}, \eqref{eq:bending}\\
$\lambda_1$, $\lambda_2$ & principal elastic stretches of a face relative to its rest shape & Eq.~\eqref{eq:membrane}\\
$\lambda_\parallel$, $\lambda_\perp$ & principal spontaneous stretches along and across the director & Sec.~\ref{sec:programme}\\
$n$, $n_\perp$ & director (principal axis of the programme) and its in-plane perpendicular & Secs.~\ref{sec:intro}, \ref{sec:programme}\\
$\nu$ & exponent of a uniaxial relation $\lambda_\perp=\lambda_\parallel^{-\nu}$ & Secs.~\ref{sec:programme}, \ref{sec:headAnematic}\\
$\nu_{\rm P}$, $E_{\rm Y}$ & Poisson ratio and Young's modulus of the wall & Sec.~\ref{sec:fabrication}\\
$D_{\rm P}$ & bending modulus of an isotropic plate, $E_{\rm Y}h^3/[12(1-\nu_{\rm P}^2)]$ & Sec.~\ref{sec:model}\\
$\mathsf F$, $\ell$, $\ell_0$ & deformation gradient, step-length tensor of the network and its value at crosslinking & Sec.~\ref{sec:model}\\
$n_{\rm s}$, $k_{\rm B}T$ & number density of network strands, thermal energy & Sec.~\ref{sec:model}\\
$\theta_e$, $\bar\theta_e$ & dihedral angle of hinge $e$ and its rest value & Eq.~\eqref{eq:bending}\\
$k_e$, $c_b$, $\kappa_{\rm b}$ & hinge stiffness, calibration constant, bending modulus $\mu h^3/3$ & Eq.~\eqref{eq:bending}\\
$\bar l_e$, $\bar A_a$, $\bar A_b$ & rest length of hinge $e$, rest areas of its two faces & Eq.~\eqref{eq:bending}\\
$b$ & second fundamental form (curvature) of the surface & Sec.~\ref{sec:model}\\
$a$ & activation of the programme & Eq.~\eqref{eq:cooling}\\
\multicolumn{3}{l}{\emph{Material levels}}\\
$\lambda_{\rm s}$ & intrinsic elongation of the monodomain on cooling & Eq.~\eqref{eq:admissible}\\
$\lambda_{{\rm s},i}^{\rm req}$ & smallest intrinsic elongation that admits face $i$ & Eq.~\eqref{eq:sreq}\\
$h_i$ & rest thickness of face $i$ at fixed material volume & Eq.~\eqref{eq:hfix}\\
$\Delta b_e$ & change of normal curvature across hinge $e$ from the sphere to the target & Eq.~\eqref{eq:bendcap}\\
$\zeta_e$, $h_e$, $d_e$ & largest admissible half-difference of the layer strains, mean thickness, centroid distance at hinge $e$ & Eq.~\eqref{eq:bendcap}\\
$\mathcal P$, $\mathcal R$ & programme $\{\mathsf L_i,\mathsf Z_i\}$, design objective & Eq.~\eqref{eq:design}\\
$z$, $W$ & stresses and hinge moments of all faces and hinges, fixed weights of the least-prestress objective & Eq.~\eqref{eq:layerdesign}\\
$\mathsf Q$, $\varphi_{\rm g}$ & assembly matrix of balance, applied load from the gas & Eq.~\eqref{eq:balance}\\
$\mathcal A$, $\mathsf C_i$ & admissible set of layer strains, map from edge coordinates to the orthonormal frame of the sphere face & Eqs.~\eqref{eq:aset}, \eqref{eq:design}\\
$\omega_{\min}$ & stability margin of a design & Eq.~\eqref{eq:design}\\
$\mathsf Z_i$, $\Delta\bar{\mathsf b}_i$ & half-difference of the two layer strains of face $i$, its preferred change of curvature $3\mathsf Z_i/h_i$ & Eq.~\eqref{eq:layerangle}\\
$\theta_e^{\rm s}$, $\hat p_{ie}$, $d_{ie}$ & hinge angle on the fabricated sphere, in-plane normal of edge $e$ in face $i$, distance from the centroid of face $i$ to edge $e$ & Eq.~\eqref{eq:layerangle}\\
$\preceq$ & order of symmetric matrices, $\mathsf A\preceq\mathsf B$ when $\mathsf B-\mathsf A$ has no negative eigenvalue & Eq.~\eqref{eq:layerdesign}\\
$\mathsf L_i$, $\hat p_e$, $\bar\epsilon$ & logarithmic strain tensor of face $i$, in-plane normal of hinge $e$, mean layer strain & Sec.~\ref{sec:levels}\\
$\Lambda_\parallel$, $\Lambda_\perp$ & logarithms of the principal stretches of the target relative to the sphere & Sec.~\ref{sec:rounded}\\
$\eta_{ik}$, $E_{\rm reg}$, $E_{\rm D}$ & violations of Eq.~\eqref{eq:admissible}, registration energy, symmetric Dirichlet energy & Eq.~\eqref{eq:breg}\\
$r_{\rm op}$, $r_{\rm cl}$ & radii of the morphological opening and closing of the target & Sec.~\ref{sec:rounded}\\
$\zeta_i^{\rm req}$ & margin of face $i$ needed by its bend programme & Eqs.~\eqref{eq:zetareq}, \eqref{eq:margin}\\
\multicolumn{3}{l}{\emph{Inverse design and stresses}}\\
$\sigma_i$, $\sigma_1$, $\sigma_2$ & stress resultant of face $i$ (normalized by $\mu h$), its principal values & Eqs.~\eqref{eq:balance}, \eqref{eq:invert}\\
$\tilde\sigma$, $\tilde\sigma_j$ & stress normalized by $\mu hA_i^{\rm s}/A_i$ (fixed material volume), principal values & Sec.~\ref{sec:design}\\
$\vartheta$, $\varpi$ & auxiliary variables of the stress inversion, $(\det g)^{3/2}$ and $\det g$ & Eq.~\eqref{eq:invert}, Sec.~\ref{sec:design}\\
$\tau_e$ & hinge moment $\partial H_{\rm b}/\partial\theta_e$ & Eq.~\eqref{eq:balance}\\
$\Delta p$ & pressure difference $p_{\rm in}-p_e$ & Eq.~\eqref{eq:balance}\\
\multicolumn{3}{l}{\emph{Gas and contact}}\\
$H_{\rm g}$, $p_e$, $\Pi$ & gas free energy, external pressure, pressure of the sealed air at the head at room temperature & Eq.~\eqref{eq:gas}\\
$p_{\rm in}$ & pressure inside the shell & Eq.~\eqref{eq:pin}\\
$T_{\rm g}$, $T_{\rm w}$, $T_{\rm env}$, $T_{NI}$ & temperature of the air, of the wall, of the room, nematic-isotropic transition temperature & Eq.~\eqref{eq:cooling}\\
$p_{\rm seal}$, $p_{\rm atm}$ & pressure at sealing, atmospheric pressure & Eq.~\eqref{eq:seal}\\
$H_{\rm s}$, $\mathcal B$, $\kappa_s$ & steric energy, barrier function, its strength & Eq.~\eqref{eq:steric}\\
$d_p$, $\hat d_p$, $r_v$ & distance of a pair of elements, its barrier range, vertex clearance & Eq.~\eqref{eq:steric}\\
\multicolumn{3}{l}{\emph{Dynamics and temperature}}\\
$H$ & total energy & Eq.~\eqref{eq:dynamics}\\
$U$, $H_\infty$ & driving potential, energy with the programme fully on & Eq.~\eqref{eq:drivingU}\\
$X_{\rm m}$ & local minimum of $U$ carried by the cooling & Eq.~\eqref{eq:movingmin}\\
$W_{\rm p}$, $Q_{\rm d}$ & work of the cooling protocol, energy dissipated by the drag & Eq.~\eqref{eq:ebalance}\\
$u_1$, $u_2$, $y_1$, $y_2$ & directions and coordinates of a plane of shapes & Eq.~\eqref{eq:section}\\
$X_{\rm trap}$, $X_{\rm slow}$ & stable wrong shapes reached from the scan of head B with $t_c=3$ and $t_c=30$ & Secs.~\ref{sec:headB0}, \ref{sec:robust}\\
$\Gamma$, $\gamma_v$, $\bar\gamma$ & drag matrix, drag weight of vertex $v$, mean drag weight & Eq.~\eqref{eq:dynamics}\\
$t$, $\delta t$, $Y$ & time, time step, trial state of a step & Eq.~\eqref{eq:dynamics}\\
$t_c$, $t_g$, $\beta$, $\chi$, $\chi_s$ & cooling time of the wall, lag of the air, exponent of the activation, reduced distance below the transition and its smoothing width & Eq.~\eqref{eq:cooling}\\
$S_{\rm N}$, $T^\ast$, $\lambda_{\rm m}$ & nematic order parameter, its Landau temperature, spontaneous stretch of a monodomain & Sec.~\ref{sec:controls}\\
$\phi_i$, $\delta T_i$ & factor of the cooling time and shift of the transition temperature of face $i$ in the runs with uneven cooling (smooth Gaussian random fields) & Sec.~\ref{sec:robust}\\
$C_{\rm w}$, $\alpha_{\rm s}$, $k_{\rm w}$, $D_{\rm th}$ & heat capacity per volume, surface heat transfer coefficient, thermal conductivity and diffusivity of the wall & Secs.~\ref{sec:fabrication}, \ref{sec:controls}\\
\multicolumn{3}{l}{\emph{Stability, and controlled retrieval (Sec.~\ref{sec:controlled})}}\\
$\mathsf K$ & Hessian of $H$ with rigid motions excluded & Sec.~\ref{sec:dynamics}\\
$\omega_k$, $\psi_k$, $\gamma_k$ & eigenvalues and eigenvectors (modes) of $\mathsf K$, modal drag & Sec.~\ref{sec:dynamics}\\
$\rho_k$, $\Psi_k$, $\rho_{\min}$ & relaxation rates and modes, $\mathsf K\Psi_k=\rho_k\Gamma\Psi_k$, lowest rate & Sec.~\ref{sec:dynamics}\\
$|v|_\Gamma$ & norm $(v^{\mathsf T}\Gamma v)^{1/2}$ & Eq.~\eqref{eq:lagbound}\\
$\Gamma_a$, $\mathcal L_a$ & friction of the branch of minima, its thermodynamic length & Eq.~\eqref{eq:qslow}, Sec.~\ref{sec:controlled}\\
$\Theta$, $W_t$ & noise energy, Wiener process & Eq.~\eqref{eq:langevin}\\
$X_I$, $X_{\rm s}$, $\rho_{\rm s}$ & minimum $I$ of the frozen potential, index-one saddle, its negative rate & Eq.~\eqref{eq:barrierIJ}\\
$\Delta U_{IJ}$, $k_{IJ}$, $k_I$ & barrier and escape rate from minimum $I$ to $J$, total escape rate & Eqs.~\eqref{eq:barrierIJ}, \eqref{eq:kramers}\\
$P_{\rm stay}$, $p_I$, $\pi_{IJ}$, $a_e$ & probability of staying in a well, occupation of minimum $I$, jump map, activation of a deterministic event & Eqs.~\eqref{eq:survival}--\eqref{eq:jumpmap}\\
$\epsilon_{\rm ad}$ & change of activation per relaxation time & Eq.~\eqref{eq:adiab}\\
$\varepsilon$, $X_{\rm eq}$, $C_3$, $C_2$, $\upsilon$, $f$, $F$ & amplitude along the lowest mode, equilibrium near the bifurcation, cubic and quadratic coefficients, unfolding parameter of the fold, generalized force, additional force on the shell & Eq.~\eqref{eq:normalform}\\
$B_b$, $\hat e_b$, $\Delta t_b$, $\gamma_b$ & amplitude, direction and duration of a field pulse, drag of the deciding mode & Sec.~\ref{sec:controlled}\\
\multicolumn{3}{l}{\emph{Associative memory}}\\
$\xi_i^{(k)}$, $J_{ij}$ & activity of unit $i$ in stored pattern $k$, Hopfield weight & Sec.~\ref{sec:intro}\\
$N_{\rm u}$, $N_{\rm p}$ & number of units and of stored patterns & Sec.~\ref{sec:intro}\\
\end{longtable}
}

\section{Inverse design without material constraints}\label{sec:unconstrained}
This appendix gives the inverse design at the ideal level of Sec.~\ref{sec:levels}, where every face carries an independent rest metric and every hinge an independent rest angle, and the hinge-wise bounded design of head B. The programme must make the head an equilibrium with every vertex force balanced, gas and contact forces included. At the fixed head geometry the gradient of the membrane energy of face $i$ with respect to the vertices is linear in its in-plane stress $\sigma_i$, a symmetric $2\times2$ tensor. The gradient of the bending energy of hinge $e$ is $\tau_e\nabla\theta_e$, with $\tau_e=\partial H_{\rm b}/\partial\theta_e$ its hinge moment. No steric force acts at the head (Sec.~\ref{sec:gascontact}). Balance at the $3N$ vertex coordinates, with every term written as an energy gradient, reads
\begin{equation}
 \textstyle\sum_i(\text{face energy gradient})(\sigma_i)+\sum_e\tau_e\nabla\theta_e=\Delta p\,\nabla V ,
 \label{eq:balance}
\end{equation}
with $\Delta p=p_{\rm in}-p_e$ the pressure difference across the wall. Equation~\eqref{eq:balance} and the selection rule below are our construction. The unknowns $z$ are the three components of every $\sigma_i$ in its face frame, normalized by $\mu h$, and one moment $\tau_e$ per hinge. At the head the first two sums of Eq.~\eqref{eq:balance} equal $\mathsf Qz$, with $\mathsf Q$ the linear assembly matrix that maps $z$ to the vertex energy gradients, and balance becomes $\mathsf Qz=\varphi_{\rm g}$, with $\varphi_{\rm g}$ the remaining applied gradient, from the gas. We take the $z$ with the least prestress energy $\mathcal R=\frac12z^{\mathsf T}Wz=\sum_iA^\star_i|\sigma_i|^2/4+\sum_e\tau_e^2/(4k_e)$, with the target areas $A_i^\star$ and the hinge stiffnesses $k_e$ of the design without prestress, which defines the fixed positive quadratic regularizer $W$, subject to $\mathsf Qz=\varphi_{\rm g}$. Rigid motions lie in the null space of $\mathsf Q^{\mathsf T}$ and are removed from $\varphi_{\rm g}$, since the load must lie in the range of $\mathsf Q$. Without further constraints the solution is $z=W^{-1}\mathsf Q^{\mathsf T}(\mathsf QW^{-1}\mathsf Q^{\mathsf T})^{+}\varphi_{\rm g}$, one sparse linear solve. With the gas at pressure balance and no contact or gravity the solution is zero, and the design reduces to the baseline of Sec.~\ref{sec:intro}, every face and hinge taking its metric and angle in the head. The quadratic norm is a regularizer, not the stored energy. For an incompressible sheet at small strain the complementary energy per unit area is $[\sigma:\sigma-(\operatorname{tr}\sigma)^2/3]/4$ in the units of Eq.~\eqref{eq:membrane}.

Along the principal directions of $\sigma_i$, the law $\sigma=\sqrt{\det g}\,(g^{-1}-\det g\,I)$ of Eq.~\eqref{eq:membrane}, with $g$ the rest metric in the current face frame, inverts in closed form,
\begin{equation}
 \vartheta=\tfrac12\left[-(\sigma_1+\sigma_2)+\sqrt{(\sigma_1-\sigma_2)^2+4}\right],\qquad g_i=\frac{\vartheta^{1/3}}{\sigma_i+\vartheta},
 \label{eq:invert}
\end{equation}
with $\vartheta=(\det g)^{3/2}$, valid where $\vartheta>0$ and $\sigma_j+\vartheta>0$, which holds for all our designs. With the fixed material volume of Eq.~\eqref{eq:hfix}, the stress normalized by $\mu hA_i^{\rm s}/A_i$, with $A_i$ the current area, is $\tilde\sigma=g^{-1}-(\det g)I$, and $g_j=1/(\tilde\sigma_j+\varpi)$, where $\varpi=\det g$ is the unique root of $\varpi(\tilde\sigma_1+\varpi)(\tilde\sigma_2+\varpi)=1$ with $\tilde\sigma_j+\varpi>0$. The rest angles follow from the hinge moments by Newton iterations on Eq.~\eqref{eq:bending}, on the branch continuous with the target angle. Both inversions recover random rest metrics from their stresses within $10^{-9}$. Except for the layer design of Sec.~\ref{sec:design}, the largest prestress strains are below $10^{-3}$, and we evaluate the rest areas and bending weights at the head.

The bounded design of head B (Sec.~\ref{sec:boundedB}) keeps independent rest angles and replaces the closed form by a constrained solve. The face limits are imposed on the rest metric recovered by Eq.~\eqref{eq:invert}, through its log stretches (Eq.~\eqref{eq:admissible}), and the hinge limits as a box on the moments, obtained from the capacity of the rest angles. The problem is solved by an active-set method, continued from the programme without prestress. Prestress changes the rest metric and hence the capacity, so the design is repeated with the capacity of the previous material until it no longer changes. The fixed point is reached in five rounds, with the rest metric changing by $10^{-8}$. Force balance holds to machine precision at every step. A constraint is activated when its violation exceeds $10^{-9}$, and a level of the continuation is accepted when the face limits are violated by less than $10^{-6}$ in logarithmic strain and the box on the moments by less than $10^{-10}$, within at most 25 active-set iterations. The final design is checked in the forward model, with residual force $3\times10^{-17}$ per vertex (rms).

The design without prestress, which we call the baseline, is the design that the retrievals of the scan in Sec.~\ref{sec:headB0} use, and the programme statistics of Sec.~\ref{sec:programme} are computed from it. It makes the head an exact equilibrium of zero energy, with every force vanishing separately, at the level of $10^{-17}$ per vertex. For head B the head is stable, with lowest Hessian eigenvalue $2.8\times10^{-7}$ with rigid motions excluded, the same with and without the gas term, so its stability does not rely on the gas. This leaves the head very soft. The designs of Sec.~\ref{sec:headBmat}, used for the main retrievals of both heads, start from this baseline and add prestress only where the material limits require it.

\section{Parameters}\label{sec:ledger}
Table~\ref{tab:params} lists the parameters of the model in code units and their physical values. Code units are the length $L$, the energy $\mu h_pL^2$, the force $\mu h_pL$ and the pressure $\mu h_p/L$, with $h_p=hL$ the wall thickness. The time unit is set by unit drag per area. Through the cooling law (Sec.~\ref{sec:controls}) it corresponds to about one minute, which fixes the ratio of the thermal to the mechanical time scale without calibrating the latter (Sec.~\ref{sec:timescale}). The retrieval runs reported in this paper are listed in the file \texttt{RUNS.md} of the repository, generated from the saved run files, with the design file and its hash, the protocol, the start and the distance and energy at the end of each run. The output file of each run records its parameters, the design file, the random seed where perturbations are drawn and the field and gas mode, and its log records its termination.

\begin{table}[htbp]\centering
\caption{Parameters of the model. Physical values are for a head 10~cm tall ($L=5$~cm), a wall of 1~mm and $\mu=1$~MPa unless stated.}\label{tab:params}
\begin{tabular}{lll}\toprule
Quantity & Code value & Physical value\\\midrule
Wall thickness $h$ & 0.02 & 1~mm\\
Shear modulus $\mu$, $\mu h$ & $\mu h=1$ & 1~MPa (or 0.1~MPa)\\
Bending modulus $\kappa_{\rm b}=\mu h^3/3$ & $1.33\times10^{-4}$ & $3.3\times10^{-4}$~N\,m\\
Atmospheric pressure $p_e$ & 5.066 & 101~kPa\\
Transition and room temperature & & $T_{NI}=87.3\,^\circ$C, $T_{\rm env}=25\,^\circ$C\\
Cooling: $t_c$, $t_g$, $\beta$, smoothing & 3, 0.15, 0.25, & 3~min, 9~s; 10~$^\circ$C\\
Steric strength $\kappa_s$, range $\hat d_p$ & $10^{-3}$, $\le h$ & \\
Mesh of head A & 19,178 vertices, 38,352 faces & $R=1.090$, $V_\star=4.48$\\
Mesh of the scan of head B & 19,168 vertices, 38,332 faces & $R=1.162$, $V_\star=3.95$\\
Mesh of the rounded head B & 19,243 vertices, 38,482 faces & $R=1.063$, $V_\star=4.22$\\
Time step control & local error $2\times10^{-3}R$ & \\\bottomrule
\end{tabular}
\end{table}

The code is in the repository named on the title page. The commit of the code that produced each run will be recorded with the final version.

\end{document}